\documentclass[a4paper,UKenglish,cleveref,autoref,thm-restate,numberwithinsect]{lipics-v2021}

\usepackage{arxiv-lipics-v2021}

\hideLIPIcs  %

\usepackage{amssymb, bbm}
\def\fileversion{1.2}
\def\filedate{1999/03/15}
\DeclareFontFamily{U}{bbm}{}
\DeclareFontShape{U}{bbm}{m}{n}
   {  <5> <6> <7> <8> <9> <10> <12> gen * bbm
      <10.95> bbm10%
      <14.4>  bbm12%
      <17.28><20.74><24.88> bbm17}{}
\DeclareFontShape{U}{bbm}{m}{sl}
   {  <5> <6> <7> bbmsl8%
      <8> <9> <10> <12> gen * bbmsl
      <10.95> bbmsl10%
      <14.4> <17.28> <20.74> <24.88> bbmsl12}{}
\DeclareFontShape{U}{bbm}{bx}{n}
   {  <5> <6> <7> <8> <9> <10> <12> gen * bbmbx
      <10.95> bbmbx10%
      <14.4> <17.28> <20.74> <24.88> bbmbx12}{}
\DeclareFontShape{U}{bbm}{bx}{sl}
   {  <5> <6> <7> <8> <9> <10> <10.95> <12> <14.4> <17.28>%
      <20.74> <24.88> bbmbxsl10}{}
\DeclareFontShape{U}{bbm}{b}{n}
   {  <5> <6> <7> <8> <9> <10> <10.95> <12> <14.4> <17.28>%
      <20.74> <24.88> bbmb10}{}

 \DeclareFontShape{U}{bbm}{m}{n}{
  <4.25> sfixed*bbm5
  <5> <6> <7> <8> <9> <10> <12> gen * bbm
  <8.5> sfixed*bbm8
  <10.5> sfixed*[10.95]bbm10
  <10.95> bbm10
  <14.4> bbm12
  <17.28> <20.74> <24.88> bbm17
}{}
\usepackage{mathtools}
\usepackage{mdframed} %
\usepackage{xspace}
\usepackage{booktabs}
\usepackage{mparhack} %

\usepackage{tikz}
\usetikzlibrary{decorations.pathreplacing,calligraphy,decorations.pathmorphing,positioning,arrows.meta,decorations.markings}
\tikzstyle{state} = [circle, draw, black, line width = 0.3mm, minimum size = 7mm, inner sep = 1mm]
\tikzstyle{transition} = [-{Stealth[width=1.5mm, length=2mm]}, black, line width = 0.3mm]
\tikzstyle{return} = [-{Stealth[width=1.5mm, length=2mm]}, red, line width = 0.2mm]

\usepackage[colorinlistoftodos]{todonotes}
\usepackage[most]{tcolorbox}

\title{Reachability with One Bounded Counter is PSPACE-Complete with One State}

\author{Weijun Chen}{BASICS, Shanghai Jiao Tong University, China}{cwj2018@sjtu.edu.cn}{https://orcid.org/0009-0007-2611-0338}{}

\author{Bo Fu}{BASICS, Shanghai Jiao Tong University, China\and \url{http://mosms.github.io}}{fubo0970@sjtu.edu.cn}{https://orcid.org/0009-0002-6513-8935}{}

\author{Yuxi Fu}{BASICS, Shanghai Jiao Tong University, China}{fu-yx@cs.sjtu.edu.cn}{https://orcid.org/0000-0001-6429-7550}{}

\author{Henry Sinclair-Banks}{Max Planck Institute for Software Systems (MPI-SWS), Kaiserslautern, Germany \and \url{http://henry.sinclair-banks.com}}{hsb@mpi-sws.org}{https://orcid.org/0000-0003-1653-4069}{\flag[\marginparwidth]{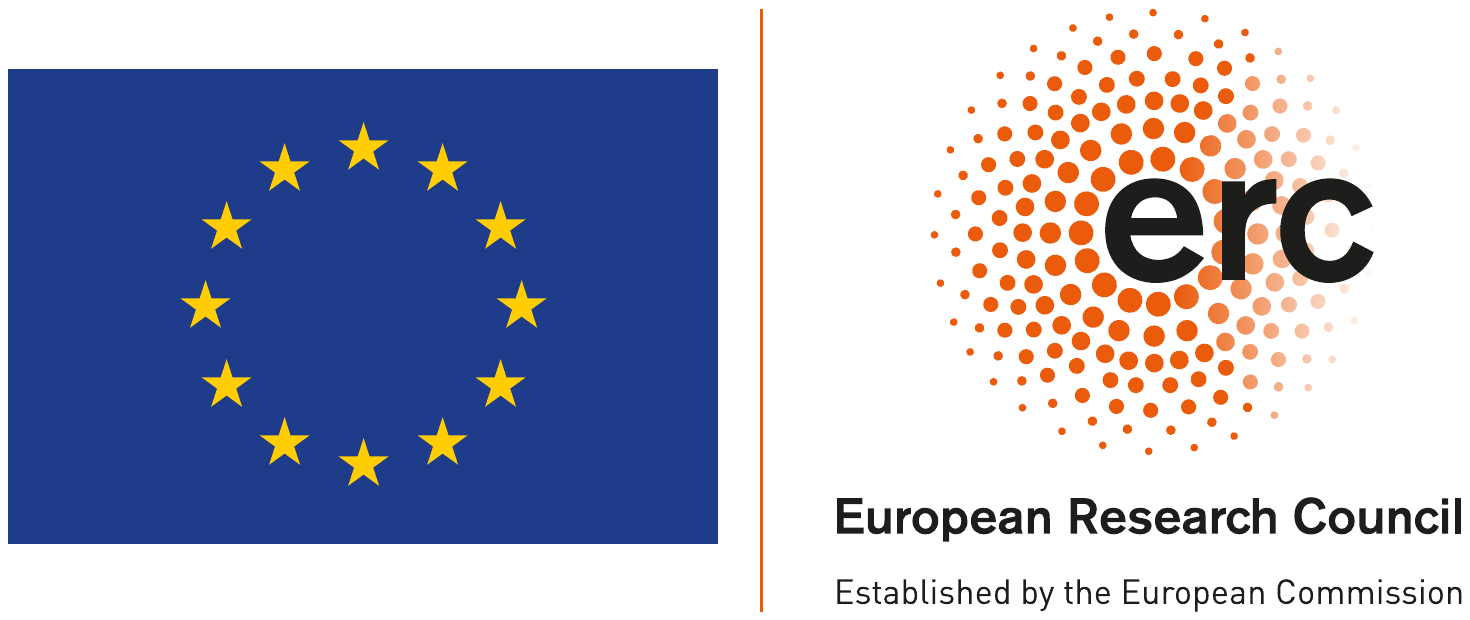}Funded by the European Union (ERC, FINABIS, 101077902). Views and opinions expressed are however those of the author(s) only and do not necessarily reflect those of the European Union or the European Research Council Executive Agency. Neither the European Union nor the granting authority can be held responsible for them.}

\author{Chengfeng Xue}{BASICS, Shanghai Jiao Tong University, China}{xcf123@sjtu.edu.cn}{}{}

\author{Yangluo Zheng}{University of Warsaw, Poland}{y.zheng4@uw.edu.pl}{https://orcid.org/0009-0000-1028-5458}{Supported by the European Research Council (ERC) grant POLARIS, agreement no. 101231447.}

\authorrunning{W.~Chen, B.~Fu, Y.~Fu, H.~Sinclair-Banks, C.~Xue, and Y.~Zheng} %

\Copyright{Weijun Chen, Bo Fu, Yuxi Fu, Henry Sinclair-Banks, Chengfeng Xue, and Yangluo Zheng} %



\category{} %

\relatedversion{} %

\funding{
Authors affiliated with ``BASICS, Shanghai Jiao Tong University, China'' are supported by the NSFC grant no. 62572319.
}

\acknowledgements{We would like to thank the following people for insightful and inspiring conversations: Wojciech Czerwi\'{n}ski, {\L}ukasz Kami\'{n}ski, Jakub Kaszycki, S{\l}awomir Lasota, Huan Long, {\L}ukasz Orlikowski, Antoni Wi\'{s}niewski, Qizhe Yang, and Georg Zetzsche.}

\nolinenumbers %

\EventEditors{John Q. Open and Joan R. Access}
\EventNoEds{2}
\EventLongTitle{42nd Conference on Very Important Topics (CVIT 2016)}
\EventShortTitle{CVIT 2016}
\EventAcronym{CVIT}
\EventYear{2016}
\EventDate{December 24--27, 2016}
\EventLocation{Little Whinging, United Kingdom}
\EventLogo{}
\SeriesVolume{42}
\ArticleNo{23}

\newcommand{\Rr}{\mathcal{R}}

\newcommand{\Vv}{\mathcal{V}}
\newcommand{\Ww}{\mathcal{W}}
\newcommand{\Nn}{\mathcal{N}}
\newcommand{\Cc}{\mathcal{C}}
\newcommand{\IN}[1]{\textsf{in}(#1)}
\newcommand{\OUT}[1]{\textsf{out}(#1)}

\renewcommand{\Vec}[1]{\boldsymbol{#1}}
\newcommand{\set}[1]{\{#1\}}
\newcommand{\sset}{\subseteq}
\newcommand{\NN}{\mathbb{N}}
\newcommand{\ZZ}{\mathbb{Z}}
\newcommand{\norm}[1]{\lVert{#1}\rVert}
\newcommand{\onenorm}[1]{\norm{#1}_1}
\newcommand{\abs}[1]{\left|#1\right|}
\newcommand{\indicator}[1]{\mathbbm{1}[#1]}

\definecolor{hp}{HTML}{4a148c} %
\definecolor{bn}{HTML}{0056b3} %
\definecolor{fjy}{rgb}{0.99,0.78,0.07} %
\definecolor{yg}{HTML}{1b5e20} %

\newcommand{\run}{\xrightarrow{*}}
\newcommand{\eff}[1]{\ensuremath{\Delta(#1)}}
\newcommand{\enc}[1]{\textup{\textsc{enc}}(#1)}
\newcommand{\val}[1]{\mathit{val}(#1)}

\newcommand{\counter}[1]{\texttt{#1}}
\newcommand{\inc}[2]{#1\;\!\texttt{+=}\;\!#2}
\newcommand{\dec}[2]{#1\;\!\texttt{-=}\;\!#2}

\newcommand{\untrans}{\textsf{un}}
\newcommand{\extrans}{\textsf{ex}}
\newcommand{\brtrans}{\textsf{br}}
\newcommand{\swtrans}{\textsf{sw}}
\newcommand{\pathtrans}[1]{\textsf{path}(#1)}

\newcommand{\inctrans}[1]{\textsf{inc}_{#1}}
\newcommand{\testtrans}{\textsf{test}}
\newcommand{\rettrans}[1]{\textsf{ret}_{#1}}

\newcommand{\class}[1]{\ensuremath{\textnormal{\textsf{#1}}}}

\makeatletter
\@for\thmtype:=theorem,lemma,corollary,proposition,exercise,definition,conjecture,observation,example,note,remark,claim\do{%
    \expandafter\def\csname theH\thmtype\endcsname{\theHsection.\arabic{theorem}}}
\makeatother

\newtheoremstyle{problemstyle}{\topsep}{\topsep}{}{0pt}{\sffamily\bfseries}{}{5pt plus 1pt minus 1pt}%
  {\textcolor{lipicsGray}{$\blacktriangleright$}\nobreakspace\thmname{#1}.\thmnote{ #3}}
\theoremstyle{problemstyle}
\newtheorem*{problem}{Problem}

\global\mdfdefinestyle{attractattention}{linecolor = lipicsYellow, topline = false, bottomline= false, rightline = false, linewidth = 5pt}

\newcommand{\lipicsDescriptionKey}[1]{\textcolor{lipicsGray}{\sffamily\bfseries#1}}
\newcommand{\swsOneName}{SwsEven}
\newcommand{\swsTwoName}{SwsOdd}
\newcommand{\swsThreeName}{SwsEx}

\newcommand{\swsone}{\hyperlink{itm:swsOne}{\lipicsDescriptionKey{(\swsOneName)}}\xspace}
\newcommand{\swstwo}{\hyperlink{itm:swsTwo}{\lipicsDescriptionKey{(\swsTwoName)}}\xspace}
\newcommand{\swsthree}{\hyperlink{itm:swsThree}{\lipicsDescriptionKey{(\swsThreeName)}}\xspace}

\newcommand{\Split}{\operatorname{split}}

\newcommand{\proofmargin}[1]{%
    \leavevmode\begingroup
    \edef\proofmarginsep{\ifLineNumbers 6mm\else 0pt\fi}%
    \def\proofmargintext{\normalfont\scriptsize\textcolor{lipicsGray}{\textsf{Proof in Appendix~\ref{#1}}}}%
    \marginpar[\raggedleft\rightskip=\proofmarginsep\relax\proofmargintext]%
              {\raggedright\proofmargintext}%
    \endgroup\ignorespaces
}

\newtcolorbox{basicstodo}[2][orange]{%
    enhanced, arc=5pt, boxrule=0.5pt,
    colback=#1!20!white, colframe=#1!50!white,
    fontupper=\small, before upper={\small\textbf{#2: }},
    width=\linewidth, left=4pt, right=4pt, top=1pt, bottom=1pt,
    breakable
}
\definecolor{col1}{HTML}{0056b3} %
\definecolor{col2}{HTML}{1b5e20} %
\definecolor{col3}{HTML}{b71c1c} %
\definecolor{col4}{HTML}{4a148c} %
\definecolor{col5}{HTML}{e65100} %
\definecolor{col6}{HTML}{006064} %
\definecolor{col7}{HTML}{880e4f} %

\begin{document}

\maketitle

\begin{abstract}
In this paper, we prove that the following problem is~\class{PSPACE}-complete when all inputs are encoded in binary.
For a given natural number~$B$, an initial value $x \in [0,B]$, a target $y \in [0, B]$, and transitions $t_1, \ldots, t_n \in [-B, B]$, is it possible to reach $y$ from $x$ by repeatedly adding transitions whilst never leaving the interval $[0, B]$?
This lower bound improves Fearnley and Jurdzi\'{n}ski's \class{PSPACE} lower bound for reachability in bounded one-counter automata (2013) and resolves an open problem of Haase, Ouaknine, and Worrell (2015).

This bounded one-counter reachability problem is an important sub-problem of reachability in Vector Addition Systems \emph{without states} (VAS).
A $d$-dimensional VAS ($d$-VAS) consists of $d$~non-negative integer counters that can be additively updated by integer-vector transitions (and that are not explicitly bounded).
It has long been known that reachability in 1-VAS is \class{NP}-complete.
Recently, the community's understanding of $d$-VAS reachability has massively improved.
In 2026, the problem has been proved to be \class{PSPACE}-hard for $d \geq 3$ by Kami\'{n}ski and Lasota, and in \class{PSPACE} for $d \leq 5$ by Chen, B.~Fu, and Y.~Fu.
A corollary of our main result is the fact that reachability in 2-VAS is also \class{PSPACE}-complete.
This closes a line of research into low-dimensional VAS reachability.

 \end{abstract}

\vskip\topmattervskip\baselineskip\noindent
\textcolor{lipicsGray}{\fontsize{9}{12}\sffamily\bfseries AI usage disclosure\enskip}
{\small ChatGPT and Codex were used to assist with mathematical exploration, candidate proof generation, proof checking, and manuscript preparation. 
The authors take full responsibility for the content of this paper, including the mathematical content and its correctness.}

\newpage

\section{Introduction}
\label{sec:introduction}

A wide variety of business processes, chemical reaction networks, concurrent systems, hardware systems, and real-time systems can have their behaviours described by labelled finite-state counter automata.
The parameters of these systems may be encoded by finitely many, say~$d$, natural numbers; the configuration of such a system is therefore the current state paired with an integer vector of counter values.
One of the most popular kinds of counter automata is Vector Addition Systems with States (VASS), which are equivalent to Petri nets.
They are a fundamental model of concurrent systems that have been studied extensively for decades~\cite{Reisig2013}. 
These systems have transitions labelled with integer vectors that additively update the counters that must remain non-negative at all times.

A $d$-dimensional VASS $\Vv = (Q, T)$ consists of a finite set of control states $Q$ and a finite set of integer-vector labelled transitions in $T \sset Q \times  \ZZ^d \times Q$.
A configuration of a $d$-VASS consists of the current control state $p \in Q$ and the current non-negative counter values $\Vec{x} \in \NN^d$, denoted by $p(\Vec{x})$.
Reachability in VASS is an important algorithmic problem that asks whether a given target configuration $q(\Vec{y})$ can be reached from a given initial configuration $p(\Vec{x})$ in a given VASS $\Vv$. 
Importantly, the counters must remain non-negative at all times during the computation. 
Many formal methods and logic problems reduce to or are inter-reducible with reachability in VASS; see~\cite{Schmitz16} for a selection of examples.

The first papers on this subject, dating back to the 1960s, studied a simpler model: Vector Addition Systems (VAS) without states~\cite{KarpM69,Lipton76,Rackoff78}.
A $d$-dimensional VAS ($d$-VAS) does not have any control states, and is therefore just specified by its integer-vector transitions; one can see $d$-VAS as $d$-VASS with one control state.
It is not difficult to argue that a $d$-VASS with state set $Q$ can be simulated by a $(d+\abs{Q})$-VAS: for each $q \in Q$, one can add a counter that indicates whether or not $q$ is the current control state.
This means that when the dimension is not fixed, reachability in VAS and VASS are equivalent.
Accordingly, most of the prior literature on reachability focusses on VASS (in general). 

Reachability in VASS is ``hard'' in two senses: it is highly computationally complex and it is challenging to study.
The decidability of reachability was first settled in 1981 by Mayr~\cite{Mayr81,Mayr84}, with subsequent improvements by Kosaraju~\cite{Kosaraju82} and Lambert~\cite{Lambert92}.
Almost forty years later, in 2019, Leroux and Schmitz proved that reachability in VASS had at most Ackermannian complexity~\cite{LerouxS19}.
Two years later, Leroux~\cite{Leroux21} as well as Czerwi\'{n}ski and Orlikowski~\cite{CzerwinskiO21} independently provided matching Ackermannian lower bounds.

When the dimension~$d$ is fixed to the same constant, the equivalence of reachability in $d$-VAS and $d$-VASS no longer holds. 
Furthermore, the complexity of reachability also depends on whether the given transition updates, initial configuration, and target configuration are encoded in unary or binary.
Plenty of work has been dedicated to determining the complexity of both reachability in $d$-VAS and reachability in $d$-VASS with both unary and binary encodings~\cite{CzerwinskiLLLM19,CzerwinskiLLLM20,Dubiak20,BlondinEFGHLMT21,CzerwinskiO22,ChistikovCMOSW24,CzerwinskiJLO25,BiziereCGLMOPS26,ChenFZ26,KaminskiL26}.

The complexity of reachability in fixed-dimension VASS is mostly unclear.
Currently,\footnote{Very recently, reachability in binary 3-VASS has been claimed to be \class{PSPACE}-complete~\cite{WangT26,ChenFFLXYZ26}, and new complexity bounds have been announced for higher fixed dimensions~\cite{OpenVASS}.} the only known complete complexity results are for dimensions one and two.
Reachability in 1-VASS is \class{NL}-complete with unary encoding~\cite{ValiantP75} and~\class{NP}-complete with binary encoding~\cite{HaaseKOW09}, and reachability in 2-VASS is \class{NL}-complete with unary encoding~\cite{EnglertLT16,BlondinEFGHLMT21} and \class{PSPACE}-complete with binary encoding~\cite{FearnleyJ15,BlondinFGHM15}.

The complexity of reachability in fixed-dimension VAS (without states) is somewhat better understood. 
This is partially due to a tighter simulation result of Hopcroft and Pansiot.
They proved that $(d+3)$-VAS can simulate $d$-VASS by showing that three natural-valued (VAS) counters can be used to simulate the underlying directed graph of states and transitions of a given VASS~\cite{HopcroftP79}.
This means that one can immediately transfer some lower bounds from VASS to VAS: reachability is \class{NL}-hard for unary 3-VAS, \class{NP}-hard for binary 4-VAS, and~\class{PSPACE}-hard for binary 5-VAS.
In the last two years, there has been a surge of complexity results for low-dimension VAS reachability.
In particular, the state-of-the-art (before this paper) is that reachability in unary $d$-VAS is in~\class{TC${}^0 \sset$ L} for $d=1$, and is \class{NL}-complete for $d = 3, 4, 5$; and for binary encoding the problem is~\class{NP}-complete for $d=1$, and is \class{PSPACE}-complete for $d=3,4,5$.
See~\cref{fig:table-of-results} for more details including precise references to known lower and upper bounds.

\begin{figure}
    \centering
\begin{tikzpicture}
    \def\d{1}
    \def\u{4.75}
    \def\b{10.25}

    \def\h{-0.5}
    \node at (\u, \h-0.2) {Unary Encoding};
    \node at (\b, \h-0.2) {Binary Encoding};
    \draw[line width = 0.3mm] (0,-1) -- (13,-1);

    \fill[orange, opacity = 0.25] (0, -2) rectangle (13, -3);

    \def\h{-1.5}
    \node at (\d, \h) {1-VAS};

    \node at (\u, \h+0.2) {in \class{TC${}^0$} $\sset$ \class{L}};
    \node[scale=0.8] at (\u, \h-0.25) {Corollary of~\cite{ElberfeldJT12} (see~\cref{app:reach-unary-1VAS})};
    
    \node at (\b, \h+0.2) {\class{NP}-complete};
    \node[scale=0.8] at (\b, \h-0.25) {Folklore};
    \draw[line width = 0.3mm] (0,\h-0.5) -- (13,\h-0.5);

    \def\h{-2.5}
    \node at (\d, \h) {2-VAS};

    \node at (\u, \h+0.2) {\class{NL}-complete};
    \node[scale=0.8] at (\u-1.2, \h-0.25) {This paper};
    \node[scale=0.8] at (\u+1.2, \h-0.25) {\cite[Corollary~17]{EnglertLT16}};
    \draw[line width = 0.3mm] (0,\h-0.5) -- (13,\h-0.5);
    
    \node at (\b, \h+0.2) {\class{PSPACE}-complete};
    \node[scale=0.8] at (\b-1.2, \h-0.25) {This paper};
    \node[scale=0.8] at (\b+1.2, \h-0.25) {\cite[Theorem~2]{BlondinFGHM15}};
    \draw[line width = 0.3mm] (0,\h-0.5) -- (13,\h-0.5);

    \def\h{-3.5}
    \node at (\d, \h) {3-VAS};

    \node at (\u, \h+0.2) {\class{NL}-complete};
    \node[scale=0.8] at (\u-1.2, \h-0.25) {\cite[Lemma~2.1]{HopcroftP79}};
    \node[scale=0.8] at (\u+1.2, \h-0.25) {\cite[Corollary~3]{CzerwinskiJLO25}};
    \draw[line width = 0.3mm] (0,\h-0.5) -- (13,\h-0.5);
    
    \node at (\b, \h+0.2) {\class{PSPACE}-complete};
    \node[scale=0.8] at (\b-1.2, \h-0.25) {\cite[Theorem~1]{KaminskiL26}};
    \node[scale=0.8] at (\b+1.2, \h-0.25) {\cite[Corollary~3]{CzerwinskiJLO25}};
    \draw[line width = 0.3mm] (0,\h-0.5) -- (13,\h-0.5);

    \def\h{-4.5}
    \node at (\d, \h) {4-VAS};

    \node at (\u, \h+0.2) {\class{NL}-complete};
    \node[scale=0.8] at (\u-1.2, \h-0.25) {\emph{From~3-VAS}};
    \node[scale=0.8] at (\u+1.2, \h-0.25) {\cite[Theorem~1.2]{ChenFZ26}};
    \draw[line width = 0.3mm] (0,\h-0.5) -- (13,\h-0.5);
    
    \node at (\b, \h+0.2) {\class{PSPACE}-complete};
    \node[scale=0.8] at (\b-1.2, \h-0.25) {\emph{From~3-VAS}};
    \node[scale=0.8] at (\b+1.2, \h-0.25) {\cite[Theorem~1.2]{ChenFZ26}};
    \draw[line width = 0.3mm] (0,\h-0.5) -- (13,\h-0.5);

    \def\h{-5.5}
    \node at (\d, \h) {5-VAS};

    \node at (\u, \h+0.2) {\class{NL}-complete};
    \node[scale=0.8] at (\u-1.2, \h-0.25) {\emph{From~3-VAS}};
    \node[scale=0.8] at (\u+1.2, \h-0.25) {\cite[Theorem~1.1]{ChenFF26}};
    \draw[line width = 0.3mm] (0,\h-0.5) -- (13,\h-0.5);
    
    \node at (\b, \h+0.2) {\class{PSPACE}-complete};
    \node[scale=0.8] at (\b-1.2, \h-0.25) {\cite[Corollary 10]{FearnleyJ15}};
    \node[scale=0.8] at (\b+1.2, \h-0.25) {\cite[Theorem~1.1]{ChenFF26}};
    \draw[line width = 0.3mm] (0,\h-0.5) -- (13,\h-0.5);
\end{tikzpicture}     \caption{
        The complexity of reachability in low-dimensional unary and binary VAS.
        Each cell of the table contains the known complexity bounds and two citations. 
        The left and right citations point to the first times the respective lower and upper bounds were obtained.
        The orange shaded cells highlight two new lower bounds presented in this paper.
    }
    \label{fig:table-of-results}
\end{figure}

\begin{figure}
    \centering
\begin{tikzpicture}
    \def\sep{0.9}
    \draw[line width = 0.2mm] (0, 0) -- (\sep*13, 0);
    \draw[line width = 0.2mm] (0*\sep, 0.2) -- node[below = 0.2] {$0$} (0*\sep, -0.2);
    \foreach \i in {0,...,13} {
        \draw[line width = 0.2mm] (\sep*\i, 0.15) -- (\sep*\i, -0.15);
    }
    \draw[line width = 0.2mm] (13*\sep, 0.2) -- node[below = 0.2] {$B=13$} (13*\sep, -0.2);
    \node[fill = gray, circle, inner sep = 0.7mm] (n13) at (\sep*13, 0) {};

    \node[fill = blue, circle, inner sep = 0.7mm] (n0) at (\sep*0, 0) {};
    \node[scale=0.8, blue] at (\sep*0, 0.4) {$x = 0$};

    \node[fill = red, circle, inner sep = 0.7mm] (n1) at (\sep*1, 0) {};
    \node[scale=0.8, red] at (\sep*1, 0.4) {$y = 1$};

    \node[fill = gray, circle, inner sep = 0.7mm] (n10) at (\sep*10, 0) {};\node[fill = gray, circle, inner sep = 0.7mm] (n4) at (\sep*4, 0) {};

    \node[fill = gray, circle, inner sep = 0.7mm] (n10) at (\sep*10, 0) {};

    \draw[gray, line width = 0.2mm, postaction={decorate}, decoration={markings, mark=at position 0.4 with {\arrow{>}}}] (n0) to[bend left = 12] node[pos = 0.35, above, scale = 0.8, gray] {$+13$} (n13);
    \draw[gray, line width = 0.2mm, postaction={decorate}, decoration={markings, mark=at position 0.4 with {\arrow{>}}}] (n13) to[bend left = 10] node[pos = 0.35, below, scale = 0.8] {$-9$} (n4);
    \draw[gray, line width = 0.2mm, postaction={decorate}, decoration={markings, mark=at position 0.55 with {\arrow{>}}}] (n4) to[bend left = 10] node[pos =0.48,  above, scale = 0.8, gray] {$+6$} (n10);
    \draw[gray, line width = 0.2mm, postaction={decorate}, decoration={markings, mark=at position 0.64 with {\arrow{>}}}] (n10) to[bend left = 10] node[pos = 0.61, below, scale = 0.8, gray] {$-9$} (n1);
\end{tikzpicture}     \caption{
        A positive instance of reachability in a bounded 1-VAS with bound $B = 13$, transitions $\set{-9, 6, 13}$, starting value $x=0$ (\textcolor{blue}{blue}), and target value $y=1$ (\textcolor{red}{red}).
        Notice that this instance would be negative if the target were instead $y = 2$. 
    }
    \label{fig:bounded-1vas-example}
\end{figure}
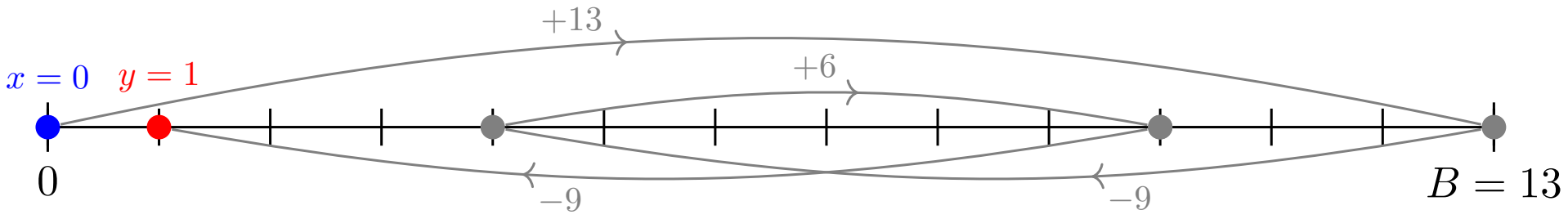

\raggedbottom
This paper examines the complexity of reachability in 2-VAS.
In fact, our main result concerns bounded 1-VAS, a key subclass of 2-VAS.
Bounded VAS differ, as expected, from VAS in that one specifies a natural number $B$ that upper-bounds the possible counter values.
Reachability in bounded 1-VAS has a simple combinatorial description: given a bounded segment of the natural numbers $\{0, 1, \ldots, B\}$, a collection of integer transitions $t_1, \ldots, t_n \in [-B, B]$, as well as starting and target values $x, y \in [0, B]$, decide whether it is possible to reach $y$ from $x$ by iteratively adding transitions whilst never leaving the interval $[0, B]$.
See an example in~\cref{fig:bounded-1vas-example}.

The precise complexity of reachability in binary-encoded bounded 1-VAS was left as an open problem by Haase, Ouaknine, and Worrell when they asked whether the problem was \class{NP}-complete~\cite[Section~5]{HaaseOW16}.
The problem can easily be placed in~\class{PSPACE} and proved to be \class{NP}-hard. 
The \class{PSPACE}~upper bound comes from the observation that one can non-deterministically explore the bounded configurations using $O(\log(B+2))$ space (and~\class{NPSPACE}~$=$~\class{PSPACE}~\cite{Savitch1970}).
The \class{NP}~lower bound comes from an unbounded subset sum reduction: from an instance of unbounded subset sum $(x_1, \ldots, x_n, T) \in \NN^{n+1}$ with $x_1, \ldots, x_n \leq T$, consider the bounded interval $\set{0, 1, \ldots, T}$ and transitions $t_1 = x_1, \ldots, t_n = x_n$ with the starting number $0$ and target number $T$.
The number of times each item $x_i$ is selected corresponds exactly with the number of times each transition $t_i$ is taken.
The question of the complexity of reachability in bounded 1-VAS can be framed as: is the problem more like a puzzle (there are easy-to-check solutions) or more like a game (one seemingly has to consider the tree of all possible runs)?

\flushbottom

Parameters of real-world systems rarely attain exceedingly large values and there is often a hard capacity limit, say on the size of the registers or on the volume of available resources.
In different settings, boundedness is either a property (something implicitly given by the system) or a constraint required by the system. 
Both flavours of boundedness have long been studied for VASS and Petri nets~\cite{KarpM69,Hack72,Lipton76,JonesLL77,Rackoff78,RosierY86,ChengEP95}. 
In this paper, we are concerned more with systems that are explicitly bounded; reachability in bounded VASS specifies the bound in the input and asserts that counters cannot exceed the bound. 
In 2013, Fearnley and Jurdzi\'{n}ski proved that subset-sum games, a \class{PSPACE}-hard quantified variant of subset-sum, efficiently reduce to reachability in bounded 1-VASS~\cite{FearnleyJ15}.
An outstanding corollary of this result is that reachability in bounded $d$-VASS is \class{PSPACE}-complete with binary encoding, regardless of whether $d \geq 1$ is fixed or not.
Reachability in bounded VASS has been used before to obtain lower bounds for other problems.
Most notably, reachability in bounded VASS efficiently reduces to reachability in timed automata~\cite{HaaseOW16} (in particular, reachability in bounded 1-VASS reduces to reachability in two-clock timed automata).

\paragraph*{Main results and technical overview}

In this paper, we determine the complexity of reachability in binary- and unary-encoded 2-VAS.
In particular, we resolve the open problem of Haase, Ouaknine, and Worrell~\cite{HaaseOW16} about the complexity of reachability in bounded 1-VAS.
\begin{theorem} \label{main-theorem}
    Reachability in binary bounded 1-VAS is \class{PSPACE}-complete. 
\end{theorem}

As mentioned earlier, bounded 1-VAS is a key subclass of 2-VAS.
For a given bounded 1-VAS $\Vv$ with bound $B$ and transitions $T \sset [-B,B]$, a 2-VAS $\Ww$ can be constructed that simulates $\Vv$ as follows: for each transition $t \in T$, add the transition $(t, -t)$ to $\Ww$.
The 2-VAS~$\Ww$ maintains the invariant that the sum of its two counters is constant. 
Therefore, any run from $x$ in $\Vv$ remains in the bounded interval $[0,B]$ if and only if the corresponding run from $(x, B-x)$ in $\Ww$ remains non-negative on both counters. 
Accordingly, as a direct corollary of~\cref{main-theorem}, we determine the complexity of reachability in binary 2-VAS.

\begin{restatable}{corollary}{corMainCorollary} \label{main-corollary}
    \proofmargin{app:main-corollary}
    Reachability in binary 2-VAS is \class{PSPACE}-complete.
\end{restatable}

\begin{figure}
    \centering
\begin{tikzpicture}
    \def\x{-2}   
    \def\y{1}
    \draw[line width = 0.4mm, rounded corners = 5, fill = fjy!20] (\x-1.7, \y+0.3) rectangle (\x+1.7, \y-0.3);
    \node at (\x, \y) {Subset-sum games};

    \def\x{6}   
    \def\y{1}
    \draw[line width = 0.4mm, rounded corners = 5, fill = bn!20] (\x-3.8, \y+0.3) rectangle (\x+3.8, \y-0.3);
    \node at (\x, \y) {Reachability in layered 1-$\ZZ$VASS with returns};
    
    \def\x{-1}   
    \def\y{-0.5}
    \draw[line width = 0.4mm, rounded corners = 5, fill = yg!20] (\x-2.7, \y+0.3) rectangle (\x+2.7, \y-0.3);
    \node at (\x, \y) {Reachability in bounded VASS};

    \def\x{7.1}
    \def\y{-0.5}
    \draw[line width = 0.4mm, rounded corners = 5, fill = orange!20] (\x-2.7, \y+0.3) rectangle (\x+2.7, \y-0.3);
    \node at (\x, \y) {Reachability in bounded 1-VAS};

    \draw[-{Stealth[width=2mm, length=3mm]}, black, line width = 0.4mm] (-0.3, 1) -- node[pos = 0.5, above, scale = 0.75] {log-space reduces to} node[pos = 0.5, below, scale = 0.8] {(\cref{sec:ssg-to-intermediates})} (2.2, 1);

    \draw[-{Stealth[width=2mm, length=3mm]}, black, line width = 0.4mm] (8.2, 0.7) -- node[pos = 0.45, left, scale = 0.8] {log-space reduces to} node[pos = 0.45, right, scale = 0.8] {(\cref{sec:reduction-to-VAS})} (8.2, -0.2);

    \draw[-{Stealth[width=2mm, length=3mm]}, black, line width = 0.4mm] (4.4, -0.5) -- node[pos = 0.5, above, scale = 0.8] {log-space reduces to} node[pos = 0.5, below, scale = 0.8] {\emph{(trivial)}} (1.7, -0.5);

    \draw[-{Stealth[width=2mm, length=3mm]}, black, line width = 0.4mm] (-2, -0.2) -- node[pos = 0.45, right, scale = 0.8] {log-space reduces to} node[pos = 0.45, left, scale = 0.8] {(\cref{sec:bounded-vass-to-ssg})} (-2, 0.7);
    
\end{tikzpicture}     \caption{
        A diagram summarising the main technical approach of this paper.
        \class{PSPACE}-completeness of reachability in bounded VASS with not necessarily fixed dimension was known (in fact there is a straightforward direct reduction from polynomial-space Turing machine reachability); its log-space equivalence with subset-sum games and reachability in bounded 1-VAS was not known.
    }
    \label{fig:reduction-chain}
\end{figure}
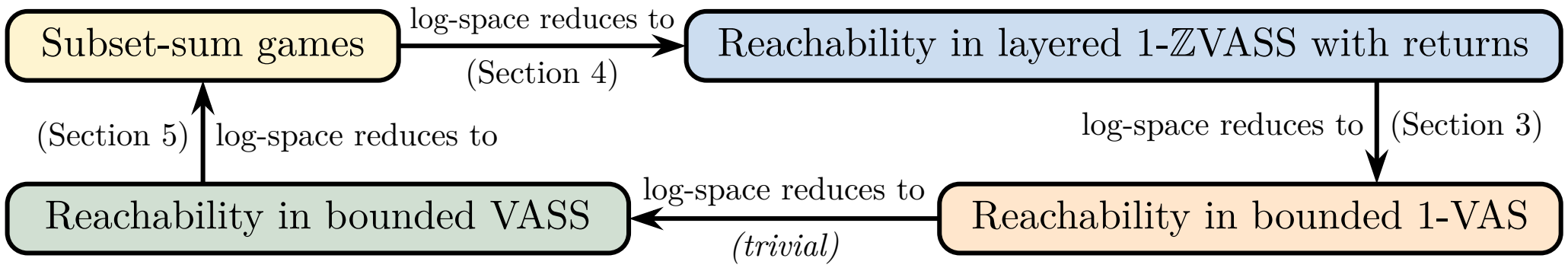

We prove~\cref{main-theorem} with the help of intermediate problems and models: subset-sum games, layered VASS with nested zero-testing returns, and layered integer 1-VASS with returns (the latter two are newly introduced in this paper).
We can summarise our approach to proving~\cref{main-theorem} in~\cref{fig:reduction-chain}.

Layered 1-$\ZZ$VASS with returns is the key intermediate model that we use to prove~\class{PSPACE}-hardness of reachability in bounded 1-VAS.
A layered 1-$\ZZ$VASS with returns is a vector addition system with one integer counter whose underlying graph of states and ``ordinary transitions'' is layered (i.e.~it is directed and acyclic, and each edge goes from one layer to the next). 
There are also designated source and terminal states and special ``return transitions'' from the terminal state back to the source state, which, importantly, perform tests on the sign of the counter before and after adding a ``return value'' to the counter.
Without special return transitions, reachability in acyclic VASS can trivially be placed in~\class{NP}; the return transitions are critical for the complexity of reachability.

In~\cref{sec:reduction-to-VAS}, we prove that bounded 1-VAS can simulate layered 1-$\ZZ$VASS with returns.
We will show that the semantics of special return transitions implicitly bounds the counter and enables the main idea of the reduction: encode (i) the counter value, (ii) the current layer number, and (iii) the current vertex number into one natural number using different orders of magnitude.
The lower bound ($\geq 0$) and upper bound ($\leq B$) of the bounded 1-VAS allow us, in some way, to enforce that runs in the bounded 1-VAS correspond to a series of simple cycles of the layered 1-$\ZZ$VASS, and to mimic the semantics of the returns.

In~\cref{sec:ssg-to-intermediates}, we prove that layered 1-$\ZZ$VASS with returns can simulate subset sum games. 
Here, we introduce yet another intermediate model: layered VASS with nested zero-testing returns.
As the name suggests, this intermediate model has multiple non-negative counters, its states and ordinary transitions form a layered graph, and there are special nested zero-testing transitions (back to the designated source state).
Layered VASS with nested zero-testing returns are  comparable to Fearnley and Jurdzi\'{n}ski's intermediate model ``counter-stack automata'' that are used to prove~\class{PSPACE}-hardness of reachability in bounded 1-VASS~\cite{FearnleyJ15}. 
Like Fearnley and Jurdzi\'{n}ski, we use nested tests and the automata structure to prove that runs correspond to winning strategies for the existential player in the subset-sum game. 
The constructed layered VASS with nested zero-testing returns is ``safe'' (its counters are implicitly bounded).
This allows us to encode all counters radix-style into different orders of magnitude of a single natural number.
This, in turn, yields a layered 1-$\ZZ$VASS with returns; the semantics of its returns are exploited for the faithful simulation of the nested zero-testing returns.

\subparagraph{Unary 2-VAS.}
Reachability in unary 2-VASS is known to be in~\class{NL}~\cite{EnglertLT16, BlondinEFGHLMT21}.
In~\cref{sec:unary2vas-NL-complete}, we present our second main contribution: a matching~\class{NL} lower bound for reachability in 2-VAS (without states).

\begin{restatable}{theorem}{unaryTwoVAS} \label{thm:unary-2vas}
    Reachability in unary 2-VAS is \class{NL}-complete.
\end{restatable}

There are three neighbouring \class{NL} lower bounds for reachability in unary 2-VASS, unary 3-VAS, and unary bounded 2-VAS.
For unary 2-VASS, the lower bound is trivial: even without counters, hardness comes from reachability in directed graphs.
For unary 3-VAS and unary bounded 2-VAS, the idea is to simulate the states and transitions using three counters and two bounded counters, respectively.
In each of these simulations, the transition updates are polynomially bounded in the number of states being simulated~\cite{HopcroftP79,Kaszycki26}.

Naturally, our lower bound is an improvement of these three results and, on first inspection, it appears that our~\class{NL} lower bound would provide a new way to simulate control states with just two counters.
This, however, is not possible, as is explained in the following remark.

\begin{remark} 
\label{rem:three-counters-simulate-states}
    It is not possible to simulate arbitrary (directed) state-control with fewer than three counters. 
    This follows from two facts presented in Hopcroft and Pansiot's seminal work on 5-VAS~\cite{HopcroftP79}.
    The authors presented a two-state 3-VASS with non-semilinear reachability sets~{\cite[Lemma 2.8]{HopcroftP79}}.
    Thus, if one could simulate arbitrary directed graphs with two natural-valued (VAS) counters, then one could construct a 5-VAS with non-semilinear reachability sets.
    This contradicts the fact that all 5-VAS have semilinear reachability sets~\cite[Theorem~3.15]{HopcroftP79}.
\end{remark}

Even with this remark, we obtain our~\class{NL} lower bound via a layered graph reachability reduction. 
The idea is similar in spirit to Hopcroft and Pansiot's three-counter simulation of states~\cite{HopcroftP79} and Kaszycki's simulation of states with two bounded counters~\cite{Kaszycki26}.
In our reduction, for each edge in the layered graph, we add a corresponding transition to the 2-VAS.
We encode the current layer number and vertex number in a variety of ways onto different orders of magnitude of the two counters to ensure that runs in the 2-VAS correspond to paths through the layered graph.
The catch, with respect to~\cref{rem:three-counters-simulate-states}, is that our simulation only works for acyclic graphs.  %
\section{Preliminaries}
\label{sec:preliminaries}

We define notations, models, and reachability problems relevant to this paper.

\subsection{Notation, Encodings and Reductions}

By $\ZZ$ and $\NN$, we denote the sets of \emph{integers} and \emph{naturals} (i.e., non-negative integers).
We write $\ZZ_{\le0}=\{z\in\ZZ\mid z\le0\}$ for the set of non-positive integers.
For integers $m,n$, we write $[m,n]\coloneqq\{i\in\ZZ\mid m\leq i\leq n\}$ and abbreviate $[1,n]$ to $[n]$.
In particular, $[0]=\emptyset$.
We use analogous notation for open and half-open intervals. For example, $[m, n) \coloneqq \{i\in\ZZ\mid m\leq i< n\}$.
For a proposition $\varphi$, let $\indicator{\varphi}$ be $1$ if $\varphi$ holds and $0$ otherwise.
For a vector $\Vec{x}\in\ZZ^d$, we denote its $i$-th coordinate by $x[i]$, for each $i\in[d]$.
For vectors $\Vec{x},\Vec{y}\in\ZZ^d$, we write $\Vec{x}\le\Vec{y}$ if $x[i]\le y[i]$ for every $i\in[d]$.
When the dimension $d$ is clear from the context, we write $\Vec{0} \coloneqq (0,\ldots,0)$ for the zero vector in $\ZZ^d$.
We use the norms
$\|\Vec{x}\|=\max_{i\in[d]}|x[i]|$ and
$\|\Vec{x}\|_1=\sum_{i=1}^d |x[i]|$.

Unless stated otherwise, integers are encoded in binary. In a unary VAS
instance we encode the absolute value of each transition entry and each
coordinate of the two given configurations in unary, recording signs separately. 
A numerical dimension in a problem name, as in $2$-VAS, is fixed. 
For general bounded VASS the dimension is part of the input.
We use $\mathsf{NL}$ and $\mathsf{PSPACE}$ for nondeterministic
logarithmic space and deterministic polynomial space, respectively.
We write $\leq_{\mathsf L}$ for many-one reducibility by a deterministic
logarithmic-space reduction.

\subsection{Vector Addition Systems}
Let $d\geq 1$. A \emph{$d$-dimensional vector addition system}
($d$-VAS) $\mathcal{V}$ is a finite set $T\subseteq\mathbb{Z}^d$ of
\emph{transitions}. Its \emph{configurations} are vectors in $\mathbb{N}^d$.
For $\Vec{a}\in T$, we write
$\Vec{x}\xrightarrow{\Vec{a}}_{\mathcal{V}}\Vec{y}$ if
$\Vec{y}=\Vec{x}+\Vec{a}$ and $\Vec{y}\in\mathbb{N}^d$.
A \emph{vector addition system with states} ($d$-VASS) is a pair
$\mathcal{V}=(Q,T)$ with a finite set $Q$ of \emph{control states} and
a finite set $T\subseteq Q\times\mathbb{Z}^d\times Q$ of transitions.
We write $p(\Vec{x})$ for a configuration
$(p,\Vec{x})\in Q\times\mathbb{N}^d$. A transition
$t=(p,\Vec{a},q)$, also written $p\xrightarrow{\Vec{a}}q$, induces the step
\[
  p(\Vec{x})\xrightarrow{t}_{\mathcal{V}}q(\Vec{y})
  \quad\Longleftrightarrow\quad
  \Vec{y}=\Vec{x}+\Vec{a}\in\mathbb{N}^d .
\]
The \emph{underlying graph} has an edge from $p$ to $q$ for each such
transition. A VAS is a one-state VASS with the state omitted.

\subparagraph{Paths and runs.}
A \emph{path} $\pi=t_1\cdots t_k\in T^*$ is a sequence of transitions
whose consecutive control states match. In a VAS every word over $T$ is
a path. We write $\pi[i]=t_i$. The \emph{length} of $\pi$ is
$|\pi|=k$ and its \emph{effect} is
$\Delta(\pi)=\sum_{i=1}^k\Delta(t_i)$, where $\Delta(t_i)$ is the
update vector of $t_i$. The empty path $\varepsilon$ has length zero
and effect $\Vec{0}$.
We write $c\xrightarrow{\pi}_{\mathcal{V}}c'$ if there is a sequence of configurations $c_0,\ldots,c_k$ with $c_0=c$, $c_k=c'$ and $c_{i-1}\xrightarrow{t_i}_{\mathcal{V}}c_i$ for every $i\in[k]$.
A path $\pi$ is enabled at a configuration $c$ if there exists
a configuration $c'$ such that
$c\xrightarrow{\pi}_{\Vv}c'$.
In this case, we say that $\pi$ induces a \emph{run} from $c$ to $c'$.
Whenever the initial configuration is clear from the context,
we identify a run with its underlying path.
For a path $\pi$ from $p$ to $q$ in a $d$-VASS, we have
\[
 p(\Vec{x})\xrightarrow{\pi}_{\mathcal{V}}q(\Vec{y})
 \quad\Longleftrightarrow\quad
 \Vec{y}=\Vec{x}+\Delta(\pi)
 \ \text{ and }\ \Vec{x}+\Delta(\rho)\geq\Vec{0}
 \ \text{for every prefix $\rho$ of $\pi$}.
\]
We write $c\run_{\Vv}c'$ if there exists a run from $c$ to $c'$,
and say that $c'$ is reachable from $c$.
We write $c\xrightarrow{+}_{\Vv}c'$ if there exists a non-empty
run from $c$ to $c'$.
We omit the subscript $\Vv$ whenever it is clear from context.
\begin{problem} Reachability in $d$-VAS.
    \phantomsection\label{prob:vas-reachability}\hfill
    \begin{description}
        \item[\hspace{1.15em}Input:] A $d$-VAS $\Vv$ with transition set $T\subseteq\ZZ^d$ and two configurations $\Vec{x},\Vec{y}\in\NN^d$.
        \item[\hspace{1.15em}Question:] Does $\Vec{x}\run_\Vv\Vec{y}$ hold?
    \end{description}
\end{problem}

\subparagraph{Reachability sets and relations.}
The \emph{reachability set} of $c$ is
$\{c'\mid c\xrightarrow{*}_{\mathcal{V}}c'\}$. The \emph{reachability relation}
consists of all such pairs $(c,c')$.
A set in $\mathbb{N}^m$ is \emph{linear} if it has the form
$\Vec{b}+\mathbb{N}\Vec{p}_1+\cdots+\mathbb{N}\Vec{p}_k$
for a base $\Vec{b}$ and finitely many periods $\Vec{p}_i$ in $\mathbb{N}^m$.
A finite union of linear sets is \emph{semilinear}.
For a $d$-VAS, we view the reachability relation as a subset of $\mathbb{N}^{2d}$.

\subparagraph{Bounded variants.}
A \emph{bounded $d$-VASS} $\mathcal{V}=(Q,T,B)$ has a common bound
$B\in\mathbb{N}$. Every configuration along a run must belong to
$\mathcal{C}=Q\times[0,B]^d$. In a \emph{bounded $1$-VAS}
$\mathcal{V}=(T,B)$, we have $T\subseteq\mathbb{Z}$ and
$x\xrightarrow{a}_{\mathcal{V}}y$ precisely when $a\in T$ and
$x,y\in[0,B]$ satisfy $y=x+a$.
\begin{problem} Reachability in bounded 1-VAS. \hfill
    \begin{description}
        \item[\hspace{1.15em}Input:] A bounded 1-VAS $\Vv = (T, B)$ and two configurations $x, y \in [0,B]$.  
        \item[\hspace{1.15em}Question:] Does $x \run_\Vv y$ hold?
    \end{description}
\end{problem}
In a bounded $d$-VASS, every reachable pair admits a run of length less than
$|\mathcal{C}|=|Q|(B+1)^d$, since we can delete any segment between two
occurrences of the same configuration.

\subparagraph{Integer variants.}
An \emph{integer VASS} ($d$-$\mathbb{Z}$VASS) allows all counter vectors
in $\mathbb{Z}^d$. Every path from $p$ is then enabled at every $p(\Vec{x})$.

\subsection{Layered Graphs}
In this paper we focus on a special case of acyclic graphs, which are \emph{layered graphs}.
A finite directed graph $G=(V,E,s)$ with distinguished source $s$ is \emph{layered} if it admits a \emph{layer function}
$\ell:V\to\mathbb{N}$ with $\ell(s)=0$ and
$\ell(v)=\ell(u)+1$ for each $(u,v)\in E$. Let
$h=\max_{v\in V}\ell(v)$.
Notice that every path from $u$ to $v$ has length $\ell(v)-\ell(u)$. 
In particular, a path from $s$ to the last layer visits $h+1$ layers and uses $h$ edges.
From the computational perspective, we require that the layer function is explicitly given in unary for any layered graph.
\phantomsection\label{prob:layered-graph-reachability}%
Reachability in layered graphs is already \class{NL}-complete~\cite[Section~4]{DhayalSS17}.
In later sections we will introduce variants of the VASS model based on layered graphs; namely they are \emph{layered 1-$\ZZ$VASS with returns} in~\cref{sec:reduction-to-VAS}, and \emph{layered VASS with nested zero-testing returns} in~\cref{sec:ssg-to-intermediates}.
\section{Bounded 1-VAS can Simulate Layered Integer 1-VASS}
\label{sec:reduction-to-VAS}

How many additional counters does a VAS need to simulate the finite control of a VASS?
Hopcroft and Pansiot~\cite{HopcroftP79} showed that three suffice.
On the other hand, their example of a two-state 3-VASS with a non-semilinear reachability set rules out the simulation with only two extra counters,
as every reachability set of a 5-VAS is semilinear~\cite{HopcroftP79}.

When the underlying graph is simply a directed path, a single counter suffices to record the current state by counting the number of steps taken from the source.
More generally, in a layered graph, the number of steps taken from the source determines the current layer, which may contain several states.
In this section, we show how to encode the layer, the control state and the value of an integer counter in a single bounded counter.
We also allow return transitions from a distinguished state in the last layer back to the source, so that a run may traverse the layers repeatedly.

\subparagraph{Layered \texorpdfstring{1-$\ZZ$VASS}{1-ZVASS} with returns.}
A \emph{layered 1-$\ZZ$VASS with returns} is a tuple $(Q, T , s, f, R)$ where $(Q, T)$ is a 1-$\ZZ$VASS whose underlying graph is a layered graph with distinguished source $s \in Q$, while $f \in Q\setminus\{s\}$ is a distinguished state called the \emph{return state} that is on the layer with the greatest index, and $R \subseteq \mathbb{N}$ is the finite set of \emph{return values}.

The semantics of layered 1-$\ZZ$VASS with returns consists of two types of transitions.
\begin{enumerate}[(1)]
    \item Each ordinary transition $t = p \xrightarrow{a} q \in T$ induces a one-step transition of the form $p(x) \xrightarrow{t} q(y)$ where $y = x + a$ and $x, y \in \ZZ$.
    \item Each return value $r \in R$ induces return transitions $f(y) \xrightarrow{r} s(x)$ for $x = y + r$ if $y \le 0$ and $x \ge 0$.
\end{enumerate}
Moreover, at the source state $s$ we allow counter values only in $[0, \norm{R}]$ where $\norm{R} \coloneqq \max(R)$.
Accordingly, the space of valid configurations is
\begin{equation*}
    (Q \setminus \set{s,f}) \times \ZZ 
    \; \cup \;  
    \set{s} \times [0,\norm{R}] 
    \; \cup \; 
    \set{f} \times \ZZ_{\leq 0}.
\end{equation*} 

\begin{problem} Reachability in layered \texorpdfstring{1-$\ZZ$VASS}{1-ZVASS} with returns. \hfill
    \begin{description}
        \item[\hspace{1.15em}Input:] A layered \texorpdfstring{1-$\ZZ$VASS}{1-ZVASS} with returns $\Rr = (Q, T, s, f, R)$, and two counter values $x_1, x_2 \in [0, \norm{R}]$.  
        \item[\hspace{1.15em}Question:] Does $s(x_1) \run_\Rr s(x_2)$ hold?
    \end{description}
\end{problem}

\begin{mdframed}[style = attractattention] 
    For the rest of this section, we shall fix our attention on the layered 1-$\ZZ$VASS with returns $\Rr = (Q, T, s, f, R)$; suppose the vertices are layered by the function $\ell : Q \to [0, |Q|]$.
    We define $L$ to be the number of layers, $L \coloneqq \max_{q \in Q}(\ell(q)) + 1$.
    Furthermore, for convenience, let $\norm{T} := \max\{|a| : (p, a, q) \in T \text{ for some }p, q \in Q\}$, $\norm{R} \coloneqq \max(R)$, and $\norm{\Rr} \coloneqq 1 + \max\set{\norm{T}, \norm{R}, L}$.
\end{mdframed}

\subparagraph{Implicit bounds on the counter value.}
Here we show that in any configuration $q(y)$ reachable from a legal source $s(x)$, where $x \in [0, \norm{R}]$, we have a bound on the absolute value of $y$.
This bound will help us in encoding the configurations of $\Rr$ using a single bounded counter.
Let $\Cc \subseteq Q \times \ZZ$ denote the set of all configurations that are reachable from $s(x)$ for some $x \in [0, \norm{R}]$.

\begin{lemma}
    \label{lem:bounded-abs-counters-layered-1zvass}
    For any configuration $q(y) \in \Cc$, we have $\abs{y} \leq L \cdot \norm{\Rr}$.
\end{lemma}

\begin{proof}
    Note that any run $s(x) \run_\Rr q(y)$ can be factored into two segments $s(x) \xrightarrow{\pi}_\Rr s(x') \xrightarrow{\rho}_\Rr q(y)$ where $s(x')$ is the last configuration immediately following a return transition (otherwise $s(x') = s(x)$ if no return transition occurs). 
    By recalling the semantics of a return, one can easily derive $x' \in [0, \norm{R}]$. Since the suffix $\rho$ contains no return transitions, its length is at most $L - 1$ as $(Q, T)$ is layered.
    Therefore, the effect of $\rho$ satisfies 
    \begin{equation*}
        |\eff{\rho}| \le (L - 1) \cdot \norm{T} \le (L - 1) \cdot \norm{\Rr}.
    \end{equation*}
    Finally we conclude that $|y| \le |x'| + |\eff{\rho}| \le L \cdot \norm{\Rr}$.
\end{proof}

\subparagraph{Reduction to bounded 1-VAS.}
The purpose of the rest of this section is to prove the following lemma.

\begin{lemma} \label{lem:layered-1-zvass-to-bounded-1-vas}
    Reachability in layered 1-$\ZZ$VASS with returns log-space reduces to reachability in bounded 1-VAS (with binary encodings).
\end{lemma}

\subparagraph{Construction.}
We will now construct a bounded 1-VAS $\Vv = (V, B)$ from $\Rr$.
For convenience, we number the states $Q = \set{q_0, q_1, \ldots, q_n}$, where $q_0 = s$ and $q_n = f$.
The information stored in a configuration of $\Rr$ will be split into several numbers that will be carefully packed into a single natural number (i.e.\ a 1-VAS configuration) using multiple groups of orders of magnitude.
The counter value of $\Rr$ will be stored in the lowest group, the index of the current state will be stored in the second group, and the current layer number will be stored in the third group.

Let $M := 4(\norm{\Rr}^2 + 1)$.
It follows from the definition of $\norm{\Rr}$ that $4L \cdot \norm{\Rr}<M$.
We will define two functions based on the current state of $\Rr$.
First is the encoding of the state number: $\varsigma : Q \to \NN$ where, for every $1 \leq i \leq n$, $\varsigma(q_i) \coloneqq M^{i}$, and $\varsigma(q_0) \coloneqq 0$.
This value will be stored on the second group of orders of magnitude of $M$.
Second is the encoding of the layer number: $\lambda : Q \to \NN$ where $\lambda(q_i) \coloneqq \ell(q_i) \cdot 2M^{n+1}$.
In total, for a configuration $q_i(y)$ in $\Rr$, we use the encoding $\textsc{enc} : Q \times \ZZ \to \ZZ$ defined by $\enc{q_i(y)} \coloneqq \lambda(q_i) + \varsigma(q_i) + y$.
In particular, since $\ell(s) = 0$ and $\varsigma(s) = 0$, we have $\enc{s(x)} = x$.

\begin{figure}[htb]
    \centering
    \begin{tikzpicture}[font=\small, baseline]
        \def\w{0.7}
        \def\H{0.675}

        \draw[thick] (0,0) rectangle (2.0,\H);
        \node at (1.0,0.5*\H) {$2\ell(q_i)$};
        \node[above] at (1.0,\H) {$M^{n+1}$};

        \begin{scope}[shift={(2.0,0)}]
            \draw[thick] (0,0) rectangle (5*\w,\H);
            \foreach \k in {1,...,4} {
                \draw[thick] (\k*\w,0) -- (\k*\w,0.12);
                \draw[thick] (\k*\w,\H-0.12) -- (\k*\w,\H);
            }
            \node at (0.5*\w,0.5*\H) {$0$};
            \node at (1.5*\w,0.5*\H) {$0$};
            \node at (2.5*\w,0.5*\H) {$1$};
            \node at (3.5*\w,0.5*\H) {$0$};
            \node at (4.5*\w,0.5*\H) {$0$};

            \node[above] at (0.5*\w,\H) {$M^{n}$};
            \node[above] at (1.5*\w,\H) {$\cdots$};
            \node[above] at (2.5*\w,\H) {$M^{i}$};
            \node[above] at (3.5*\w,\H) {$\cdots$};
            \node[above] at (4.5*\w,\H) {$M^{1}$};
        \end{scope}

        \draw[thick] (2.0+5*\w,0) rectangle (2.0+5*\w+2.0,\H);
        \node at (2.0+5*\w+1.0,0.5*\H) {$y$};
        \node[above] at (2.0+5*\w+1.0,\H) {$M^{0}$};

        \draw[decorate,decoration={calligraphic brace,mirror,amplitude=4pt}, line width = 0.4mm] (0,-0.12) -- (1.98,-0.12) node[midway,below=6pt] {$\lambda(q_i)$};
        \draw[decorate,decoration={calligraphic brace,mirror,amplitude=4pt}, line width = 0.4mm] (2.02,-0.12) -- (2.0+5*\w,-0.12) node[midway,below=6pt] {$\varsigma(q_i)$};
    \end{tikzpicture}
    \caption{
        A graphical representation of the encoding of a layered 1-$\ZZ$VASS configuration $q_i(y)$ into a single natural number $\enc{q_i(y)}$ consisting of three groups of orders of magnitude storing the counter value $y$, the index of the current state, and the current layer number.
    }
    \label{fig:encoding-scheme}
\end{figure}
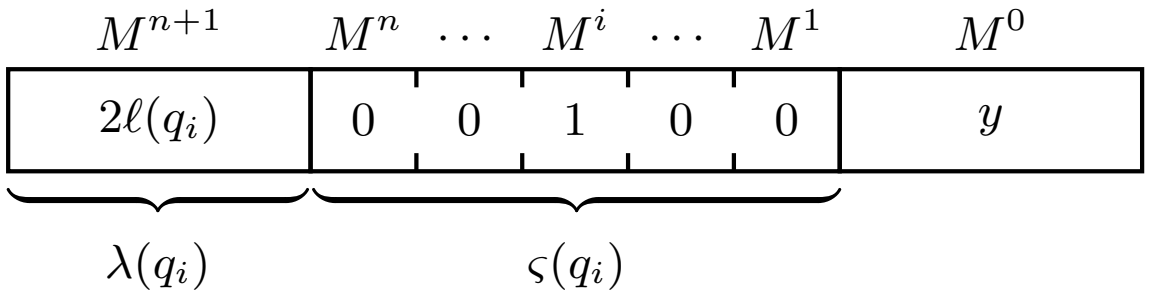

We define $B \coloneqq (4L + 1)M^{n + 1}$; this number $B$ is the counter bound of $\Vv$. 
The intuition behind the roles of $4L\cdot M^{n + 1}$ and $1 \cdot M^{n + 1}$ will become clear later in the proof.

Recall that $\Cc$ is the set of configurations in $\Rr$ reachable from a valid source. Our choice of $B$ ensures that for every configurations in $\Cc$ its encoding is a valid configuration in $\Vv$.

\begin{restatable}{claim}{clmReachableImpliesBounded} \label{clm:reachable-implies-bounded}
    \proofmargin{app:reachable-implies-bounded}
    Every configuration $q(y) \in \Cc$ satisfies $\enc{q(y)} \in [0, B]$.
\end{restatable}

We will now detail the transitions of $\Vv$; in total $\Vv$ will consist of $\abs{T} + \abs{R} + 1$ transitions; one ``standard transition'' for each $t \in T$, a single ``testing transition'', and a ``return transition'' for each $r \in R$.

For $t = (q_i, a, q_j) \in T$, we add a standard transition $\inctrans{t}$ that performs the expected update: add $a \in \ZZ$ to the lowest order group of magnitude, change the bit corresponding to the current state number, and increase the layer number by one: 
\begin{equation*}
    \inctrans{t} \coloneqq 2M^{n+1} + \varsigma(q_j) - \varsigma(q_i) + a.
\end{equation*}

The special testing transition $\testtrans$ is used to test whether the current configuration of $\Vv$ corresponds to one at the return state $f$ by adding the bound $B$ minus the encoding of the return state:
\begin{equation*}
    \testtrans \coloneqq B - (\lambda(f) + \varsigma(f)). %
\end{equation*}

Lastly, for each return value $r \in R$, we add a return transition $\rettrans{r}$ that is designed to restore the configuration back to one corresponding to $s(x)$: 
\begin{equation*}
    \rettrans{r} \coloneqq -B + r.
\end{equation*}

Intuitively speaking, the pair of transitions $\testtrans$ and $\rettrans{r}$ ensures that the simulated counter value is non-positive at $f$ and is then set to the correct encoding of the configuration after the return from $f$ to $s$.
Namely, the return transition $f(y) \xrightarrow{r} s(x)$ in $\Rr$ is split into two transitions in $\Vv$:
\begin{equation*} 
    \enc{f(y)} = \lambda(f) + \varsigma(f) + y
    \xrightarrow{\testtrans}
    B + y
    \xrightarrow{\rettrans{r}} 
    x = \enc{s(x)}.
\end{equation*}
Notice that after the $\rettrans{r}$ transition is taken from $B + y$, the configuration $y + r = x$ is reached. 
Recall that $s$ is assumed to be on the layer numbered 0, so $\lambda(s) = 0$, and recall $\varsigma(s) = 0$.
This means that $x = \lambda(s) + \varsigma(s) + x = \enc{s(x)}$.
Furthermore, notice that (i) the intermediate configuration after the testing transition satisfies $B + y \in [0,B]$, so we know that $y \leq 0$, and (ii) the configuration reached after the return transition satisfies $x \in [0,B]$, so we know that $y + r = x \geq 0$.

This completes the construction of $\Vv=(V,B)$, where
\[
    V=\set{\inctrans{t}:t\in T}
    \cup\set{\testtrans}
    \cup\set{\rettrans{r}:r\in R}.
\]

The following claim allows us to easily distinguish return transitions from standard transitions and the testing transition.

\begin{restatable}{claim}{clmTransitionSigns}
\label{clm:transition-signs}
    \proofmargin{app:transition-signs}
    All standard transitions and the testing transition have positive effect larger than $M^{n+1}$.
    All return transitions have negative effect. 
\end{restatable}

\subparagraph{Correctness.}
We will prove that runs in $\Rr$ are in correspondence with runs in $\Vv$.
We will first prove that we can trivially construct runs in $\Vv$ from a given run in $\Rr$.
Consider the map $h : T \cup R \to V^*$ from transitions in $\Rr$ to sequences of (at most 2) transitions in $\Vv$ defined by:
\begin{align*}
    h(t) & \coloneqq \inctrans{t}, \text{ for every $t \in T$, and} \\
    h(r) & \coloneqq \testtrans \, \rettrans{r}, \text{ for every $r \in R$}.
\end{align*}
We overload $h$ to be defined over runs $\rho \in (T \cup R)^*$; namely for $\rho = (\rho_1, \ldots, \rho_k)$, we define $h(\rho) \coloneqq h(\rho_1)\,\cdots\,h(\rho_k)$.

\begin{restatable}{lemma}{lemRunInLayeredZVASSToRunInBVASS} \label{lem:run-in-layered-zvass-to-run-in-bvass}
    \proofmargin{app:run-in-layered-zvass-to-run-in-bvass}
    If $s(x) \xrightarrow{\rho}_\Rr q(z)$ for some $x \in [0, \norm{R}]$, then $\enc{s(x)} \xrightarrow{h(\rho)}_\Vv \enc{q(z)}$.
\end{restatable}

\begin{proof}[Proof Sketch.]
    By induction on the length of $\rho$. We focus on the last transition $p(y) \xrightarrow{\tau}_\Rr q(z)$ of $\rho$. 
    If $\tau \in T$ is an ordinary transition of $\Rr$, then~\cref{clm:reachable-implies-bounded} guarantees that the encoding $\enc{q(z)} \le B$ is a valid counter value in $\Vv$, and thus $h(\tau) = \inctrans{\tau}$ is able to bring the counter value from $\enc{p(y)}$ to $\enc{q(z)}$.
    If $\tau \in R$ is a return transition, then $p = f$ must be the return state, and $q = s$ must be the source state.
    In this case it can be verified that $\enc{p(y)} \xrightarrow{\testtrans} B + y \xrightarrow{\rettrans{\tau}} y + \tau = \enc{s(y + \tau)} = \enc{q(z)}$.
\end{proof}

For the converse, we show that runs in $\Rr$ can be mapped to runs in $\Vv$ as well. We first consider a single ``block'' of a run which contains exactly one return transition at its ending.

\begin{lemma} \label{lem:ended-with-return}
    Suppose $x \in [0, \norm{R}]$ and $x \xrightarrow{\pi \, \rettrans{r}}_\Vv v$ where $\pi$ is a run without return transitions (i.e., $\rettrans{r}$ is the only negative transition).
    Then $s(v) \in \Cc$ and there exists a run $s(x) \xrightarrow{\rho}_\Rr s(v)$ such that $\pi \, \rettrans{r}$ can be reordered into $h(\rho)$.
\end{lemma}

\begin{proof}
    First, we prove that $\pi$ contains no more than $4L$ standard and testing transitions.
    Consider a standard transition for $t = (q_i, a, q_j) \in T$. Notice that
    \begin{equation*}
        \inctrans{t} 
        = 2M^{n+1} + \varsigma(q_j) - \varsigma(q_i) + a
        \ge 2M^{n+1} + 0 - M^n - M 
        > M^{n+1}.
    \end{equation*}
    For the testing transitions, recall that $f = q_n$ is in the layer with the greatest index, so $\lambda(f) = (2L-2) \cdot M^{n+1}$ and $\varsigma(f) = M^{n}$.
    Hence
    \begin{multline} 
        \label{eq:test-trans-lower-bound}
        \testtrans 
        = B - (\lambda(f) + \varsigma(f)) 
        = (4L+1) \cdot M^{n+1} - (2L-2) \cdot M^{n+1} - M^n \\
        = (2L+3) \cdot M^{n+1} - M^n
        \geq (2L+2) \cdot M^{n+1}.
    \end{multline}
    Since $\pi$ contains only positive transitions, the counter bound $B = (4L + 1)\cdot M^{n+1}$ then ensures that there are at most $4L$ standard transitions.

    Suppose $x \xrightarrow{\pi}_\Vv u \xrightarrow{\rettrans{r}}_\Vv v$.
    Recall $\rettrans{r} = -B + r$ and $r \leq \norm{\Rr}$; hence $u \in [B - \norm{\Rr}, B]$.
    Accordingly, to reach $u$ from $\enc{s(x)} = x$ in $\Vv$ where $x \le \norm{R} < \norm{\Rr}$, it must be the case that $\eff{\pi} = u - x > B - 2\norm{\Rr} $.
    Since $x, r \in [0, B]$ we also have $\Delta(\pi) \le B$.
    It follows that
    \begin{equation} \label{eq:pi-effect}
        \eff{\pi} \in \left( B - 2\norm{\Rr}, B \right]
    \end{equation}

    \begin{claim} \label{clm:test-transitions-count}
        The testing transition $\testtrans$ is taken exactly once in $\pi$.
    \end{claim}
    \begin{claimproof}
        First, it is straightforward to argue that $\testtrans$ is taken at most one time in $\pi$.
        Given~\cref{eq:test-trans-lower-bound}, we know that $\testtrans \geq (2L+2) \cdot M^{n+1} > (2L + \frac{1}{2}) \cdot M^{n+1} = \frac{B}{2}$. 
        Since all transitions in $\pi$ have positive effect, it is not possible for $\pi$ to contain two $\testtrans$ transitions as $\eff{\pi} \leq B$.
        
        Now, for sake of contradiction, assume that $\pi$ contains  zero testing transitions. 
        Suppose, therefore that $\pi$ consists of $k$ standard transitions.
        We will now examine the possible effects that one can obtain from $k$ standard transitions.
        \cref{fig:k-intervals-vs-target} is a graphical representation of these possible effects.
        
        Notice that the effect of any standard transition $\inctrans{t}$ can be bounded by: 
        \begin{equation} \label{eq:bounds-standard-trans}
            2M^{n+1} - M^n - \norm{\Rr} \le \inctrans{t} \le 2M^{n+1} + M^n + \norm{\Rr}.
        \end{equation}
        We can upper bound $\eff{\pi}$ by using the fact that $M = 4(\norm{\Rr}^2+1)$:
        \begin{equation*}
            \eff{\pi} \le
            2k \cdot M^{n+1} + k \cdot M^n + k \cdot \norm{\Rr} 
            < 2k \cdot M^{n+1} + (4L + 1) \cdot M^n
            < 2k \cdot M^{n+1} + M^{n+1} - 2\norm{\Rr}.
        \end{equation*}
        This means that by only using standard transitions, we require $k > 2L$ for the lower bound of~\cref{eq:pi-effect} to hold.
        Now, we can use symmetric bounds to obtain a lower bound on the effect of $\pi$:
        \begin{equation*}
            \eff{\pi} \geq 2k \cdot M^{n+1} - k \cdot M^n - k \cdot \norm{\Rr} 
            > 2k \cdot M^{n+1} - (4L + 1) \cdot M^n
            > 2k \cdot M^{n+1} - M^{n+1} + 2\norm{\Rr}.
        \end{equation*}
        This means that by only using standard transitions, we require $k < 2L + 1$ otherwise $\eff{\pi} \geq (4L+2)\cdot M^{n+1} - M^{n+1} + 2\norm{\Rr} = (4L+1)\cdot M^{n+1} + 2\norm{\Rr} > B$.
        Together, we arrive at a contradiction as $k > 2L$ and $k < 2L+1$ (for some $k \in \NN)$.
        Hence $\pi$ contains exactly one testing transition.
    \end{claimproof}

    \begin{figure}
        \centering
        \resizebox{\linewidth}{!}{%
\begin{tikzpicture}
    \draw[black, dashed, line width = 0.2mm, -{Stealth[width=1.5mm, length=2mm]}] (-1,0) -- (13,0);

    \def\bdiff{0.02}

    \draw[black, line width = 0.15mm] (0, 0.2) -- (0, -0.2);
    \node[scale = 0.6] at (0, -0.4) {$(4L-4)\!\cdot\!M^{n+1}$};
    \draw[black, line width = 0.15mm] (6, 0.2) -- (6, -0.2);
    \node[scale = 0.6] at (6, -0.4) {$4L\!\cdot\!M^{n+1}$};
    \draw[black, line width = 0.15mm] (12, 0.2) -- (12, -0.2);
    \node[scale = 0.6] at (12, -0.4) {$(4L+4)\!\cdot\!M^{n+1}$};

    \draw[black, line width = 0.2mm] (7.5,0.25) -- (7.5,-0.25);
    \node at (7.75, -0.4) {$B$};
    \draw[black, line width = 0.2, -{Stealth[width=1.25mm, length=2mm]}] (7.5, -0.31) -- (7.5, -0.3);

    \draw[blue, line width = 0.8mm, opacity = 0.4] (7.25-\bdiff,0) -- (7.5,0);
    \node[blue, scale=0.9] at (7.25,0) {$\boldsymbol{(}$};
    \node[blue, scale=0.9] at (7.5,0) {$\boldsymbol{]}$};
    \node[blue, scale=0.8] at (7.35, 0.4) {$\eff{\pi}$};

    \draw[red, line width = 0.8mm, opacity = 0.1] (-1,0) -- (-0.75,0);
    \draw[red, line width = 0.8mm, opacity = 0.2] (-0.75,0) -- (-0.5,0);
    \draw[red, line width = 0.8mm, opacity = 0.3] (-0.5,0) -- (-0.25,0);
    \draw[red, line width = 0.8mm, opacity = 0.4] (-0.25,0) -- (1.4+\bdiff,0);
    \node[red, scale=0.9] at (1.4,0) {$\boldsymbol{)}$};
    \node[red, scale=0.8] at (0, 0.4) {$k = 2L-2$};

    \draw[red, line width = 0.8mm, opacity = 0.4] (1.6-\bdiff,0) -- (4.4+\bdiff,0);
    \node[red, scale=0.9] at (1.6,0) {$\boldsymbol{(}$};
    \node[red, scale=0.9] at (4.4,0) {$\boldsymbol{)}$};
    \node[red, scale=0.8] at (3, 0.4) {$k = 2L-1$};

    \draw[red, line width = 0.8mm, opacity = 0.4] (4.6-\bdiff, 0) -- (7.15+\bdiff, 0);
    \node[red, scale=0.9] at (4.6, 0) {$\boldsymbol{(}$};
    \node[red, scale=0.9] at (7.15, 0) {$\boldsymbol{)}$};
    \node[red, scale=0.8] at (6, 0.4) {$k = 2L$};

    \draw[red, line width = 0.8mm, opacity = 0.4] (7.6-\bdiff,0) -- (10.4+\bdiff,0);
    \node[red, scale=0.9] at (7.6,0) {$\boldsymbol{(}$};
    \node[red, scale=0.9] at (10.4,0) {$\boldsymbol{)}$};
    \node[red, scale=0.8] at (9, 0.4) {$k = 2L+1$};

    \draw[red, line width = 0.8mm, opacity = 0.4] (10.6-\bdiff,0) -- (12,0);
    \draw[red, line width = 0.8mm, opacity = 0.3] (12,0) -- (12.25,0);
    \draw[red, line width = 0.8mm, opacity = 0.2] (12.25,0) -- (12.5,0);
    \draw[red, line width = 0.8mm, opacity = 0.1] (12.5,0) -- (12.75,0);
    \node[red, scale=0.9] at (10.6,0) {$\boldsymbol{(}$};
    \node[red, scale=0.8] at (12, 0.4) {$k = 2L+2$};
\end{tikzpicture} %
}
        \caption{
            The \textcolor{blue}{\bf blue interval} represents the required effect of $\pi$, as per~\cref{eq:pi-effect}. 
            The disjoint \textcolor{red}{\bf red intervals} represent the effect that $\pi$ would take if it only consisted of $k$ many standard $\inctrans{t}$ transitions (and zero testing transitions).
            The widths of the intervals for $\eff{\pi}$ and $k = 2L$ have been exaggerated to emphasize that the lower bound on $\eff{\pi}$ is $B-2\norm{\Rr}$ and the upper bound on the $k = 2L$ interval is less than $B - 2\norm{\Rr}$.
        }
        \label{fig:k-intervals-vs-target}
    \end{figure}
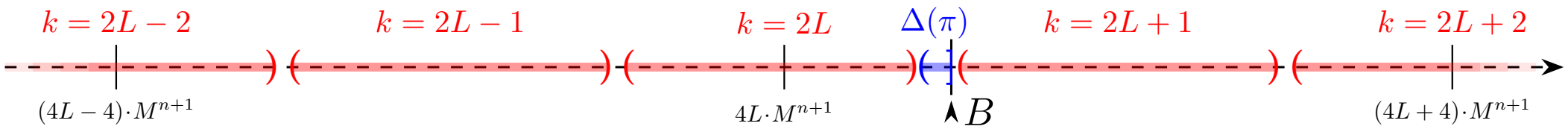
    
    Recall~\cref{eq:test-trans-lower-bound}, $\testtrans = (2L+3)\cdot M^{n+1} - M^n$.
    Since we know that $\testtrans$ occurs exactly once on $\pi$, we now focus on the remaining standard transitions, whose effect must be in the following interval according to \cref{eq:pi-effect}:
    \begin{equation} \label{eq:standard-transitions-effect}
        \eff{\pi} - \testtrans \in \left( (L-1) \cdot 2M^{n+1} + M^n - 2\norm{\Rr}, (L-1) \cdot 2M^{n+1} + M^n \right]
    \end{equation}
    These bounds determine the exact number of standard transitions in $\pi$.
    
    \begin{restatable}{claim}{clmStandardTransitionsCount} \label{clm:standard-transitions-count}
        \proofmargin{app:standard-transitions-count}
        There are exactly $L-1$ standard transitions in $\pi$.
    \end{restatable}

    Intuitively speaking, the effect of $\pi$ on the highest order group of magnitude is $(4L+1) \cdot M^{n+1}$ which comes from  $L-1$ standard transitions and one testing transition (thanks to Claims~\ref{clm:test-transitions-count} and~\ref{clm:standard-transitions-count}).
    Now we will focus on the second order group of magnitude ($M, M^2, \ldots, M^n$); overall $\pi$ will have zero effect on this group.
    However, the one $\testtrans$ subtracts $M^{n}$ so the standard transitions must have combined effect $M^n$ on the second order group of magnitude.
    
    Recall that for $(p, a, q) \in T$, $\inctrans{t} = 2M^{n+1} + \varsigma(q) - \varsigma(p) + a$.
    Importantly, taking this $\inctrans{t}$ transition adds $\varsigma(q)$ and subtracts $\varsigma(p)$, and $\varsigma$ is injective ($p \neq q$ implies that $\varsigma(p) \neq \varsigma(q)$). 
    Accordingly, the effect of $\pi$'s standard transitions on the second order group of magnitude is the differences between $\varsigma(q)$ and $\varsigma(p)$. 
    Since $\varsigma$ is injective, we know that, for all $q \in Q \setminus \set{s,f}$, the number of times $q$ is entered and exited is equal.
    For $s$ and $f$, they are exited and entered one more times, respectively. 
    These are the so-called \emph{Kirchhoff equations} for valid paths in graphs.

    Recall that the layered 1-$\ZZ$VASS with returns $\Rr$ has $L$ layers; we therefore know that all simple runs from $s$ to $f$ consist of exactly $L-1$ transitions (specifically one between each layer). 
    We therefore can extract more information from our Kirchhoff equations: each state is visited at most once. 
    Accordingly, we can deduce that the standard transitions in $\pi$ correspond (under some permutation) to a run of length $L-1$ from $s$ to $f$ in $\Rr$. 
    
    \begin{restatable}{claim}{clmKirchhoffEquations} \label{clm:kirchhoff-equations}
        \proofmargin{app:kirchhoff-equations}
        For each transition $t = (p, a, q) \in T$, let $k_t$ be the number of occurrences of~$\inctrans{t}$ in~$\pi$.
        For every $q \in Q$ we have
        \begin{equation} \label{eq:kirchhoff}
            \indicator{q = s} + \sum_{t = (p,a,q) \in T} k_t 
            \; = \;
            \indicator{q = f} + \sum_{t' = (q,a,p') \in T} k_{t'}. 
        \end{equation}
    \end{restatable}

    Thanks to Claims~\ref{clm:standard-transitions-count} and~\ref{clm:kirchhoff-equations}, we know that the counts of $\inctrans{t}$ in the $L-1$ standard transitions in $\pi$ satisfy the Kirchhoff equations for every state $q$. 
    Hence the underlying $\Rr$-transitions form a path from $s$ to $f$ up to reordering.
    
    The order of the transitions in $\pi$ is not known.
    However, recall~\cref{clm:transition-signs}: all standard transitions and the testing transition have positive effect. 
    This means that $\pi$ can freely be rearranged into $\pi' =  (\inctrans{t_1}, \inctrans{t_2}, \ldots, \inctrans{t_{L-1}}, \testtrans)$ such that $t_1, \ldots, t_{L-1}$ is a path in $\Rr$ from $s$ to $f$.
    For convenience, suppose $t_i = (p_{i-1}, a_i, p_{i})$, for $i \leq L-1$, where $p_0 = s$ and $p_{L-1} = f$. 
    Recall that $x \xrightarrow{\pi}_\Vv u \xrightarrow{\rettrans{r}}_\Vv v$, $\lambda(f) = (L-1)\cdot 2M^{n+1}$, and $\varsigma(s) = 0$.
    In fact since 
    \begin{align*}
        u - x 
        & = \eff{\pi} = \eff{\pi'} = \eff{\inctrans{t_1}} + \cdots + \eff{\inctrans{t_{L-1}}} + \eff{\testtrans} \\
        & = \left(\sum_{i = 1}^{L-1} 2M^{n+1} + \varsigma(p_i) - \varsigma(p_{i-1}) + a_i \right) + B - (\lambda(f) + \varsigma(f))\\
        & = {\color{red}(L-1) \cdot 2M^{n+1}} + {\color{blue}\varsigma(f)} - \varsigma(s) + a_1 + \cdots + a_{L-1} + B - ({\color{red}\lambda(f)} + {\color{blue}\varsigma(f)}) \\
        & = B + a_1 + \cdots + a_{L-1},
    \end{align*}
    we know that $x + a_1 + \cdots + a_{L-1} = u - B$.
    Since $u \in [0,B]$ is a valid configuration in the bounded 1-VAS $\Vv$, we know that $f(u-B) \in \set{f} \times \ZZ_{\leq 0} \sset \Cc$ is a valid configuration in $\Rr$. 
    Hence $s(x) \xrightarrow{t_1, \ldots, t_{L-1}}_\Rr f(u-B)$ is a valid run in $\Rr$.

    To conclude, recall $u \xrightarrow{\rettrans{r}}_\Vv v$ and $\rettrans{r} = -B + r$; we therefore know that $s(v) \in \set{s} \times [0, \norm{\Rr}] \sset \Cc$. 
    Consider the run in $\Rr$: $\rho = (t_1, t_2, \ldots, t_{L-1}, r)$.
    Indeed $s(x) \xrightarrow{t_1, \ldots, t_{L-1}}_\Rr f(u-B) \xrightarrow{r}_\Rr s(v)$.
    By construction, it is clear that $h(\rho) = \pi' \, \rettrans{r}$ is a reordering of $\pi \, \rettrans{r}$. 
\end{proof}

Now we can prove the correctness of the construction.

\begin{restatable}{lemma}{lemRiffV} \label{lem:r-iff-v}
    \proofmargin{app:r-iff-v}
    Let $x, y \in [0, \norm{R}]$ be integers. 
    Then $s(x) \run_{\Rr} s(y)$ if and only if $x \run_{\Vv} y$.
\end{restatable}

\begin{proof}[Proof Sketch.]
    Notice that the ``only if'' direction is exactly~\cref{lem:run-in-layered-zvass-to-run-in-bvass}. 
    We are left to prove the ``if'' direction.
    An arbitrary run $x \xrightarrow{\pi}_{\Vv} y$ may be split into consecutive blocks that end with a return transition $\pi_1 \rettrans{r_1}, \ldots, \pi_k \rettrans{r_k}$, with perhaps a suffix $\sigma$ that contains no return transitions. First notice that $\sigma$ must be empty, as by~\cref{clm:transition-signs} any transition will increase the counter value above $\norm{R}$. Now applying~\cref{lem:ended-with-return} inductively to the blocks, we obtain the run $s(x) \run_\Rr s(y)$. Details can be found in~\cref{app:r-iff-v}.
\end{proof}

We conclude this section with the proof of~\cref{lem:layered-1-zvass-to-bounded-1-vas}.

\begin{proof}[Proof of~\cref{lem:layered-1-zvass-to-bounded-1-vas}]
    Thanks to~\cref{lem:r-iff-v}, it only remains to prove that bounded 1-VAS $\Vv = (V, B)$ can be constructed in log-space from an arbitrary layered 1-$\ZZ$VASS $\Rr = (Q, T, s, f, R)$.
    This requires computing the standard transitions $\inctrans{t} = 2M^{n+1} + \varsigma(q) - \varsigma(p) + a$ for every $t \in T$, the testing transition $\testtrans$, and the return transitions $\rettrans{r} = -B + r$ for every $r \in R$. 
    The fact that $\varsigma(q)$ equals $M^i$ or 0 only depends on an arbitrary enumeration of the states~$Q$. 
    It is clear that products and powers of $M = 4(\norm{\Rr}^2+1)$ can be computed in log-space and recall that $B = (4L+1)\cdot M^{n+1}$ and $\testtrans = B - (\lambda(f) + \varsigma(f)) = (2L+3) \cdot M^{n+1} - M^n$, where $L$ is the number of layers in the given layered 1-$\ZZ$VASS with returns.
    Hence all the transitions, as well as the bound $B$, can be computed in log-space.
\end{proof}
\section{Layered Integer 1-VASS can Simulate Subset-Sum Games}
\label{sec:ssg-to-intermediates}

In a similar spirit to Fearnley and Jurdzi\'{n}ski, \emph{subset-sum games} are our source of \class{PSPACE}-hardness~\cite{FearnleyJ15}.
Subset-sum games are a well-known quantified version of the classic subset-sum problem. 
The goal is to decide whether the following is true, for a given set of values $A_1, B_1, E_1, F_1, \ldots, A_n, B_n, E_n, F_n$ and a given target $S$:
\begin{equation*}
    \forall u_1 \in \set{A_1, B_1}, \; 
    \exists e_1 \in \set{E_1, F_1}: \;
    \cdots \; 
    \forall u_n \in \set{A_n, B_n}, \; 
    \exists e_n \set{E_n, F_n}:
    S = \sum_{i=1}^n u_i + e_i
\end{equation*}

\begin{figure}
    \centering
    \resizebox{\linewidth}{!}{%
\begin{tikzpicture}
    \draw[line width = 0.5mm, rounded corners = 8, fill = fjy!20] (0, 0.5) rectangle (4.7, -0.5);
    \draw[line width = 0.5mm] (1.55, 0.5) -- (1.55, -0.5);
    \node[scale = 1] at (3.1,0) {Subset-sum games};
    \node[scale = 1.2] at (0.8, 0) {$(\Psi, S)$};

    \draw[line width = 0.5mm, rounded corners = 8, fill = hp!20] (3.75, -0.9) rectangle (10.25, -1.9);
    \draw[line width = 0.5mm] (4.75, -0.9) -- (4.75, -1.9);
    \node[scale = 1] at (7.45, -1.2) {Reachability in layered VASS};
    \node[scale = 1] at (7.45, -1.6) {with nested zero-testing returns};
    \node[scale = 1.2] at (4.25, -1.4) {$\Nn$};

    \draw[line width = 0.5mm, rounded corners = 8, fill = bn!20] (8.8, 0.5) rectangle (14, -0.5);
    \draw[line width = 0.5mm] (9.8, 0.5) -- (9.8, -0.5);
    \node[scale = 1] at (11.9, 0.2) {Reachability in layered};
    \node[scale = 1] at (11.9, -0.2) {1-$\ZZ$VASS with returns};
    \node[scale = 1.2] at (9.3, 0) {$\Rr$};

    \draw[line width = 0.5mm, -{Stealth[width=2mm, length=3mm]}, rounded corners=8] (0.8, -0.5) |- (3.75, -1.4);
    \node[scale = 0.7] at (2.3, -0.95) {A winning strategy for $\exists$};
    \node[scale = 0.7] at (2.3, -1.2) {$\implies$ a run in $\Nn$.};
    \node[scale = 0.7] at (2.3, -1.6) {See~\cref{subsec:ssg-to-vass-nzr}, in};
    \node[scale = 0.7] at (2.3, -1.85) {particular~\cref{lem:ssg-to-run-in-Nn}.};

    \draw[line width = 0.5mm, -{Stealth[width=2mm, length=3mm]}, rounded corners=8] (10.25, -1.4) -| (13, -0.5);
    \node[scale = 0.7] at (11.6, -0.95) {A run in~$\Nn$};
    \node[scale = 0.7] at (11.6, -1.2) {$\implies$ a run in $\Rr$.};
    \node[scale = 0.7] at (11.6, -1.6) {See~\cref{subsec:ssg-to-layered-returns}, in};
    \node[scale = 0.7] at (11.6, -1.85) {particular~\cref{clm:from-N-to-R}.};

    \draw[line width = 0.5mm, -{Stealth[width=2mm, length=3mm]}] (8.8, 0) -- (4.7, 0);
    \node[scale = 0.7] at (7, 0.45) {A run in~$\Rr$};
    \node[scale = 0.7] at (7, 0.2) {$\implies$ a winning strategy for $\exists$};
    \node[scale = 0.7] at (7, -0.2) {See~\cref{subsec:ssg-to-layered-returns}, in};
    \node[scale = 0.7] at (7, -0.45) {particular~\cref{lem:ssg-to-layered-returns}.};
\end{tikzpicture} %
}
    \caption{A schematic overview of the structure of this section (\cref{sec:ssg-to-intermediates}).}
    \label{fig:ssg-to-layered-1zvass-proof-scheme}
\end{figure}
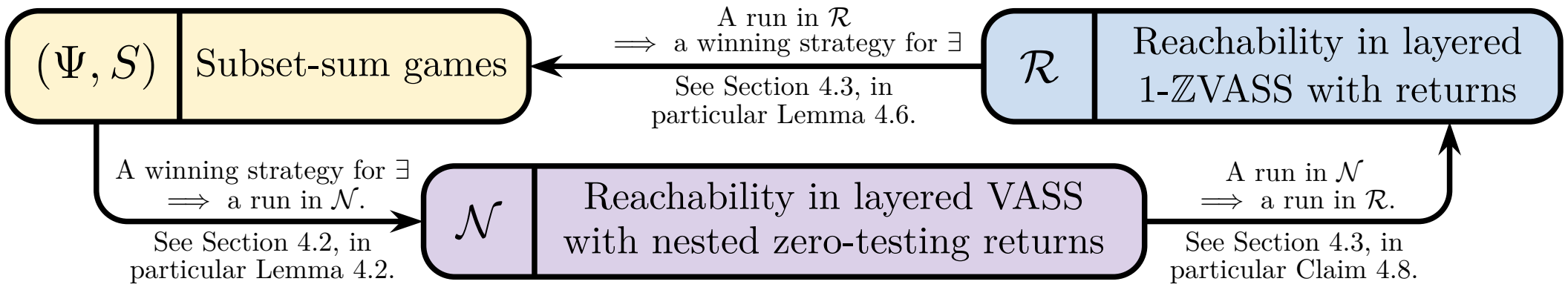

This section is dedicated to proving that subset-sum games can be efficiently reduced to reachability in layered 1-$\ZZ$VASS with returns.
In our reduction, we split the construction of a layered 1-$\ZZ$VASS with returns (from a given subset-sum game) into two steps.
First, from a given subset-sum game $(\Psi,S)$, we construct a \emph{layered VASS with nested zero-testing returns} $\Nn$.
Layered VASS with nested zero-testing returns have the same underlying graph structure as layered 1-$\ZZ$VASS, but they are more powerful: there are multiple counters and the return transitions can perform nested zero tests.
For the second step, we will construct a layered 1-$\ZZ$VASS with returns $\Rr$ directly from $\Nn$.
Correctness of the reduction is separated into three steps: 
(1) if there is a winning strategy for the existential player in $(\Psi, S)$, then there is a run in $\Nn$;
(2) if there is a run in $\Nn$, then there is a run in $\Rr$; and 
(3) if there is a run in $\Rr$, then there is a winning strategy for the existential player. 
See~\cref{fig:ssg-to-layered-1zvass-proof-scheme} for a diagram explaining the structure of this section, including the relationships between~$(\Psi, S)$,~$\Nn$, and~$\Rr$.

Note that we do not prove that layered 1-$\ZZ$VASS with returns can simulate arbitrary layered VASS with nested zero-testing returns.
Instead, we use this intermediate model for two reasons: (1) the first step is very similar to Fearnley and Jurdzi\'{n}ski's proof that counter-stack automata can simulate subset-sum games, and (2) the two steps of the proof help to distil the proof techniques.

\raggedbottom
\subsection{Subset-Sum Games}
\label{subsec:ssg}

An instance of \emph{subset-sum game} is specified by a pair $(\Psi, S)$, where $S \in \NN$ is the \emph{target} and $\Psi$ is a list given by:
\begin{equation} \label{eq:ssg-list}
    \forall \set{A_1, B_1} \; \exists \set{E_1, F_1} \;
    \cdots \; 
    \forall \set{A_n, B_n} \; \exists \set{E_n, F_n}.
\end{equation}
All $A_i$, $B_i$, $E_i$, $F_i$, and $S$ are natural numbers encoded in binary.

A play is a sequence $\pi = (u_1, e_1, \ldots, u_n, e_n)$ where $u_i \in \{A_i, B_i\}$ and $e_i \in \{E_i, F_i\}$ for each $i \in [n]$.
We write $\pi[u_i]$ for the number ($A_i$ or $B_i$) chosen by the universal player at the $i$-th round; similarly we write $\pi[e_i]$ for the number ($E_i$ or $F_i$) chosen by the existential player at the $i$-th round.
A play $\pi$ is \emph{winning for the existential player} if $\sum \pi \coloneqq u_1 + e_1 + \cdots + u_n + e_n = S$.

A strategy for the existential player can be represented by a collection of functions that coincide with the choice of $e_i \in \set{E_i, F_i}$ that can only depend on the previous choices of the universal player $u_1, \ldots, u_i$.
Formally, the strategy for $e_i$ is a function
\begin{equation*}
    c_i : \prod_{j=1}^i \set{A_j, B_j} \to \set{E_i, F_i}.
\end{equation*}
Concretely, a strategy for the existential player is specified as $C = (c_1, \ldots, c_n)$. 
A strategy $C$ is \emph{winning for the existential player} if, for every $u_1 \in \set{A_1, B_1}, \ldots, u_n \in \set{A_n, B_n}$, the play $(u_1, e_1, \ldots, u_n, e_n)$ that is defined by $e_i = c_i(u_1, \ldots, u_i)$, for every $1 \leq i \leq n$, is winning.
In other words, under any choice of the universal player, the existential player's strategy leads to a winning play.

Subset-sum games have a natural decision problem\footnote{The problem of deciding a subset-sum game comes under several different names and several different variations. The problem was introduced by Travers under the name \emph{quantified sum of subset}~{\cite[Section~3]{Travers06}}. We adopt the name \emph{subset-sum game} from Fearnley and Jurdzi\'{n}ski~\cite[Section~2]{FearnleyJ15}.}: does the existential player have a winning strategy in a given subset-sum game $(\Psi, S)$?

\begin{theorem}[Cf.~{\cite[Lemma 4]{Travers06}}] \label{thm:subset-sum-games}
    Deciding a subset-sum game is~\class{PSPACE}-complete.
\end{theorem}

\flushbottom
\subsection{Refining Counter-Stack Automata for Subset-Sum Games}
\label{subsec:ssg-to-vass-nzr}

To prove that reachability in bounded 1-VASS is \class{PSPACE}-hard, Fearnley and Jurdzi\'{n}ski introduce ``safely-bounded counter-stack automata'' for the purpose of simulating a subset-sum game with a kind of counter automata that can then be easily simulated by a bounded 1-VASS~{\cite[Section~4]{FearnleyJ15}}.
In a similar spirit, we introduce an intermediate counter automaton model with counters and zero tests for subset-sum games.
Recall counter-stack automata have counters $\counter{c}_1, \ldots, \counter{c}_n$ that can be updated by transitions that can: increment counters $\counter{c}_i += x$ (for $x \in \NN$), test for equality  $\counter{c}_i = x$ (for $x \in \NN$), and reset counters $\textup{reset}(\counter{c}_i)$.
Importantly, these counters are ordered (hence \emph{counter-stack} automata): when $\counter{c}_i$ is equality-tested, all $\counter{c}_{i+1}, \ldots, \counter{c}_n$ must also be equality-tested. 
Moreover, in order to reset $\counter{c}_i$, one must have just equality-tested $\counter{c}_i$.
We refine and modify Fearnley and Jurdzi\'{n}ski's counter-stack automata; our intermediate counter automaton model has the following structural properties:
\begin{enumerate}[(1)]
    \item the counters are natural-valued and can be incremented, decremented, and zero-tested;
    \item the underlying graph with only the incremental and decremental transitions is layered; and
    \item the zero-testing transitions are nested (i.e.\ if a counter is zero-tested, all higher-order counters must also be zero-tested) and these transitions are only between states without other outgoing edges and the source state in the top layer.
\end{enumerate}

We call this intermediate model \emph{layered VASS with nested zero-testing returns}. 
There are some notable differences between counter-stack automata and layered VASS with nested zero-testing returns: (i) our model permits counts to be decremented, and (ii) our model does not have resets. 

We remark that VASS with nested zero tests have also already been used as an intermediate model for other purposes.
For example, Bj\"{o}rklund and Boja\'{n}czyk used decidability of reachability of VASS with nested zero tests to prove that satisfiability of two-variable first-order logic over data forests of fixed depth~$k$ ($\mathrm{FO}^2_k$) is decidable~\cite{BjorklundB07}; Atig and Ganty use VASS with nested zero tests to establish decidability of Petri net reachability subject to finite-index context-free constraints~\cite{AtigG11}; and Haase and Zetzsche proved that satisfiability of existential Presburger arithmetic with stars ($\exists\mathrm{PA}^*$) is polynomial-time interreducible with reachability in integer VASS with nested zero tests~\cite{HaaseZ19}.
The reachability problem in VASS with nested zero tests (without any structural restrictions) has also received attention~\cite{Reinhardt08,Guttenberg24,GuttenbergCL25}.
What makes our model unique is the fact that the underlying structure of the states and transitions is `almost acyclic' and that the zero-testing transitions only occur in a very specific location.

\subparagraph{Layered VASS with nested zero-testing returns.}
A \emph{layered $d$-VASS with nested zero-testing returns} is a tuple $\Nn = (Q, T, s, F, R)$ where $(Q, T)$ is a $d$-VASS whose underlying graph is a layered graph with source $s$. 
The states $F \subseteq Q$ are called the \emph{return states} which do not have any outgoing transitions from $T$.
Note that return states need not be on the bottom layer.
Finally, $R \subseteq F \times [0,d] \times \NN^d$ is the set of \emph{nested zero-testing return transitions}, shortened to \emph{return transitions}.
Informally speaking, a return transition $(q, k, \Vec{r})$ allows $\Nn$ to transition from $q$ back to $s$ if all counters with indices greater than $k$ are zero; after the nested zero test the additive update $\Vec{r}$ is applied.

Formally, a configuration of $\Nn$ is a pair $(p, \Vec{x}) \in Q \times \NN^d$, written as $p(\Vec{x})$. 
A transition $t = (p, \Vec{a}, q) \in T$ induces transitions of the form $p(\Vec{x}) \xrightarrow{t}_\Nn q(\Vec{y})$ if $\Vec{y} = \Vec{x} + \Vec{a}$ and $\Vec{x}, \Vec{y} \ge \Vec{0}$.
A return $r = (q, k, \Vec{r}) \in R$ induces transitions of the form $q(\Vec{x}) \xrightarrow{r}_\Nn s(\Vec{x} + \Vec{r})$ if $\Vec{x}[k+1] = \cdots = \Vec{x}[d] = 0$.
Note that a return transition $(q, d, \Vec{r})$ does not zero-test any counters.
As usual, we write $p(\Vec{x}) \xrightarrow{\pi}_\Nn q(\Vec{y})$ if the sequence $\pi \in (T \cup R)^*$ induces transitions from $p(\Vec{x})$ to $q(\Vec{y})$.

Layered VASS with nested zero-testing returns make for a powerful model of computation; it is clear that they are significantly more powerful than bounded 1-VAS.
However, just like Fearnley and Jurdzi\'{n}ski~\cite{FearnleyJ15}, we will use the structure of our constructed layered VASS with nested zero-tests to bound the counters in any run from a designated initial configuration. 
In particular, we will later prove that the system is \emph{$U$-safe}: from the initial configuration, it is not possible for any counter to exceed $U$.
Safety is what allows us to encode multiple counters into a single natural number which itself will be used in the sequel when we construct a layered 1-$\ZZ$VASS with returns for the subset-sum game $(\Psi, S)$ from our layered VASS with nested zero-testing returns.

\paragraph*{Verifying winning strategies with layered VASS with nested zero-testing returns.}

In the remainder of this subsection, we are going to show that if the existential player has a winning strategy in $(\Psi, S)$, then there is a non-empty run from $s(\Vec{0})$ back to $s(\Vec{0})$ in $\Nn$.

\begin{restatable}{lemma}{lemSSGToRunInNn} \label{lem:ssg-to-run-in-Nn}
    \proofmargin{app:ssg-to-run-in-Nn}
    Given a subset-sum game instance $(\Psi, S)$ one can construct a layered VASS with nested zero-testing returns $\Nn$ such that the existence of a winning strategy for the existential player in $(\Psi, S)$ implies the existence of a non-empty run $s(\Vec{0}) \run_\Nn s(\Vec{0})$ where $s$ is the source state of $\Nn$.
\end{restatable}

\paragraph*{Construction.}

Fix an instance $(\Psi, S)$ of subset-sum games where $\Psi$ is given by~\cref{eq:ssg-list}. 
We construct a layered VASS with nested zero-testing returns $\Nn = (Q, T, s, F, R)$ for which a zero-to-zero run in $\Nn$ can be constructed from a winning strategy for the existential player by enumerating all possible choices of the universal player.

The VASS will have $4n + 1$ counters: four for each round in the game $\counter{a}_i$, $\counter{b}_i$, $\counter{e}_i$, and~$\counter{f}_i$, and an additional counter $\counter{w}$. 
These counters shall be identified in the following order:
\begin{equation*}
    \counter{a}_1, \counter{b}_1, \counter{e}_1, \counter{f}_1, \ldots, \counter{a}_n, \counter{b}_n, \counter{e}_n, \counter{f}_n, \counter{w}
\end{equation*}
Therefore, zero-testing $\counter{f}_{n-1}$, say, also requires $\counter{a}_n$, $\counter{b}_n$, $\counter{e}_n$, $\counter{f}_n$, and~$\counter{w}$ to be zero-tested as well.

In the sequel, we overload the typewriter-font counter-name notation for convenience.
First, we also use the counter names to denote unit vectors corresponding to each counter. 
For example, $\counter{b}_1$ will also denote the vector $(0, 1, 0, \ldots, 0)$ and $\counter{w}$ will also denote the vector $(0, \ldots, 0, 1)$.
Second, we use the counter names to index vectors.
For example, for a configuration $p(\Vec{x})$ in $\Nn$, we have $\Vec{x}[\counter{b}_1] \coloneqq \Vec{x}[2]$ and $\Vec{x}[\counter{w}] \coloneqq \Vec{x}[4n+1]$.

The counters $\counter{a}_1, \counter{b}_i, \counter{e}_i, \counter{f}_i$ will record the number of times $A_i, B_i, E_i, F_i$ have been chosen. And the counter $\counter{w}$ is used for recording the sum of numbers chosen in one play.

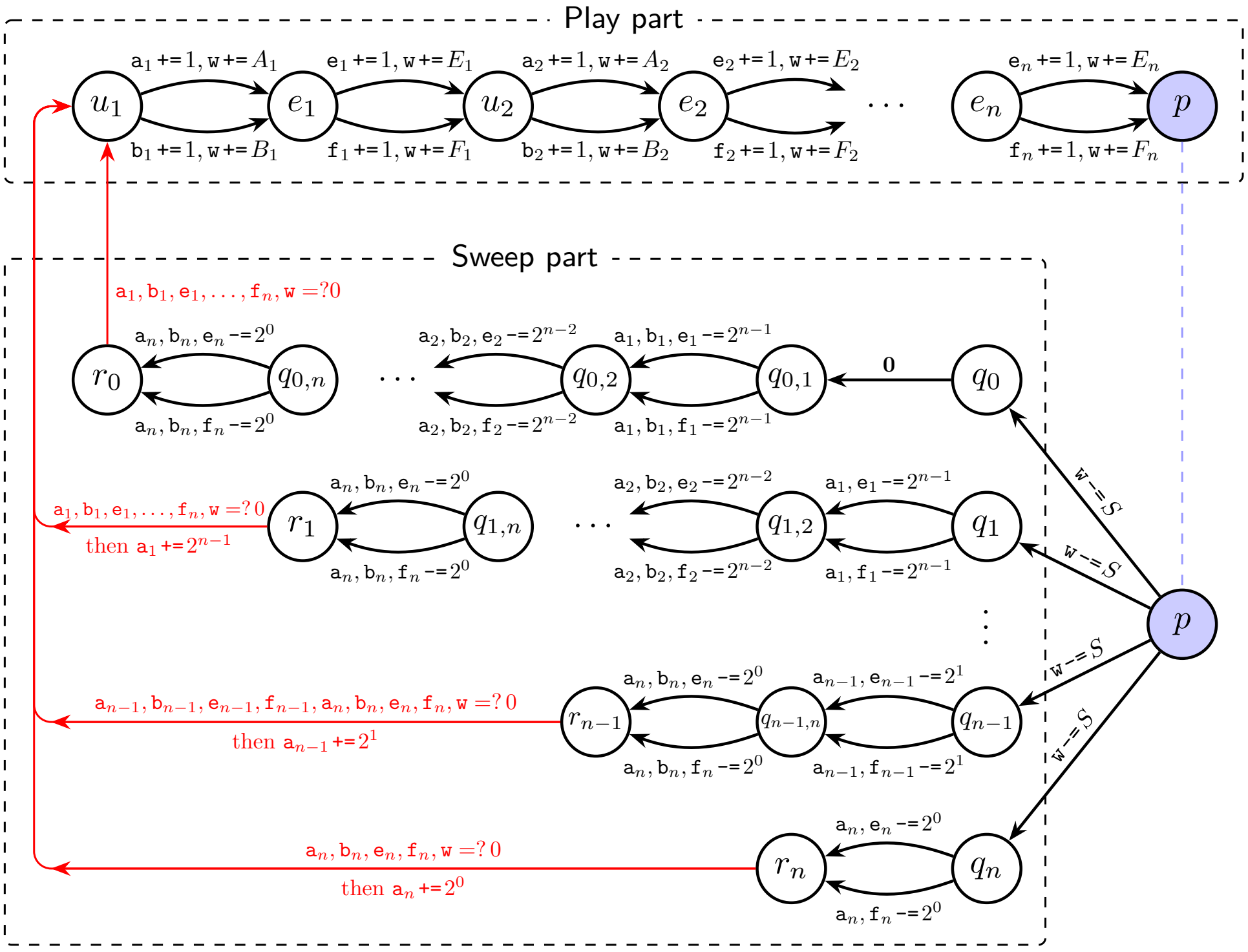
\begin{figure}[ht!]
    \centering
\begin{tikzpicture}[
    part frame/.style={draw=black, dashed, rounded corners=2pt, line width=0.2mm},
    part label/.style={font=\small\sffamily, fill=white, inner xsep=4pt, inner ysep=1pt}
]
    \def\yzero{-2.8}
    \def\yone{\yzero-1.5}
    \def\yp{\yzero-2.5}
    \def\ynone{\yzero-3.5}
    \def\yn{\yzero-5}

    \draw[part frame] (-1.05,0.88) -- node[part label] {Play part}
        (11.62,0.88) |- (-1.05,-0.78) -- cycle;
    \draw[part frame] (-1.05,{\yzero+1.24}) -- node[part label] {Sweep part}
        (9.6,{\yzero+1.24}) |- (-1.05,{\yn-0.78}) -- cycle;

    \node[state] (u1) at (0, 0) {$u_1$};
    \node[state] (e1) at (2, 0) {$e_1$};
    \node[state] (u2) at (4, 0) {$u_2$};
    \node[state] (e2) at (6, 0) {$e_2$};
    \node[inner sep = 2mm] (u3) at (8, 0) {$\cdots$};
    \node[state] (en) at (9, 0) {$e_n$};
    \node[state, fill = blue!20] (p1) at (11, 0) {$p$};

    \draw[transition] (u1) edge[out = 20, in = 160] node[above, scale = 0.7] {$\inc{\counter{a}_1}{1}, \inc{\counter{w}}{A_1}$} (e1);
    \draw[transition] (u1) edge[out = -20, in = -160] node[below, scale = 0.7] {$\inc{\counter{b}_1}{1}, \inc{\counter{w}}{B_1}$} (e1);

    \draw[transition] (e1) edge[out = 20, in = 160] node[above, scale = 0.7] {$\inc{\counter{e}_1}{1}, \inc{\counter{w}}{E_1}$} (u2);
    \draw[transition] (e1) edge[out = -20, in = -160] node[below, scale = 0.7] {$\inc{\counter{f}_1}{1}, \inc{\counter{w}}{F_1}$} (u2);

    \draw[transition] (u2) edge[out = 20, in = 160] node[above, scale = 0.7] {$\inc{\counter{a}_2}{1}, \inc{\counter{w}}{A_2}$} (e2);
    \draw[transition] (u2) edge[out = -20, in = -160] node[below, scale = 0.7] {$\inc{\counter{b}_2}{1}, \inc{\counter{w}}{B_2}$} (e2);

    \draw[transition] (e2) edge[out = 20, in = 160] node[above, scale = 0.7] {$\inc{\counter{e}_2}{1}, \inc{\counter{w}}{E_2}$} (u3);
    \draw[transition] (e2) edge[out = -20, in = -160] node[below, scale = 0.7] {$\inc{\counter{f}_2}{1}, \inc{\counter{w}}{F_2}$} (u3);

    \draw[transition] (en) edge[out = 20, in = 160] node[above, scale = 0.7] {$\inc{\counter{e}_n}{1}, \inc{\counter{w}}{E_n}$} (p1);
    \draw[transition] (en) edge[out = -20, in = -160] node[below, scale = 0.7] {$\inc{\counter{f}_n}{1}, \inc{\counter{w}}{F_n}$} (p1);

    \node[state, fill = blue!20] (p2) at (11, \yp) {$p$};
    \draw[blue!40, dashed, line width = 0.2mm] (p1) -- (p2);

    \node[state] (q0) at (9, \yzero) {$q_0$};
    \node[state] (q1) at (9, \yone) {$q_1$};
    \node[rotate = 90] at (9, \yp) {$\cdots$};
    \node[state] (qn1) at (9, \ynone) {};
    \node[scale = 0.8] at (9, \ynone) {$q_{n-1}$};
    \node[state] (qn) at (9, \yn) {$q_n$};

    \draw[transition] (p2) edge node[sloped, above, scale = 0.7] {$\dec{\counter{w}}{S}$} (q0);
    \draw[transition] (p2) edge node[sloped, above, scale = 0.7] {$\dec{\counter{w}}{S}$} (q1);
    \draw[transition] (p2) edge node[sloped, above, scale = 0.7] {$\dec{\counter{w}}{S}$} (qn1);
    \draw[transition] (p2) edge node[sloped, above, scale = 0.7] {$\dec{\counter{w}}{S}$} (qn);

    \node[state] (q01) at (7, \yzero) {};
    \node[scale = 0.9] at (7, \yzero) {$q_{0,1}$};
    \draw[transition] (q0) edge node[above, pos = 0.5, scale = 0.65] {$\Vec{0}$} (q01);
    \node[state] (q02) at (5, \yzero) {};
    \node[scale = 0.9] at (5, \yzero) {$q_{0,2}$};
    \draw[transition] (q01) edge[out = 160, in = 20] node[above, pos = 0.5, scale = 0.65] {$\dec{\counter{a}_1, \counter{b}_1, \counter{e}_1}{2^{n-1}}$} (q02);
    \draw[transition] (q01) edge[out = -160, in = -20] node[below, pos = 0.5, scale = 0.65] {$\dec{\counter{a}_1, \counter{b}_1, \counter{f}_1}{2^{n-1}}$} (q02);
    \node[inner sep = 1mm] (q03) at (3, \yzero) {$\cdots$};
    \draw[transition] (q02) edge[out = 160, in = 20] node[above, pos = 0.5, scale = 0.65] {$\dec{\counter{a}_2, \counter{b}_2, \counter{e}_2}{2^{n-2}}$} (q03);
    \draw[transition] (q02) edge[out = -160, in = -20] node[below, pos = 0.5, scale = 0.65] {$\dec{\counter{a}_2, \counter{b}_2, \counter{f}_2}{2^{n-2}}$} (q03);
    \node[state] (q0n) at (2, \yzero) {};
    \node[scale = 0.9] at (2, \yzero) {$q_{0,n}$};
    \node[state] (r0) at (0, \yzero) {};
    \node[scale = 1] at (0, \yzero) {$r_0$};
    \draw[transition] (q0n) edge[out = 160, in = 20] node[above, pos = 0.5, scale = 0.65] {$\dec{\counter{a}_n, \counter{b}_n, \counter{e}_n}{2^{0}}$} (r0);
    \draw[transition] (q0n) edge[out = -160, in = -20] node[below, pos = 0.5, scale = 0.65] {$\dec{\counter{a}_n, \counter{b}_n, \counter{f}_n}{2^{0}}$} (r0);

    \node[state] (q12) at (7, \yone) {};
    \node[scale = 0.9] at (7, \yone) {$q_{1,2}$};
    \draw[transition] (q1) edge[out = 160, in = 20] node[above, pos = 0.5, scale = 0.65] {$\dec{\counter{a}_1, \counter{e}_1}{2^{n-1}}$} (q12);
    \draw[transition] (q1) edge[out = -160, in = -20] node[below, pos = 0.5, scale = 0.65] {$\dec{\counter{a}_1, \counter{f}_1}{2^{n-1}}$} (q12);
    \node[inner sep = 1mm] (q13) at (5, \yone) {$\cdots$};
    \draw[transition] (q12) edge[out = 160, in = 20] node[above, pos = 0.5, scale = 0.65] {$\dec{\counter{a}_2, \counter{b}_2, \counter{e}_2}{2^{n-2}}$} (q13);
    \draw[transition] (q12) edge[out = -160, in = -20] node[below, pos = 0.5, scale = 0.65] {$\dec{\counter{a}_2, \counter{b}_2, \counter{f}_2}{2^{n-2}}$} (q13);
    \node[state] (q1n) at (4, \yone) {};
    \node[scale = 0.9] at (4, \yone) {$q_{1,n}$};
    \node[state] (r1) at (2, \yone) {};
    \node[scale = 1] at (2, \yone) {$r_1$};
    \draw[transition] (q1n) edge[out = 160, in = 20] node[above, pos = 0.5, scale = 0.65] {$\dec{\counter{a}_n, \counter{b}_n, \counter{e}_n}{2^{0}}$} (r1);
    \draw[transition] (q1n) edge[out = -160, in = -20] node[below, pos = 0.5, scale = 0.65] {$\dec{\counter{a}_n, \counter{b}_n, \counter{f}_n}{2^{0}}$} (r1);

    \node[state] (qn1n) at (7, \ynone) {};
    \node[scale = 0.65] at (7, \ynone) {$q_{n-1,n}$};
    \draw[transition] (qn1) edge[out = 160, in = 20] node[above, pos = 0.5, scale = 0.65] {$\dec{\counter{a}_{n-1}, \counter{e}_{n-1}}{2^{1}}$} (qn1n);
    \draw[transition] (qn1) edge[out = -160, in = -20] node[below, pos = 0.5, scale = 0.65] {$\dec{\counter{a}_{n-1}, \counter{f}_{n-1}}{2^1}$} (qn1n);
    \node[state] (rn1) at (5, \ynone) {};
    \node[scale = 0.8] at (5, \ynone) {$r_{n-1}$};
    \draw[transition] (qn1n) edge[out = 160, in = 20] node[above, pos = 0.5, scale = 0.65] {$\dec{\counter{a}_n, \counter{b}_n, \counter{e}_n}{2^{0}}$} (rn1);
    \draw[transition] (qn1n) edge[out = -160, in = -20] node[below, pos = 0.5, scale = 0.65] {$\dec{\counter{a}_n, \counter{b}_n, \counter{f}_n}{2^{0}}$} (rn1);

    \node[state] (rn) at (7, \yn) {};
    \node[scale = 1] at (7, \yn) {$r_n$};
    \draw[transition] (qn) edge[out = 160, in = 20] node[above, pos = 0.5, scale = 0.65] {$\dec{\counter{a}_n, \counter{e}_n}{2^{0}}$} (rn);
    \draw[transition] (qn) edge[out = -160, in = -20] node[below, pos = 0.5, scale = 0.65] {$\dec{\counter{a}_n, \counter{f}_n}{2^{0}}$} (rn);

    \draw[return] (r0) edge node[right, scale = 0.65, pos = 0.26] {$\counter{a}_1, \counter{b}_1, \counter{e}_1, \ldots, \counter{f}_n, \counter{w} =? 0$} (u1);

    \node (RET) at (-0.75, \yzero) {};
    \draw[return, rounded corners = 5] (r1) -| (RET.center) |- (u1);
    \draw[return, rounded corners = 5] (rn1) -| (RET.center) |- (u1);
    \draw[return, rounded corners = 5] (rn) -| (RET.center) |- (u1);

    \node (r1ARROW) at (-0.7, \yone) {};
    \draw[return] (r1) -- node[above, scale = 0.6] {$\counter{a}_1, \counter{b}_1, \counter{e}_1, \ldots, \counter{f}_n, \counter{w} =?\,0$} node[below, scale = 0.65] {then $\inc{\counter{a}_1}{2^{n-1}}$} (r1ARROW);

    \node (rn1ARROW) at (-0.7, \ynone) {};
    \draw[return] (rn1) -- node[above, scale = 0.65] {$\counter{a}_{n-1}, \counter{b}_{n-1}, \counter{e}_{n-1}, \counter{f}_{n-1}, \counter{a}_n, \counter{b}_n, \counter{e}_n, \counter{f}_n, \counter{w} =?\,0$} node[below, scale = 0.65] {then $\inc{\counter{a}_{n-1}}{2^{1}}$} (rn1ARROW);

    \node (rnARROW) at (-0.7, \yn) {};
    \draw[return] (rn) -- node[above, scale = 0.65] {$\counter{a}_n, \counter{b}_n, \counter{e}_n, \counter{f}_n, \counter{w} =?\,0$} node[below, scale = 0.65] {then $\inc{\counter{a}_n}{2^{0}}$} (rnARROW);

\end{tikzpicture}
     \caption{
        The layered VASS with nested zero-testing returns $\Nn$ that is constructed from the subset sum game $(\Psi, S)$.
        For clarity of the drawing, there are two \textcolor{blue!40}{\textbf{blue-shaded}} states $p$ (that are the same state) and the \textcolor{red}{\textbf{red}} return transitions are overlapping. 
    }
    \label{fig:N}
\end{figure}

The VASS~$\Nn$ consists of three main parts: the first part is for guessing plays, the second part is a branch guessing the ``sweeping depth'', and then a final part for ``sweeping'' (i.e. checking and resetting) the desired counters, which ends with a return transition. 
See~\cref{fig:N} for a picture of~$\Nn$.

The first part consists of $2n+1$ states $u_1, e_1, \ldots, u_n, e_n, u_{n+1} = p$ that are connected in series by pairs of transitions.
Between $u_i$ and $e_i$ there are two transitions: one transition corresponds to selecting $A_i$ so $\counter{a}_i$ is incremented by one and $\counter{w}$ is incremented by $A_i$, and the other transition corresponds to selecting $B_i$ so $\counter{b}_i$ is incremented by one and $\counter{w}$ is incremented by $B_i$. 
Similarly, between $e_i$ and $u_{i+1}$ there are two transitions: one increments $\counter{e}_i$ and adds $E_i$ to $\counter{w}$, the other increments $\counter{f}_i$ and adds $F_i$ to $\counter{w}$.
Intuitively speaking, the role of $\counter{w}$ is to track the sum of the play and the roles of $\counter{a}_i$, $\counter{b}_i$, $\counter{e}_i$, and $\counter{f}_i$ are to track the number of times $A_i$, $B_i$, $E_i$, and $F_i$ are selected in plays, respectively.
Precisely, for every $1 \leq i \leq n$, the following four transitions are in the first part.
\begin{align*}
    &   \untrans_i^0 = (u_i, A_i\cdot \counter{w} + \counter{a}_i, e_i) \quad
    &&  \extrans_i^0 = (e_i, E_i\cdot \counter{w} + \counter{e}_i, u_{i+1}) \\
    &   \untrans_i^1 = (u_i, B_i\cdot \counter{w} + \counter{b}_i, e_i) \quad
    &&  \extrans_i^1 = (e_i, F_i\cdot \counter{w} + \counter{f}_i, u_{i+1}) 
\end{align*}

After the first part, we introduce branches to new states $q_0, \ldots, q_n$: for every $i \in [0,n]$, there is a transition from $p$ to $q_d$ that represents a choice for the ``sweeping depth''. 
Each of these transitions also subtracts the target sum $S$ from $\counter{w}$; this counter will later be zero-tested to ensure the previously guessed play is winning for the existential player. 
To be precise, the transitions are 
\begin{equation*}
    \brtrans_d = (p, -S \cdot \counter{w}, q_d)\quad \text{ for each } d = 0, 1, \ldots, n.
\end{equation*}

The third part starts from state $q_d$ for each sweeping depth $d = 0, 1, \ldots, n$. 
Intuitively, the state $q_d$ is supposed to be entered after we have exhausted all possible choices of $u_{d+1}, u_{d+2}, \ldots, u_n$ under the branch in which $A_d$ is selected by the universal player.
The purpose of this part is to check and reset all the counters for rounds $d+1, d+2, \ldots, n$. 
At the same time, we also need to verify that all possible choices of $u_{d+1}, u_{d+2}, \ldots, u_n$ have indeed been exhausted. 
Notice that at this moment, we should have $\counter{a}_i = \counter{b}_i = 2^{n-i}$ for $i \geq d + 1$, $\counter{a}_d = 2^{n-d}$ and $\counter{b}_d = 0$. 
The counter values for $\counter{e}_i$ and $\counter{f}_i$ depend on the specific winning strategy; but these choices should be consistent so that $\{\counter{e}_i, \counter{f}_i\} = \{2^{n-i}, 0\}$ for each $i \geq d + 1$. 
This can be checked by a similar selecting structure as in the first part. 
Formally, for each cleaning depth $d = 0, 1, \ldots, n$, we introduce new states $q_{d, d + 1}, q_{d, d+2}, \ldots, q_{d, n}, q_{d, n + 1} = r_d$.
For each $i = d + 1, \ldots, n$ we introduce the following two transitions:
\begin{equation*}
    \swtrans_{d, i}^0 = (q_{d, i}, -2^{n-i} \cdot (\counter{a}_i + \counter{b}_i + \counter{e}_i), q_{d, i + 1}), \quad 
    \swtrans_{d, i}^1 = (q_{d, i}, -2^{n-i} \cdot (\counter{a}_i + \counter{b}_i + \counter{f}_i), q_{d, i + 1}).
\end{equation*}
Moreover, from $q_d$ to $q_{d, d+1}$ we also need to check and reset one of the counters $\counter{e}_d$ and $\counter{f}_d$ (since $\set{\counter{e}_d, \counter{f}_d} = \set{2^{n-d}, 0}$), as well as check $\counter{a}_d = 2^{n-d}$ and $\counter{b}_d = 0$.
For this, we introduce the following two transitions when $d \ge 1$:
\begin{equation*}
    \swtrans_{d, d}^0 = (q_d, -2^{n-d} \cdot (\counter{a}_d + \counter{e}_d), q_{d, d + 1}), \quad 
    \swtrans_{d, d}^1 = (q_d, -2^{n-d} \cdot (\counter{a}_d + \counter{f}_d), q_{d, d + 1}).
\end{equation*}
Note that we only wish to check that $\counter{a}_d = 2^{n-d}$ and not reset the counter; in $\swtrans_{d,d}^0$ and $\swtrans_{d,d}^1$ we have subtracted $2^{n-d}$ from $\counter{a}_d$. 
Looking ahead, we will add back $2^{n-d}$ to $\counter{a}_d$ during the return transition at the end of this sweeping branch as to reset the counter.

For $d = 0$, we only introduce one transition $(q_0, \Vec{0}, q_{0, 1})$ from $q_0$ to $q_{0,1}$ instead of two. 
For convenience, we use $\swtrans_{0,0}^0 = \swtrans_{0,0}^1 = (q_0, \Vec{0}, q_{0, 1})$.

Finally, we use the returns to execute the aforementioned checks.
For all $d \geq 1$, we introduce a return transition $\rettrans{d}$, from $q_{d, n+1} = r_d$, that zero-tests all counters including and above $\counter{a}_d$ (i.e. all of $\counter{a}_d, \counter{b}_d, \counter{e}_d$, $\ldots$, $\counter{f}_n$, and $\counter{w}$), and then adds $2^{n-d}$ back to the counter~$\counter{a}_d$.
When $d = 0$ we require the return transition $\rettrans{0}$, from $q_{0,n+1} = r_0$, to zero-test all of the $4n + 1$ counters. 
In summary, 
\begin{equation*}
    \rettrans{d} =
    \begin{cases}
        (r_d, 4d-4, 2^{n - d} \cdot \counter{a}_d) & \text{ for $d \geq 1$,} \\
        (r_0, 0, \Vec{0}) & \text{ for $d = 0$.}
    \end{cases}
\end{equation*}
Here, we recall that the index $4d - 4$ indicates the nested zero-tests concerning counters above and including $\counter{a}_d$, which is the $(4d-3)$-rd counter.

\paragraph*{Correctness}

We will prove that non-trivial runs in $\Nn$ can be constructed from winning strategies in the subset-sum game $(\Psi, S)$. At first we introduce an abbreviation of simple cycles in $\Nn$.

\subparagraph{Abstracting simple cycles in the layered VASS.}
Consider a simple cycle in $\Nn$ starting and ending in $s$: \begin{itemize}
    \item one first chooses a play $\pi$ during the play part (with transitions $\untrans_i$ and $\extrans_i$), 
    \item then a sweeping depth $d \in [0,n]$ is selected, and the branching transition $\brtrans_d$ is taken,
    \item the counters including and above $\counter{b}_d$ are then swept (with transition $\swtrans_{d,i}^0$ and $\swtrans_{d,i}^1$), and
    \item these swept counters are all zero-tested by the return transition $\rettrans{d}$ from $r_d$ back to $s$.
\end{itemize}

We shall introduce some notation for such simple cycles: let $(\pi, d, \Vec{\varepsilon})$ be a triple where $\pi$ is a play of the subset-sum game $(\Psi, S)$, $d \in [0, n]$ is a number (representing the sweeping depth), and $\Vec{\varepsilon} \in \set{0,1}^{[d,n]}$ is a sequence of bits indexed by $d, d+1, \ldots, n$ (representing the counters that will be swept). 
The notation 
\begin{equation*}
    s(\Vec{x}) \xrightarrow{\pi, d, \Vec{\varepsilon}}_{\Nn} s(\Vec{y})
\end{equation*}
is shorthand for the following run, if it is valid:
\begin{equation*}
    s(\Vec{x}) 
    \xrightarrow{\pathtrans{\pi}}_\Nn p(\Vec{x}_1) \xrightarrow{\brtrans_d}_\Nn q_d(\Vec{x}_2) \xrightarrow{\pathtrans{\Vec{\varepsilon}}}_\Nn r_d(\Vec{x}_3) \xrightarrow{\rettrans{d}}_\Nn s(\Vec{y}),
\end{equation*}
where
\begin{enumerate}[(1)]
    \item $\pathtrans{\pi}$ is a path from $s$ to $p$ of length $2n$, which chooses the edges from $u_i$ to $e_i$ and from $e_i$ to $u_{i+1}$ according to the universal player's and the existential player's choices at round $i$ in~$\pi$.
    For example, if $\pi[u_i] = A_i$, then the transition $\untrans_i^0$ is taken, and if $\pi[e_j] = F_j$, then $\extrans_j^1$ is taken.
    \item $\pathtrans{\Vec{\varepsilon}} = \swtrans_{d,d}^{\Vec{\varepsilon}[d]} \, \swtrans_{d,d+1}^{\Vec{\varepsilon}[d+1]} \, \cdots \, \swtrans_{d,n}^{\Vec{\varepsilon}[n]}$ is a path from $q_d$ to $r_d$ that sweeps the counter $\counter{e}_i$ if $\Vec{\varepsilon}[i] = 0$ and sweeps $\counter{f}_i$ if $\Vec{\varepsilon}[i] = 1$, for each $\max\set{1, d} \leq i \leq n$. 
    Note that if $d=0$, then $\swtrans_{0,0}^{\Vec{\varepsilon}[0]}$ is always $(q_0, \Vec{0}, q_{0,0}) = \swtrans_{0,0}^0 = \swtrans_{0,0}^1$, regardless of the choice of $\Vec{\varepsilon}[0]$.
\end{enumerate}

\subparagraph{Sequential strategies.}
Let's now recall the notion of \emph{sequential strategies} of subset-sum games introduced by Fearnley and Jurdzi\'{n}ski~{\cite[Section 6]{FearnleyJ15}}.
Let $0 \le d \le n$ be a natural number. 
A \emph{$d$-block} is an interval of the form 
\begin{equation*}
    I_d^k \coloneqq [k \cdot 2^{n - d}, (k + 1) \cdot 2^{n - d}),
    \quad \text{ for } k < 2^d.
\end{equation*}

\begin{definition}[Cf.~{\cite[Definition 4]{FearnleyJ15}}] \label{def:seq-win-strategy}
    A \emph{sequential winning strategy} for the existential player is a sequence of $2^n$ winning plays $\pi_0, \pi_1, \ldots, \pi_{2^n - 1}$ such that for every $d$-block $I_d^k$ where $d > 0$,
    \begin{description}
        \item[\textup{\lipicsDescriptionKey{(\swsOneName)}}]
        \hypertarget{itm:swsOne}{if} $k$ is even, then $\pi_i[u_d] = A_d$ for every $i \in I_d^k$;
        
        \item[\textup{\lipicsDescriptionKey{(\swsTwoName)}}]
        \hypertarget{itm:swsTwo}{if} $k$ is odd, then $\pi_i[u_d] = B_d$ for every $i \in I_d^k$; and
        
        \item[\textup{\lipicsDescriptionKey{(\swsThreeName)}}]
        \hypertarget{itm:swsThree}{either} $\pi_i[e_d] = E_d$ for every $i \in I_d^k$, or $\pi_i[e_d] = F_d$ for every $i \in I_d^k$.
    \end{description}
\end{definition}

Notice that every $d$-block is also part of a $d'$-block for every $d' \le d$. 
Hence for each $d$-block $I_d^k$, plays $\pi_i$ where $i \in I_d^k$ agree on their choices for $u_{d'}$ and $e_{d'}$ for all $d' \le d$.

\begin{restatable}[{\cite[Lemma~5]{FearnleyJ15}}]{lemma}{lemSequentialWinningStrategies} \label{lem:sequential-winning-strategies}
    The existential player has a winning strategy if and only if the existential player has a sequential winning strategy.
\end{restatable}

This lemma allows us to convert a winning strategy to a sequential winning strategy, from which we can then construct a run from $s(\Vec{0})$ back to $s(\Vec{0})$ in $\Nn$, proving~\cref{lem:ssg-to-run-in-Nn}.

\begin{proof}[Proof idea behind~\cref{lem:ssg-to-run-in-Nn}] 
    Given~\cref{lem:sequential-winning-strategies}, if the existential player has a winning strategy in $(\Psi, S)$, then they have a sequential one. 
    We then convert a sequential winning strategy $\pi_0, \pi_1, \ldots, \pi_{2^n-1}$ into a run from $s(\Vec{0})$ back to $s(\Vec{0})$ in $\Nn$ as follows.
    A single winning play $\pi_t$ will be used to construct a simple cycle in $\Nn$: $\xrightarrow{\pi_t, d_t, \Vec{\varepsilon}_t}$. 
    First, the run in $\Nn$ selects the transitions corresponding to the players' choices in $\pi_t$.
    The nature of sequential strategies allows us to easily calculate which transitions are taken by the universal player: the binary encoding $t$ corresponds with the universal player's choices (\cref{clm:univ-choose-bit}).
    Second, $d_t$ represents the correct sweeping depth; it is the minimum natural number such that $t+1 = k\cdot 2^{n-d_t}$ for some $k \in \NN$.
    The branching transition $\brtrans_{d_t}$ is taken in $\Nn$.
    The vector $\Vec{\varepsilon}_t \in \set{0,1}^{[d_t, n]}$ is the sequence of bits indexing the sweeping transitions that are taken in $\Nn$.
    The values $\Vec{\varepsilon}_t[i]$ are also determined from $\pi_t$: $\Vec{\varepsilon}_t[i] = 0$ if $\pi_t[e_i] = E_i$, and $\Vec{\varepsilon}_t[i] = 1$ if $\pi_t[e_i] = F_i$.
    Together, we prove that the concatenation of these induced simple cycles forms a run from $s(\Vec{0})$ back to $s(\Vec{0})$ in $\Nn$ (in particular, see~\cref{clm:run-invariant}).
\end{proof}

\paragraph*{Safety}
Let $U \in \NN$; we say that $\Nn$ is \emph{$U$-safe} if, for any $p(\Vec{x})$ reachable from $s(\Vec{0})$, we have $\norm{\Vec{x}} \le U$. 
That is, any counter cannot achieve values above $U$ in any run. Notice that this is different from being bounded, which blocks any attempt to increase some counter to values above $U$. 
We will prove that $\Nn$ is $U$-safe for the value $U$ defined as follows:
\begin{equation} \label{eq:safeness-of-U}
    U \coloneqq 2^n + \sum_{i = 1}^n \left( \max\{A_i, B_i\} + \max\{E_i, F_i\} \right).
\end{equation}

\begin{restatable}{lemma}{lemNisSafe} \label{lem:N-is-safe}
    \proofmargin{app:N-is-safe}
    The layered VASS with nested zero-testing returns $\Nn$ is $U$-safe.
\end{restatable}

\begin{proof}[Proof sketch.]
    The key to proving safety of $\Nn$ is to observe that among every $2^{n-d}$ consecutive return transitions, there must exist a $\rettrans{d'}$ with $d' \le d$. In particular, the return transition $\rettrans{0}$ occurs among every $2^n$ simple cycles, resetting all counters to $0$. Before this return transition is used, every counter other than $\counter{w}$ gets incremented by at most $2^n$; and the counter $\counter{w}$ gets reset in each simple cycle, whose value is always bounded by the maximum possible play value $\sum_{i = 1}^n \left( \max\{A_i, B_i\} + \max\{E_i, F_i\} \right)$ before reset by the branching transitions.
    
    Now to prove the above key observation, we notice that between two occurrences of the same return transition $\rettrans{d}$ there must be a shallower return $\rettrans{d'}$ with $d' < d$. Otherwise, the counter $\counter{a}_d$ keeps increasing and cannot preserve the value $2^{n-d}$ at the second $\rettrans{d}$. This forces every return transition to occur frequently.
\end{proof}

\subsection{Reduction to Layered 1-\texorpdfstring{$\ZZ$}{Z}VASS with Returns}
\label{subsec:ssg-to-layered-returns}

Thanks to~\cref{lem:ssg-to-run-in-Nn}, a winning strategy for the existential player gives rise to a non-empty run from $s(\Vec{0})$ back to $s(\Vec{0})$ in~$\Nn$.
Recall that we have already proved that bounded 1-VAS can simulate layered 1-$\ZZ$VASS with returns (\cref{lem:layered-1-zvass-to-bounded-1-vas}). 
Thus the goal of this section is to argue that the layered VASS with nested zero-testing returns $\Nn$, that is obtained from an arbitrary subset sum game (\cref{lem:ssg-to-run-in-Nn}), can in some way have its runs captured by a layered 1-$\ZZ$VASS with returns $\Rr$. 

Roughly speaking, just like Fearnley and Jurdzi\'{n}ski's simulation of safe counter-stack automata by bounded 1-VASS~\cite{FearnleyJ15}, we will use safety to encode all of the counters of $\Nn$ into a single counter for $\Rr$. 
Given that $\Nn$ is $U$-safe (\cref{lem:N-is-safe}), we can encode the counters of $\Nn$ using different orders of magnitude of $U$; safety tells us that lower-order counters cannot overflow into the higher-order counters.
The counters are encoded in the same order that they are identified in $\Nn$: the play counter $\counter{w}$ is placed on the highest order of magnitude, then $\counter{f}_i$, $\counter{e}_i$, $\counter{b}_i$, and $\counter{a}_i$, for each $i = n, \ldots, 1$.
Given this encoding, a nested zero test amounts to a single comparison of the one counter of $\Rr$.
For example, if $\counter{b}_n$, $\counter{e}_n$, $\counter{f}_n$, and $\counter{w}$ are being zero-tested, then one only needs to check whether the counter value of $\Rr$ is sufficiently small (i.e.~smaller than the order of magnitude of $\counter{b}_n$).
For this, we use the returns of $\Rr$ which check whether the counter was negative and is positive, before and after the return value is added, respectively. 

The difficulty is that the returns of $\Nn$ are `stateful' but returns in $\Rr$ are not.
In $\Nn$, the sweep of depth~$d$ ends at the state $r_d$, where the only possible return transition is $\rettrans{d}$.
Thus $r_d$ determines both which counters are zero-tested and the update applied to the counters after the test.
For example, $\rettrans{0}$ and $\rettrans{1}$ both test all $4n+1$ counters, $\rettrans{0}$ does not update the counters after the test, and $\rettrans{1}$ adds $2^{n-1}$ to~$\counter{a}_1$.
Such a correspondence between the tested and updated counters cannot be respected by $\Rr$; any valid return value can be taken after a successful test (assuming this return value brings the counter to at least 0).

Nevertheless, we will prove the following two facts.
First, for every non-empty run in $\Nn$ from~$s(\Vec{0})$ to~$s(\Vec{0})$, there exists a run in $\Rr$ from~$s(0)$ to~$s(1)$. 
Second, if there exists a run in $\Rr$ from $s(0)$ to $s(1)$, then there exists a winning strategy for the existential player in the subset sum game $(\Psi, S)$.
We will use and prove these facts to establish the following lemma that supports correctness of our reduction. 

\begin{lemma} \label{lem:ssg-to-layered-returns}
    Given a subset-sum game $(\Psi,S)$, one can construct in logarithmic space a layered
    1-$\ZZ$VASS with returns $\Rr$ such that the existential player has a winning strategy
    in $(\Psi,S)$ if and only if $s(0)\run_\Rr s(1)$.
\end{lemma}

\subparagraph*{Construction.}
Fix an instance $(\Psi, S)$ of subset-sum games with $n$ rounds. 
Let $\Nn$ be the layered VASS with returns given by~\cref{lem:ssg-to-layered-returns}.
We will first detail the encoding of the $4n+1$ counters of $\Nn$ into a single counter for $\Rr$ before detailing the states and transitions of $\Rr$.
Recall the order of the counters of $\Nn$:
\[
    \counter{a}_1,\counter{b}_1,\counter{e}_1,\counter{f}_1,\ldots,
    \counter{a}_n,\counter{b}_n,\counter{e}_n,\counter{f}_n,\counter{w}.
\]
The counters $\counter{a}_i$, $\counter{b}_i$, $\counter{e}_i$, and $\counter{f}_i$ count the number of times $A_i$, $B_i$, $E_i$, and $F_i$ are chosen, respectively, while $\counter{w}$ tracks the sum of the current play.

We encode these $4n+1$ counters of $\Nn$ into a single counter for $\Rr$ as a weighted sum. 
We assign the largest weight to $\counter{w}$ so that its difference from $S$ (even by just $\pm 1$) outweighs all other contributions to all other counters in a single cycle.

Recall from~\cref{lem:N-is-safe} that $\Nn$ is $U$-safe (\cref{eq:safeness-of-U}).
Fix $M = 4U^2$.
We use the following encoding function $\textsc{enc} : \ZZ^{4n+1} \to \ZZ$ that is used to convert both configurations and transitions of $\Nn$ to single integers for $\Rr$:
\begin{equation*}
    \enc{\Vec{v}} \coloneqq M^{4n+1} \Vec{v}[\counter{w}] + \sum_{i=1}^n M^{4i}\Vec{v}[\counter{f}_i] +M^{4i-1}\Vec{v}[\counter{e}_i] + M^{4i-2}\Vec{v}[\counter{b}_i] + M^{4i-3}\Vec{v}[\counter{a}_i].
\end{equation*}

\begin{figure}[ht]
    \centering
\begin{tikzpicture}[
    x=1.05cm, y=-1.05cm,
    part frame/.style={draw=black, fill=black!6, dashed, rounded corners=2pt, line width=0.2mm},
    part label/.style={font=\small\sffamily, fill=white, inner xsep=4pt, inner ysep=1pt},
    omitted path/.style={transition, decorate, decoration={snake, amplitude=0.65mm,
        segment length=5mm, pre length=1mm, post length=2.5mm}},
    dummy/.style={state, fill=white, minimum size=5mm},
    update/.style={above, font=\footnotesize, inner sep=2pt}
]
    \draw[part frame] (-3.05,-2.62) -- node[part label] {Play part}
        (10.1,-2.62) |- (-3.05,-1.38) -- cycle;
    \node[state, fill=white] (s) at (-2.45,-2) {$s$};
    \node[state, fill=blue!20] (p1) at (9.5,-2) {$p$};
    \node[state, fill=blue!20] (p2) at (9.5,3) {$p$};
    \draw[blue!40, dashed, line width=0.2mm] (p1) -- (p2);
    \draw[omitted path] (s) -- (p1);

    \draw[part frame] (-0.68,-0.68) -- node[part label] {Sweep part}
        (8.22,-0.68) -- (8.22,6.68) -- (6.68,6.68) -- cycle;
    \node[state] (f) at (-2.45,3) {$f$};
    \draw[gray, densely dotted] (0,0) -- (0,3) (0,4) -- (0,6.48)
        node[below, font=\footnotesize\sffamily, text=black] {Layer $\ell(f)-1$};

    \foreach \row/\depth/\side/\startangle/\endangle in {
        0/0/above/215/66, 1/1/below/220/33, 3/d/above/180/0,
        5/{n-1}/above/140/-33, 6/n/below/145/-66} {
        \node[state, inner sep=0pt, font=\small, fill=white] (q\row) at (7.65,\row) {$q_{\depth}$};
        \node[state, inner sep=0pt, font=\small, fill=white] (r\row) at (\row,\row) {$r_{\depth}$};
        \draw[transition] (p2) -- node[update, sloped, \side, pos=0.35] {$\brtrans_{\depth}$} (q\row);
        \draw[omitted path] (q\row) -- (r\row);

        \ifnum\row=0
            \draw[transition] (r0) to[out=\startangle, in=\endangle] node[update, sloped] {$0$} (f);
        \else
            \coordinate (last) at (r\row.west);
            \pgfmathtruncatemacro{\firstcol}{\row-1}
            \foreach \col in {\firstcol,...,0} {
                \pgfmathtruncatemacro{\gap}{\col==2 || \col==4}
                \ifnum\gap=1
                    \node[inner sep=1pt] (next) at (\col,\row) {$\cdots$};
                \else
                    \node[dummy] (next) at (\col,\row) {};
                \fi
                \draw[transition] (last) -- node[update] {$0$} (next.east);
                \coordinate (last) at (next.west);
            }
            \draw[transition] (next) to[out=\startangle, in=\endangle]
                node[update, sloped, \side] {$-P_{\depth}$} (f);
        \fi
    }
    \draw[decorate, decoration={calligraphic brace, mirror, amplitude=4pt}, line width=0.25mm]
        (-0.24,3.4) -- (2.24,3.4) node[midway, below=4pt, font=\scriptsize\sffamily] {$d$ dummy states};
    \foreach \row in {2,4} {
        \node[fill=white, inner sep=1pt] at (0,\row) {$\vdots$};
        \node at (7.65,\row) {$\vdots$};
    }
    \draw[return] (f) -- node[above, sloped, font=\footnotesize]
        {$+v_j \quad (0\leq j\leq n)$} (s);
\end{tikzpicture}
     \caption{The layered 1-$\ZZ$VASS with returns $\Rr$ obtained from $\Nn$ in~\cref{fig:N}.
    Wavy arrows abbreviate the play and sweeping paths. The two blue nodes represent the same state~$p$.
    Each branch $\brtrans_d$ subtracts $SM^{4n+1}$. Unlabelled circles denote dummy states.
    At $f(y)$, any return value $v_j$ with $-v_j\leq y\leq 0$ may be chosen, even if $j\neq d$.}
    \label{fig:R}
\end{figure}
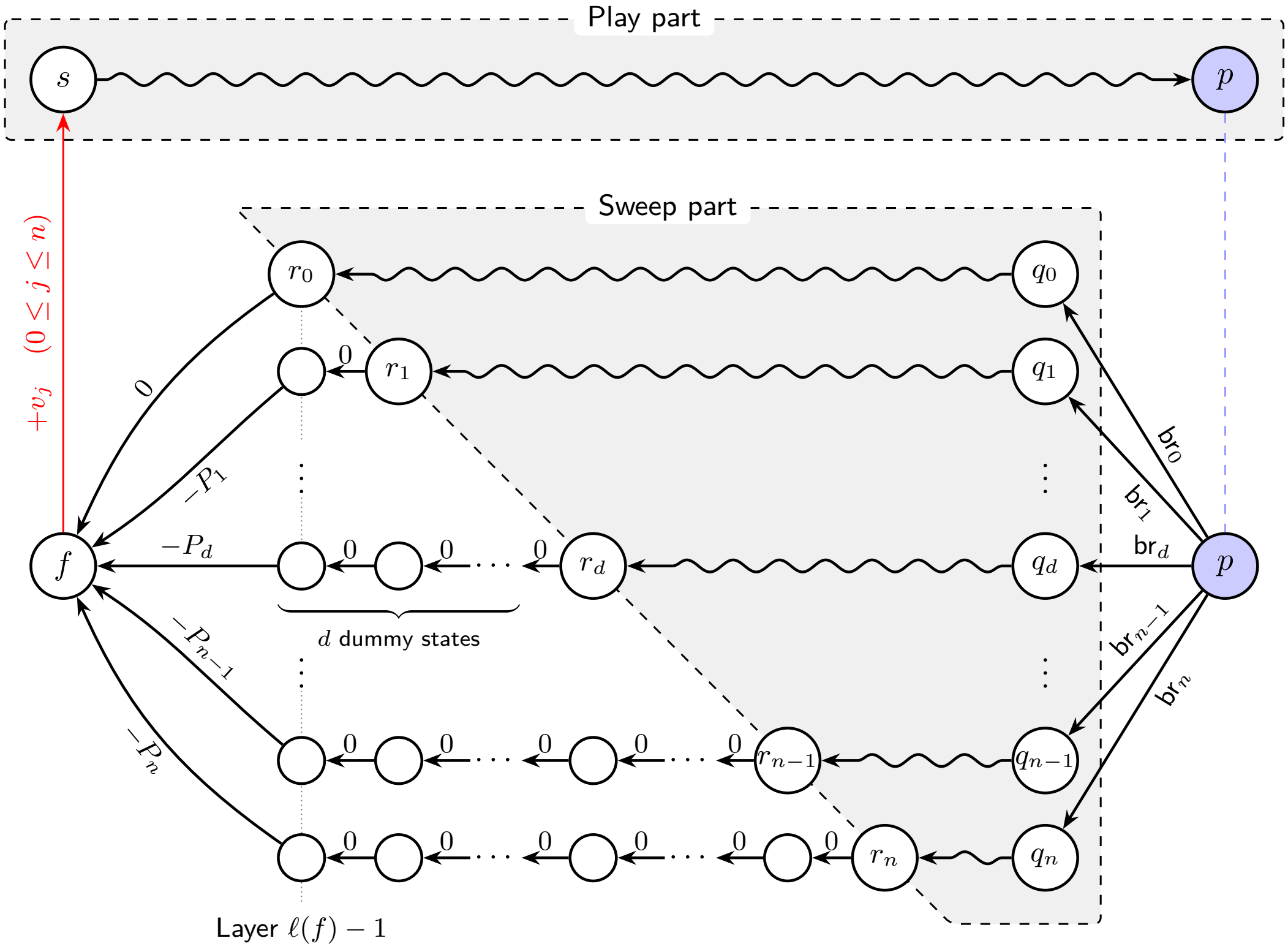

The states and transitions of $\Rr$ are largely the same as the states and transitions of $\Nn$. 
On top of the states of $\Nn$, we add a distinct return state $f$ (into its own layer, one below the layer of the return state $r_0$ of $\Nn$).
We would like to connect each state $r_d$ to $f$ with a single transition, but this is forbidden by the layered structure of $\Rr$.
Accordingly, we insert $d$ distinct dummy states between $r_d$ and $f$ for each $d\in[0,n]$, as shown in~\cref{fig:R}.

The non-return transitions of $\Nn$ are copied over to $\Rr$: if $(p, \Vec{a}, q)$ is a transition in $\Nn$, then $(p, \enc{\Vec{a}}, q)$ is added to $\Rr$. 
The first $d$ transitions on the path from $r_d$ to $f$ have update $0$.
The final transition into $f$ has the \emph{pre-return update} $-P_d$, where $P_0=0$ and $P_d \coloneqq \frac{3}{2} \cdot 2^{n-d} \cdot M^{4d-3}$ for $d\geq 1$.

The return values of $\Rr$ are $\set{v_0, v_1, \ldots, v_n}$ defined by 
\begin{equation*}
    v_d \coloneqq 
    \begin{cases}
        \frac{5}{2} \cdot 2^{n-d} \cdot M^{4d-3} & \text{ if } d \geq 1, \\
        1 
    & \text{ if } d = 0.
    \end{cases}
\end{equation*}
The return values for $d \geq 1$ are chosen to (1) add the desired value of $2^{n-d}$ back to $\counter{a}_d$ as was the case in $\Nn$, and (2) compensate for the pre-return update $-P_d = -\frac{3}{2}\cdot 2^{n-d} \cdot M^{4d-3}$ incurred when transitioning from $r_d$ to $f$. 
Ideally, one would match the transition taken before entering $f$ from $r_d$ with the return value $v_d$ selected when returning to $s$.
This would allow us to faithfully simulate simple cycles of $\Nn$ with simple cycles of $\Rr$.
Although we cannot prove this, we will later argue that the number of times $f$ is entered after $r_d$ is equal to the number of times the return value $v_d$ is selected; this at least allows us to match the effects of runs in $\Nn$ with runs in $\Rr$. 
We note that for $d=0$, the return value $v_d = 1$ is selected so that one can detect when the run has concluded.
In $\Nn$ we explicitly required runs from $s(\Vec{0})$ to $s(\Vec{0})$ to be non-empty which necessitate the use of the return transition $\rettrans{0}$.
Here, in $\Rr$, a run $s(0)$ to $s(1)$ can only be concluded when the return value $v_0 = 1$ is taken because $v_0$ is the only odd-valued transition update in $\Rr$.

\begin{restatable}{claim}{clmLogspaceRr}\label{clm:logspace-Rr}
    \proofmargin{app:logspace-Rr}
    $\Rr$ can be constructed in log-space from $(\Psi, S)$.
\end{restatable}

\subparagraph*{Analysing the effect of simple cycles in $\Rr$.}

Recall that in $\Nn$ we describe a simple cycle with three parameters: $(\pi, d, \Vec{\varepsilon})$. 
The notation $\xrightarrow{\pi, d, \Vec{\varepsilon}}_{\Nn}$ denotes the simple cycle that starts from $s$ with the play part $\pathtrans{\pi}$, then the branching transition $\brtrans_{d}$ which leads to the sweeping $\pathtrans{\Vec{\varepsilon}}$, and finally returns to $s$ through the return transition $\rettrans{d}$.
Here in $\Rr$, the return value need not match the sweeping depth, and the special pre-return update is applied just before the return transition is taken; otherwise the structure of a simple cycle in $\Rr$ is identical to $\Nn$. 
We overload the notation $\pathtrans{\pi}$, $\brtrans_{d}$, and $\pathtrans{\Vec{\varepsilon}}$ to refer to paths in $\Rr$ in exactly the same fashion that they referred to paths in $\Nn$.
For example, in $\Rr$, the $\pathtrans{\pi}$ represents a path through the play part from state $s$ to state $p$ that comprises of the transitions in $\Rr$ that correspond to the transitions $\untrans_i^0$, $\untrans_i^1$, $\extrans_i^0$, and $\extrans_i^1$ in $\Nn$ (that, in particular, match the choices of the universal and existential players in $\pi$).
We introduce the notion $\xrightarrow{\pi, d, \Vec{\varepsilon}, j}_{\Rr}$ to denote a simple cycle containing $\pathtrans{\pi}$, $\brtrans_{d}$, and $\pathtrans{\Vec{\varepsilon}}$ which leads to the state $r_d$, followed by the path from $r_d$ to $f$ with effect $-P_d$, and finally a return with value $v_j$.

Let $\Vec{v} \in \ZZ^{4n+1}$ be the effect of the simple cycle $\xrightarrow{\pi, d, \Vec{\varepsilon}}_{\Nn}$ in $\Nn$. 
Then in $\Rr$ we have $s(x) \xrightarrow{\pi, d, \Vec{\varepsilon}, j}_{\Rr} s(x')$ exactly when 
\begin{equation} \label{eq:update-of-cycle-in-Rr}
    x' = \begin{cases}
        x + \enc{\Vec{v}} - v_d + v_j & \text{ if } d \geq 1,\\
        x + \enc{\Vec{v}} + v_j & \text{ if } d = 0,\\
    \end{cases}
    \qquad 
    \text{ and }
    x' \in [0, v_j].
\end{equation}
Here, we note that $\Vec{v}$, the effect of the simple cycle in $\Nn$, includes the selected return value in~$\Nn$.
In~$\Rr$ this would correspond to adding back $2^{n-d}\cdot M^{4d-3}$ (i.e. adding $2^{n-d}$ back to $\counter{a}_d$), however this value is not necessarily added back because the return depth $j$ may not equal the sweeping depth $d$. 
Furthermore, there is the pre-return update $-P_d = -\frac{3}{2 }\cdot 2^{n-d} \cdot M^{4d-3}$ in $\Rr$ at the very end of its sweeping part.
Together, before taking the return value $v_j$, there is an additional $2^{n-d}\cdot M^{4d-3} + P_d = v_d$ missing from the counter of $\Rr$.
This explains the potential difference $-v_d + v_j$ in~\cref{eq:update-of-cycle-in-Rr}.

\paragraph*{If there is a run in $\Nn$, then there is a run in $\Rr$.}

Here, we will conclude the forward direction of the correctness of the reduction (\cref{lem:ssg-to-layered-returns}): if there is a winning strategy for the existential player in $(\Psi, S)$, then there is a run from $s(0)$ to $s(1)$ in $\Rr$. 
Recall~\cref{lem:ssg-to-run-in-Nn}: if there is a winning strategy for the existential player, then there is a non-empty run from $s(\Vec{0})$ back to $s(\Vec{0})$ in $\Nn$.
It therefore remains to prove that we can generate a run from $s(0)$ to $s(1)$ in $\Rr$ from this non-empty run from $s(\Vec{0})$ to $s(\Vec{0})$ in $\Nn$ (\cref{clm:from-N-to-R}).

\begin{restatable}{claim}{clmFromNtoR} \label{clm:from-N-to-R}
    \proofmargin{app:from-N-to-R}
    If there is a non-empty run in $\Nn$ from $s(\Vec{0})$ to $s(\Vec{0})$, then there is a run from $s(0)$ to $s(1)$ in $\Rr$.
\end{restatable}

\begin{proof}[Proof sketch.]
    Decompose the given run from $s(\Vec{0})$ to $s(\Vec{0})$ in~$\Nn$ into simple cycles $\xrightarrow{\pi, d, \Vec{\varepsilon}}_\Nn$ starting and ending at $s$ and convert them one-by-one into simple cycles in~$\Rr$ by always matching the return depth $j$ to the sweeping depth $d$. 
    There are two main observations behind this idea in the proof of~\cref{clm:from-N-to-R}.
    First, given that $j = d > 0$, we know that the return value given in $\Rr$ correctly compensates for both the pre-return update $-P_d$ and the return added by $\rettrans{d}$ in $\Nn$ (as in~\cref{eq:update-of-cycle-in-Rr}). 
    Second, we use the nested zero-testing returns to upper bound the counter value $\enc{\Vec{z}}$ that is reached at $r_d$ in $\Rr$ before the pre-return update $-P_d$ is taken to reach $f$.
    Together, we will deduce that the value $\enc{\Vec{z}} - P_d$ reached at $f$ is always non-positive, this implies return transitions of $\Rr$ are taken correctly.
\end{proof}

\paragraph*{If there is a run in $\Rr$, then there is a winning strategy in $(\Psi, S)$.}

Now we show that a winning strategy for the existential player in the subset-sum game $(\Psi, S)$ can be read off from a run from $s(0)$ to $s(1)$ in $\Rr$. 
Consider such a run in the following form:
\begin{equation} \label{eq:run-in-Rr}
    s(x_0 = 0) \xrightarrow{\pi_0, d_0, \Vec{\varepsilon}_0, j_0}_{\Rr}
    s(x_1) \xrightarrow{\pi_1, d_1, \Vec{\varepsilon}_1, j_1}_{\Rr}
    \cdots 
    \xrightarrow{\pi_{m-1}, d_{m-1}, \Vec{\varepsilon}_{m-1}, j_{m-1}}_{\Rr}
    s(x_m = 1)
\end{equation}
Since $M=4U^2$ is a multiple of $4$, it is easy to observe that every transition update and every return value except $v_0$ is even.
In order for the run to reach $s(1)$, the return value $v_0 = 1$ must be used. We claim that the first use of $v_0$ leads to $s(1)$ already. Notice that the return value $v_0$ can only be used at configurations $f(0)$ or $f(-1)$. Before its first use, the counter must be even, which means $f(-1)$ is not reachable. Hence the first return with value $v_0$ takes $f(0)$ to $s(1)$. We may assume this is the last transition of the run, i.e., $j_{m-1} = 0$. Under this assumption, we first argue that every play $\pi_t$ that is ``chosen by the run'' is winning for the existential player.
\begin{restatable}{claim}{clmWinningPlaysInRr}\label{clm:winning-plays-in-Rr}
    \proofmargin{app:winning-plays-in-Rr}
    For every $t\in[0,m-1]$, the play $\pi_t$ in~\cref{eq:run-in-Rr} is winning
    for the existential player.
\end{restatable}

\begin{claimproof}[Proof idea.]
    Recall that we encoded $\counter{w}$ to the highest order of magnitude. Before a return transition, any nonzero value in $\counter{w}$, which is supposed to be $\sum \pi_t - S$, is amplified by a factor of $M^{4n+1}$. This value blocks all return values $v_d$ to take place. Thus a return transition can be used only when the play part had chosen a winning play.
\end{claimproof}

It remains to show that the winning plays explored by the run presented in~\cref{eq:run-in-Rr} can be reordered to form a sequential winning strategy.
Let $\rho$ denote that run.
For~$0\leq a<b\leq m$, we denote by $\rho[a,b]$ the sub-run of $\rho$ from $s(x_a)$ to $s(x_b)$.

For $d\in[0,n]$, a \emph{$d$-segment} is a sub-run $\rho[a,b]$ satisfying the following conditions.
\begin{enumerate}[(1)]
    \item Either $a=0$, or the return immediately preceding $\rho[a,b]$
    has depth at most $d$, i.e., $j_{a-1}\leq d$.
    \item The final return of $\rho[a,b]$ has depth at most $d$,
    i.e., $j_{b-1}\leq d$.
    \item All other returns in $\rho[a,b]$ have depth greater than $d$,
    i.e., $j_t>d$ for every $a\leq t<b-1$.
\end{enumerate}

Notice that we use the return depths, rather than sweeping depths, to define segments.
Each return value $v_{j_t}$ used before $s(x_{t+1})$ guarantees $x_{t+1}\in[0,v_{j_t}]$ regardless of the sweeping depth~$d_t$.
Observe the return values themselves form an increasing sequence: $v_0<v_1<\cdots<v_n$. 
The first two conditions state that the return values used before entering/exiting the $d$-segment $\rho[a, b]$ are both at most $v_d$.
Hence $x_a,x_b\in[0,v_d]$ for every $d$-segment $\rho[a,b]$.
In particular, we have $|x_b - x_a|\leq v_d$.

Since the only return of depth zero is the last return of $\rho$, the entire run $\rho[0,m]$ forms a single $0$-segment.
On the other hand, each $n$-segment consists of a single simple cycle.
For every $d\in[n]$, consider splitting each $(d-1)$-segment into consecutive $d$-segments by simply splitting it after every return of depth exactly~$d$.
The following lemma shows that each $(d-1)$-segment splits into exactly two $d$-segments which leads to two branches of the universal choice at round~$d$.

\begin{restatable}{lemma}{lemSSGPackedPairing}\label{lem:ssg-packed-pairing}
    \proofmargin{app:ssg-packed-pairing}
    For every $d\in[n]$, each $(d-1)$-segment $\rho[a, b]$ consists of exactly two consecutive $d$-segments $\rho[a, c]$ and $\rho[c, b]$.
    One of the following holds:
    \begin{itemize}
        \item $\pi_t[u_d] = A_d$ for all $t \in [a, c - 1]$, and $\pi_t[u_d] = B_d$ for all $t \in [c, b - 1]$; or
        \item $\pi_t[u_d] = B_d$ for all $t \in [a, c - 1]$, and $\pi_t[u_d] = A_d$ for all $t \in [c, b - 1]$.
    \end{itemize}
    Moreover, (1) $\pi_t[e_d]$ remains unchanged for all $t \in [a, c - 1]$, and (2) $\pi_t[e_d]$ remains unchanged for all $t \in [c, b - 1]$.
\end{restatable}

\begin{proof}[Proof sketch]
    We will prove, by induction on $d$ (backward from $n$ down to $0$) that every $d$-segment $\rho[a,b]$ has the following properties.
    \begin{enumerate}[(i)]
        \item There are $b - a = 2^{n-d}$ many simple cycles.
        \item There is a unique $\ell \in [a, b-1]$ such that $d_\ell \leq d$; and 
        \item For every $i$ with $d < i \leq n$, the number of depth $i$ sweeps occurring in $\rho[a,b]$ is equal to the number of depth $i$ returns $v_i$ taken in $\rho[a,b]$. 
        Moreover, the effect of the simple cycles in $\rho[a,b]$ is zero on all four counters $\counter{a}_i$, $\counter{b}_i$, $\counter{e}_i$, and $\counter{f}_i$. 
    \end{enumerate}

    The key ingredient in the inductive step is to split  a $(d-1)$-segment into a series of \hbox{$d$-segments}. 
    An \hbox{$A_d$-segment} is a $d$-segment in which all plays $\pi_t$ from this segment have $\pi_t[u_d] = A_d$, and a \hbox{$B_d$-segment} in which all plays $\pi_t$ from this segment have $\pi_t[u_d] = B_d$.
    To prove that the $(d-1)$-segment consists of one \hbox{$A_d$-segment} and one \hbox{$B_d$-segment}, we analyse the equation $q = q_A + q_B$. 
    Here $q$ represents the total number of $d$-segments, $q_A$ is the number of $A_d$-segments, and $q_B$ is the number of $B_d$-segments. 
    To deduce that $q_A = q_B = 1$, we use bounds on the difference between initial and final configurations just before and just after $\rho[a,b]$ is taken, respectively, as well as the choices of $v_d$ and $U$.

    With exactly one $A_d$-segment and one $B_d$-segment, it is straightforward to conclude that the $(d-1)$-segment has properties (i)--(iii). 
    Property (i) is trivial.
    For (ii), notice that an $A_d$-segment must have its unique sweep depth $d_{\ell} = d$, as any shallower sweep asserts $\counter{b}_d \ge 2^{n-d}$ which is impossible when all $b-a = 2^{n-d}$ plays choose $A_d$.
    A similar argument shows that a $B_d$-segment has its unique sweep depth of at most $d-1$, which provides the unique sweep for the whole $(d-1)$-segment.
    For (iii), the numbers of return and sweeps of depth~$d$ match, as the first $d$-segment provides the return, and the \hbox{$A_d$-segment} provides the unique sweep of depth~$d$.
\end{proof}

Finally, we can wrap-up this section with the proof that subset-sum games log-space reduces to reachability in layered 1-$\ZZ$VASS with returns. 

\begin{proof}[Proof of~\cref{lem:ssg-to-layered-returns}]
    Suppose there is a winning strategy for the existential player in $(\Psi,S)$. Then~\cref{lem:ssg-to-run-in-Nn,clm:from-N-to-R} gives rise to a run from $s(0)$ to $s(1)$ in~$\Rr$.

    Conversely, consider the run $\rho$ in~\cref{eq:run-in-Rr}.
    We show that the plays $\pi_0, \pi_1, \ldots, \pi_{m-1}$ can be reordered into a sequential winning strategy.
    By~\cref{lem:ssg-packed-pairing} we know that every $(d-1)$-segment contains two consecutive $d$-segments: one is an $A_d$-segment and the other is a $B_d$-segment.
    Starting with the $0$-segment $\rho[0,m]$,
    we apply~\cref{lem:ssg-packed-pairing} recursively, always listing the
    plays of the $A_d$-segment before those of the $B_d$-segment for $d = 0, 1, \ldots, n$.
    Each $n$-segment consists of a single simple cycle. Hence we obtain $2^n$ plays in total, all of which are winning by~\cref{clm:winning-plays-in-Rr}.

    Fix $d\in[n]$. In the above ordering of plays, the two $d$-segments of each $(d-1)$-segment occupy two consecutive $d$-blocks, each of length $2^{n-d}$.
    In particular, for every $k<2^{d-1}$, the universal player chooses $A_d$ throughout $I_d^{2k}$ and $B_d$ throughout $I_d^{2k+1}$.
    By~\cref{lem:ssg-packed-pairing}, the existential player's choice in round~$d$ is constant within each of these blocks.
    Thus all three conditions~\swsone,~\swstwo, and~\swsthree of the sequential winning strategy (\cref{def:seq-win-strategy}) hold.
    The existential player therefore has a sequential winning strategy and, by~\cref{lem:sequential-winning-strategies}, a winning strategy in $(\Psi,S)$.
\end{proof}

\begin{corollary}\label{cor:ssg-to-bounded-1-vas}
    Subset-sum games reduce in log-space to reachability in bounded 1-VAS with binary encodings. In particular, reachability in bounded 1-VAS is \class{PSPACE}-hard under binary encoding.
\end{corollary}
\begin{proof}
    Combine~\cref{lem:ssg-to-layered-returns} with~\cref{lem:layered-1-zvass-to-bounded-1-vas}
    and recall~\cref{thm:subset-sum-games}.
\end{proof}
\section{Subset-Sum Games can Simulate Bounded VASS}
\label{sec:bounded-vass-to-ssg}

We now consider reachability in bounded VASS, where the dimension is not necessarily fixed.
Since a bounded $d$-VASS $\mathcal V=(Q,T,B)$ has at most $|Q|(B+1)^d$ distinct configurations, whenever one configuration is reachable from another, there exists a run between them of length strictly less than $|Q|(B+1)^d$.
Such a run can be guessed in nondeterministic polynomial space, yielding a $\class{PSPACE}$ upper bound~\cite{HaaseOW16,MazowieckiP19}.
By~\cref{thm:subset-sum-games}, this already implies a polynomial-time reduction from reachability in bounded VASS to subset-sum games.

In this section, however, we establish a more direct simulation of bounded VASS by subset-sum games.
More precisely, given two configurations, we construct a subset-sum game such that every run between these configurations within a given length bound induces a winning strategy, and conversely, every winning strategy induces such a run.

\begin{restatable}{lemma}{BVASSToSSG}
    \label{lem:bvass-to-ssg}
    \proofmargin{app:bvass-to-ssg}
    Reachability in bounded VASS log-space reduces to subset-sum games.
\end{restatable}

We fix a bounded $d$-VASS $\mathcal V=(Q,T,B)$ and two configurations $p(\Vec{x}),q(\Vec{y}) \in \mathcal C$, where $\mathcal C := Q \times [0,B]^d$ is the set of configurations of $\mathcal V$.
Note that $|\mathcal C|=|Q|(B+1)^d$.

\subsection{A Logical Characterization of Runs with Bounded Length}
Following Stockmeyer and Meyer~\cite[Theorem 4.3]{StockmeyerM73}, we first characterize runs from $p(\Vec{x})$ to $q(\Vec{y})$ of bounded length by a quantified formula with $O(\log |\mathcal C|)$ quantifier alternations.
For $\ell\in\NN$ and $c,c'\in\mathcal C$, we recursively define a family of formulas $\phi_\ell(c,c')$ as follows.

\begin{itemize}
    \item For $\ell=0$, we define
    \begin{equation}\label{eq:savitch_0}
        \phi_0(c,c')
        \coloneqq
        (c=c')\lor
        \bigvee_{t\in T}\left(c\xrightarrow{t}_{\mathcal V}c'\right).
    \end{equation}
    \item For $\ell\geq 1$, we define
    \[
        \phi_\ell(c,c')
        \coloneqq
        \exists c_{{\rm mid}}\in\mathcal C\
        \forall (c_1,c_2)\in
        \{(c,c_{{\rm mid}}),(c_{{\rm mid}},c')\}:
        \phi_{\ell-1}(c_1,c_2).
    \]
\end{itemize}
By construction, $\phi_\ell$ has $2\ell$ alternating quantifiers.
The following lemma shows that $\phi_\ell(c,c')$ expresses the existence of a run from $c$ to $c'$ of length at most $2^\ell$.
Its proof can be found in~\cref{app:savitch-formula}.

\begin{restatable}{lemma}{lemSavitchFormula}
    \label{lem:savitch-formula}
    \proofmargin{app:savitch-formula}
    For every $\ell\in\NN$ and every $c,c'\in\mathcal C$,
    the formula $\phi_\ell(c,c')$ is true if and only if there exists a run $\rho$ from $c$ to $c'$ in $\mathcal V$ with $|\rho|\leq 2^\ell$.
\end{restatable}

\subsection{Encoding Recursive Choices by Sums}
We now encode the reachability predicates and quantified choices in $\phi_\ell(c,c')$ in terms of addition over natural numbers.
For convenience, we first introduce a multi-counter variant of subset-sum games, in which the players may choose from finite sets of arbitrary cardinality and increment multiple counters simultaneously.

\subparagraph{Multi-counter subset-sum game.}
A \emph{multi-counter subset-sum game} is a tuple $(\mathcal X,\Phi,\Vec{S})$, where $\mathcal X$ is a finite set of counters, $\Vec{S}\in\NN^{\mathcal X}$ specifies the target, and $\Phi$ is a list of the form $\forall U_1\exists E_1\cdots\forall U_n\exists E_n$ where $U_i,E_i\subseteq\NN^{\mathcal X}$ are nonempty finite sets for every $i\in[n]$.
Since $\mathcal X$ is finite, we can identify $\NN^{\mathcal{X}}$ with $\NN^{|\mathcal{X}|}$ by fixing a counter order.
We therefore use the standard vector notation and terminology for elements of $\NN^{\mathcal X}$.
We write $|\Phi|\coloneqq n$ for the number of rounds and
\[
    \norm{\Phi}\coloneqq
    \max\left\{\norm{\Vec{v}}:\Vec{v}\in\bigcup_{i=1}^n(U_i\cup E_i)\right\}
\]
for the maximum norm of the vectors that can be chosen.

A play is a sequence $\pi=(\Vec{u}_1,\Vec{e}_1,\ldots,\Vec{u}_n,\Vec{e}_n)$ where $\Vec{u}_i\in U_i$ and $\Vec{e}_i\in E_i$ for each $i\in[n]$.
A play $\pi$ is winning for the existential player if $\sum\pi\coloneqq\Vec{u}_1+\Vec{e}_1+\cdots+\Vec{u}_n+\Vec{e}_n=\Vec{S}$.
As in~\cref{subsec:ssg}, a strategy for the existential player is a collection of functions $(\sigma_1,\ldots,\sigma_n)$ with $\sigma_i:\prod_{j=1}^i U_j\to E_i$, and is winning if every play induced by the strategy is winning.

\begin{restatable}{lemma}{lemMultiCounterSSG}
    \label{lem:multi-counter-ssg}
    \proofmargin{app:multi-counter-ssg}
    For every $\ell\in\NN$ and every $c,c'\in\mathcal C$, one can construct a multi-counter subset-sum game $(\mathcal X,\Phi,\Vec{S})$ such that the existential player has a winning strategy if and only if $\phi_\ell(c,c')$ holds.
    Moreover, $|\mathcal X|=4\ell+4$, $|\Phi|=\ell+1$, and $\max\{\norm{\Phi},\norm{\Vec{S}}\}\leq|\mathcal C|$.
\end{restatable}

Fix $\ell\in\NN$ and arbitrary configurations $c,c'\in\mathcal C$.
We enumerate the states as $Q = \{q_0,q_1,\ldots,q_{|Q|-1}\}$ and encode each configuration $q_i(\Vec{x})\in\mathcal C$ by
\[
    \enc{q_i(\Vec{x})}
    \coloneqq
    i(B+1)^d+\sum_{j=1}^d\Vec{x}[j](B+1)^{j-1}.
\]
Since $\norm{\Vec{x}}\le B$ and $i \le |Q|-1$, the encoding function $\textsc{enc}$ is a bijection from $\mathcal{C}$ to $[0, |\mathcal{C}|-1]$.

\subparagraph{Construction.}
We first specify the counter set $\mathcal X$.
Recall that $\phi_\ell(c,c')$ involves $\ell$ pairs of alternating existential and universal quantifiers, each corresponding to choosing a midpoint configuration $c_{{\rm mid}}$ and universally selecting one of the two resulting subruns to be further verified.
We introduce $\ell$ groups of counters indexed by $1,\ldots,\ell$, one for each pair of quantifiers in $\phi_\ell(c,c')$, together with an additional group indexed by $0$ for recording the initial configurations.
For each $i\in[0,\ell]$, the $i$-th group consists of four counters $\mathsf{src}_i$, $\mathsf{mid}_i$, $\mathsf{tgt}_i$, and $\mathsf{verif}_i$.
Intuitively, the first three counters record the encodings of the source, midpoint, and target configurations, respectively, each ranging over $[0,|\mathcal C|-1]$.
The last counter records the universal choice, with $0$ indicating the subrun from $c$ to $c_{{\rm mid}}$ and $1$ indicating the subrun from $c_{{\rm mid}}$ to $c'$.
Then $|\mathcal{X}| = 4(\ell+1)$.

We now construct $\Phi$ with $|\Phi|=\ell+1$ according to the following decomposition:
\[
    \underbrace{\forall U_1}_{\text{initialization}}
    \underbrace{(\exists E_1\forall U_2)
    \cdots
    (\exists E_\ell\forall U_{\ell+1})}_{\text{recursive steps}}
    \underbrace{\exists E_{\ell+1}}_{\text{base case}}.
\]
The $\ell$ intermediate pairs of existential and universal choices correspond, in order, to the $\ell$ pairs of quantifiers in $\phi_\ell(c,c')$.
We specify $U_i$ and $E_i$ for each $i\in[\ell+1]$ by describing which counters the corresponding player increments and the possible combinations of increments.
All counters not mentioned in a choice receive an increment of zero.

First, let $c_{{\rm src},0}=c$, $c_{{\rm mid},0}=c_{{\rm tgt},0}=c'$, and $b_0=0$.
The universal player increments $\mathsf{src}_0$, $\mathsf{mid}_0$, and $\mathsf{tgt}_0$ by $\enc{c_{{\rm src},0}}$, $\enc{c_{{\rm mid},0}}$, and $\enc{c_{{\rm tgt},0}}$, respectively, and $\mathsf{verif}_0$ by $b_0$.
This is the only choice in $U_1$.
Since $b_0=0$, the initial subrun to be verified is the one from $c$ to $c'$, namely the entire run.

For each $i\in[\ell]$, we specify the pair of choices $\exists E_i\forall U_{i+1}$ as follows.
\begin{itemize}
    \item The existential player chooses four configurations $\widehat{c}_{{\rm src},i-1},\widehat{c}_{{\rm mid},i-1},\widehat{c}_{{\rm tgt},i-1},c_{{\rm mid},i}\in\mathcal C$ and a bit $\widehat{b}_{i-1}\in\{0,1\}$.
    The first three configurations and $\widehat{b}_{i-1}$ are guesses of the information previously recorded in group $i-1$, whereas $c_{{\rm mid},i}$ is the newly chosen midpoint configuration.
    To verify these guesses, the existential player increments the counters in group $i-1$ as follows:
    \[
        \begin{aligned}
            \mathsf{src}_{i-1} &\mathrel{+}= |\mathcal C| -\enc{\widehat{c}_{{\rm src},i-1}},
            &\mathsf{mid}_{i-1} &\mathrel{+}= |\mathcal C| -\enc{\widehat{c}_{{\rm mid},i-1}},\\
            \mathsf{tgt}_{i-1} &\mathrel{+}= |\mathcal C| -\enc{\widehat{c}_{{\rm tgt},i-1}},
            &\mathsf{verif}_{i-1} &\mathrel{+}= 1-\widehat{b}_{i-1}.
        \end{aligned}
    \]
    Based on the guessed value $\widehat{b}_{i-1}$, the existential player also specifies the endpoints of the next subrun to be verified and records them together with the newly chosen midpoint:
    \[
        (\mathsf{src}_i,\mathsf{mid}_i,\mathsf{tgt}_i)\mathrel{+}=
        \begin{cases}
            (\enc{\widehat{c}_{{\rm src},i-1}},\enc{c_{{\rm mid},i}},\enc{\widehat{c}_{{\rm mid},i-1}})
            & \text{if } \widehat{b}_{i-1}=0,\\
            (\enc{\widehat{c}_{{\rm mid},i-1}},\enc{c_{{\rm mid},i}},\enc{\widehat{c}_{{\rm tgt},i-1}})
            & \text{if } \widehat{b}_{i-1}=1.
        \end{cases}
    \]
    \item The universal player then chooses $b_i\in\{0,1\}$ and increments $\mathsf{verif}_i$ by $b_i$, thereby selecting which of the two subruns is to be further verified.
\end{itemize}

The final existential choice is used to verify that the selected subrun consists of at most one transition.
The existential player still guesses three configurations $\widehat{c}_{{\rm src},\ell},\widehat{c}_{{\rm mid},\ell},\widehat{c}_{{\rm tgt},\ell}\in\mathcal C$ and a bit $\widehat{b}_\ell\in\{0,1\}$.
Now we only allow guesses satisfying the following condition:
\[
    \begin{cases}
        \phi_0(\widehat{c}_{{\rm src},\ell},\widehat{c}_{{\rm mid},\ell})
        & \text{if } \widehat{b}_\ell=0,\\
        \phi_0(\widehat{c}_{{\rm mid},\ell},\widehat{c}_{{\rm tgt},\ell})
        & \text{if } \widehat{b}_\ell=1.
    \end{cases}
\]
For each such guess, the existential player increments the counters in group $\ell$ as follows:
\[
    \begin{aligned}
        \mathsf{src}_\ell &\mathrel{+}= |\mathcal C| -\enc{\widehat{c}_{{\rm src},\ell}},
        &\mathsf{mid}_\ell &\mathrel{+}= |\mathcal C| -\enc{\widehat{c}_{{\rm mid},\ell}},\\
        \mathsf{tgt}_\ell &\mathrel{+}= |\mathcal C| -\enc{\widehat{c}_{{\rm tgt},\ell}},
        &\mathsf{verif}_\ell &\mathrel{+}= 1-\widehat{b}_\ell.
    \end{aligned}
\]

Finally, for each $i\in[0,\ell]$, we set
\[
    \Vec{S}(\mathsf{src}_i)
    =\Vec{S}(\mathsf{mid}_i)
    =\Vec{S}(\mathsf{tgt}_i)
    =|\mathcal C|,
    \qquad
    \Vec{S}(\mathsf{verif}_i)=1.
\]
This completes the construction of $(\mathcal X,\Phi,\Vec{S})$.

\subparagraph{Correctness.}
By construction, $|\mathcal X|=4\ell+4$, $|\Phi|=\ell+1$, and $\norm{\Phi}\leq\norm{\Vec{S}}=|\mathcal C|$.
For correctness, we note that each counter receives exactly two contributions.
For example, let $i\in[\ell]$ and let $c_{\rm src,i}$ be the source configuration recorded in group $i$.
The counter $\mathsf{src}_i$ is first incremented by $\enc{c_{\rm src,i}}$ in the existential choice from $E_i$ and then by $|\mathcal C|-\enc{\widehat{c}_{\rm src,i}}$ in the existential choice from $E_{i+1}$.
Since its target is $|\mathcal C|$, we must have $\widehat{c}_{\rm src,i}=c_{\rm src,i}$ in every winning play.
The same argument applies to all other counters, forcing every guess made by the existential player to agree with the value previously recorded.
Consequently, the successive existential and universal choices faithfully simulate the alternating quantifiers in $\phi_\ell(c,c')$, while the final existential choice verifies the base case $\phi_0$.
The full proof is deferred to~\cref{app:multi-counter-ssg}.

\subsection{Reduction to Subset-Sum Games}
The multi-counter subset-sum game constructed above has a small number of counters and rounds.
So far, we have described the choices in each round by a set of rules, without explicitly enumerating them, as their number can be exponential in the input size.
We will now translate these rules into sequences of binary choices at the cost of introducing a polynomial number of additional rounds.
By then encoding all counters into a single counter, we obtain the target subset-sum game.
Note that the multi-counter subset-sum games serve only as intermediate constructions and need never be constructed explicitly.
The final subset-sum game can be constructed on the fly in logarithmic space, as we explain at the end of this section.

\subparagraph{Restricting the number of choices.}
Notice that the universal choices already satisfy $|U_i|\leq 2$ for every $i\in[\ell+1]$; it suffices to consider the existential choices.
Observe that if the increments of two counters can be chosen independently, then the existential player can choose them in succession, at the cost of introducing additional rounds in which the universal player has only a trivial choice.
This allows us to reduce the number of choices available per round.

The main difficulty arises when the increments of two counters are interdependent.
In our construction, the existential player often guesses a configuration $c$ and increments two counters: one by the encoding $\enc{c}$ and another by its complement $|\mathcal{C}| -\enc{c}$.
For instance, when $\widehat{b}_{i-1}=0$, guessing $\widehat{c}_{\rm src,i-1}$ determines the increments of both $\mathsf{src}_{i-1}$ and $\mathsf{src}_i$.
The set of possible contributions of this guess is
\begin{equation}\label{eq:game_repr}
    \{(|\mathcal C|-r)\Vec{1}_{\mathsf{src}_{i-1}}+r\Vec{1}_{\mathsf{src}_i}:r\in[0,|\mathcal C|-1]\},
\end{equation}
where $\Vec{1}_x$ denotes the unit vector corresponding to counter $x\in\mathcal X$.

More generally, for every $k\in\NN$ and every $\Vec{u},\Vec{v}\in\NN^{\mathcal X}$, we define $\Split_k(\Vec{u},\Vec{v})\coloneqq\{a\Vec{u}+b\Vec{v}:a,b\in\NN,\ a+b=k\}$.
For sets $A_1,\ldots,A_m\subseteq\NN^{\mathcal X}$, we write 
\[
    A_1+\cdots+A_m\coloneqq\{\sum_{i\in[m]} \Vec a_i:\Vec{a}_i\in A_i\text{ for every }i\in[m]\}
\]
for their Minkowski sum, with the convention that the empty sum is $\{\Vec{0}\}$.
For convenience, we identify a vector $\Vec{b}$ with the singleton $\{\Vec{b}\}$ when taking sums.
Then the set in~\eqref{eq:game_repr} can be written as $\Vec{1}_{\mathsf{src}_{i-1}}+\Split_{|\mathcal C|-1}(\Vec{1}_{\mathsf{src}_{i-1}},\Vec{1}_{\mathsf{src}_i})$.
The following lemma shows that such a set can be generated by a logarithmic number of binary choices.
Its proof can be found in~\cref{app:binary-choices}.

\begin{restatable}{lemma}{BinaryChoices}
    \label{lem:binary-choices}
    \proofmargin{app:binary-choices}
    For every $k\in\NN$ and every $\Vec{u},\Vec{v}\in\NN^{\mathcal X}$, let $m=\lceil\log_2(k+1)\rceil$.
    There exist $m$ sets $A_1,\ldots,A_m\subseteq\NN^{\mathcal X}$ such that
    \[
        \Split_k(\Vec{u},\Vec{v})
        =
        A_1+\cdots+A_m.
    \]
    Moreover, $\norm{A_i}\leq\max\{k\norm{\Vec{u}},k\norm{\Vec{v}}\}$ and $|A_i| \le 2$ for every $i\in[m]$.
\end{restatable}

We now show how to express each of the first $\ell$ existential choice sets as a union of two Minkowski sums of sets of cardinality at most two.
Let $k=|\mathcal C|-1$ and $m=\lceil\log_2|\mathcal C|\rceil$.
For each $i\in[\ell]$, we partition $E_i$ into $E_i^0$ and $E_i^1$ according to the guessed value of $\widehat{b}_{i-1}$.
For each $i\in[\ell+1]$ and $b\in\{0,1\}$, we define the base vector
\[
    \Vec{a}_i^b\coloneqq
    \Vec{1}_{\mathsf{src}_{i-1}}+
    \Vec{1}_{\mathsf{mid}_{i-1}}+
    \Vec{1}_{\mathsf{tgt}_{i-1}}+
    (1-b)\Vec{1}_{\mathsf{verif}_{i-1}}.
\]
Since $\textsc{enc}$ is a bijection from $\mathcal C$ to $[0,k]$, for every $i\in[\ell]$ we have
\[
    \begin{aligned}
        E_i^0={}&\Vec{a}_i^0+\Split_k(\Vec{1}_{\mathsf{src}_{i-1}},\Vec{1}_{\mathsf{src}_i})+\Split_k(\Vec{1}_{\mathsf{mid}_{i-1}},\Vec{1}_{\mathsf{tgt}_i})+\Split_k(\Vec{1}_{\mathsf{tgt}_{i-1}},\Vec{0})+\Split_k(\Vec{0},\Vec{1}_{\mathsf{mid}_i}),\\
        E_i^1={}&\Vec{a}_i^1+\Split_k(\Vec{1}_{\mathsf{src}_{i-1}},\Vec{0})+\Split_k(\Vec{1}_{\mathsf{mid}_{i-1}},\Vec{1}_{\mathsf{src}_i})+\Split_k(\Vec{1}_{\mathsf{tgt}_{i-1}},\Vec{1}_{\mathsf{tgt}_i})+\Split_k(\Vec{0},\Vec{1}_{\mathsf{mid}_i}).
    \end{aligned}
\]
Each $\Split_k$ corresponds to one of the four independently chosen configurations.
Applying~\cref{lem:binary-choices} to each occurrence of $\Split_k$, we obtain
\begin{equation}\label{eq:recursive-choice-decomposition}
    E_i=\bigcup_{b\in\{0,1\}}\left(\sum_{j=0}^{4m}A_{i,j}^b\right),
\end{equation}
where $A_{i,0}^b=\{\Vec{a}_i^b\}$, $|A_{i,j}^b|\leq 2$, and $\norm{A_{i,j}^b}\leq|\mathcal C|$ for every $b\in\{0,1\}$ and $j\in[0,4m]$.

The last existential choice requires a more careful treatment.
Even after fixing $\widehat{b}_\ell$, two of the guessed configurations must satisfy $\phi_0$ and hence cannot be chosen independently.
According to the disjuncts in the definition of $\phi_0$ given in \eqref{eq:savitch_0}, we write
\[
    E_{\ell+1}=\bigcup_{b\in\{0,1\}}
    \left(E_{\ell+1}^{b,=}\cup\bigcup_{t\in T}E_{\ell+1}^{b,t}\right),
\]
where $b$ represents the guessed value of $\widehat{b}_\ell$, and the superscripts $=$ and $t$ correspond to checking equality and a single transition $t$, respectively.
Since equality can be viewed as taking a self-loop with zero effect, we focus on the transition case.
For a fixed transition $t=(p,\Vec{z},q)$, the coordinates of $\Vec{x}$ satisfying $p(\Vec{x})\xrightarrow{t}_{\mathcal V}q(\Vec{x}+\Vec{z})$ can be chosen independently within their respective intervals.
Moreover, increasing $\Vec{x}[j]$ by one increases both $\enc{p(\Vec{x})}$ and $\enc{q(\Vec{x}+\Vec{z})}$ by $(B+1)^{j-1}$, for each $j \in [d]$.
We can therefore apply~\cref{lem:binary-choices} to each coordinate separately.
The following lemma summarizes the resulting decomposition.

\begin{restatable}{lemma}{ExistentialChoices}
    \label{lem:existential-choices}
    \proofmargin{app:existential-choices}
    Let $m=\lceil\log_2|\mathcal C|\rceil$.
    For every $i\in[\ell+1]$, the set $E_i$ can be written as
    \[
        E_i=\bigcup_{h=1}^{s_i}\left(\sum_{j=0}^{4m}A_{i,j}^h\right),
    \]
    where $s_i=2$ for every $i\in[\ell]$ and $s_{\ell+1}\leq 2(|T|+1)$.
    Moreover, $1\leq|A_{i,j}^h|\leq 2$ and $\norm{A_{i,j}^h}\leq|\mathcal C|$ for every $h\in[s_i]$ and $j\in[0,4m]$.
\end{restatable}

By~\cref{lem:existential-choices}, each $E_i$ is a union of $s_i$ Minkowski sums, each consisting of $4m+1$ summands.
For each $i\in[\ell+1]$, we introduce $1+s_i(4m+1)$ fresh counters, namely $\mathsf{sel}_i$ and $\mathsf{aux}_{i,j}^h$ for every $h\in[s_i]$ and $j\in[0,4m]$.
All these counters have target value $1$.

The existential player first decides for each $h\in[s_i]$ whether to select or skip the $h$-th Minkowski sum.
Selecting it increments $\mathsf{sel}_i$ by one, whereas skipping it increments all counters $\mathsf{aux}_{i,j}^h$ with $j\in[0,4m]$ by one.
The existential player then decides for each vector in $A_{i,j}^h$ whether to take it, incrementing $\mathsf{aux}_{i,j}^h$ by one whenever a vector is taken.
Hence, reaching all targets requires selecting exactly one Minkowski sum and taking exactly one vector from each of its summands and none from the other sums.

\begin{restatable}{corollary}{TwoChoiceMultiCounterSSG}
    \label{cor:two-choice-multi-counter-ssg}
    \proofmargin{app:two-choice-multi-counter-ssg}
    For every $\ell\in\NN$ and every $c,c'\in\mathcal C$, one can construct a multi-counter subset-sum game $(\mathcal X',\Phi',\Vec S')$ in which each player has at most two choices per round and the existential player has a winning strategy if and only if $\phi_\ell(c,c')$ holds.
    Moreover,
    \[
        |\mathcal X'|,|\Phi'| = O((\ell+|T|+1)(\log|\mathcal C|+1))
        \quad\text{and}\quad
        \max\{\norm{\Phi'},\norm{\Vec S'}\}\leq|\mathcal C|.
    \]
\end{restatable}

\subparagraph{Encoding multiple counters into a single counter.}
To merge all counters, we use a standard positional encoding, following the hardness proofs for quantified variants of subset sum~\cite{Travers06,FearnleyJ15,chistikov_et_al:LIPIcs.ICALP.2017.94}.
Let $(\mathcal{X}', \Phi', \Vec{S}')$ be the multi-counter subset-sum game obtained from~\cref{cor:two-choice-multi-counter-ssg}.
Let $D$ be the smallest power of two strictly greater than $2|\Phi'|\cdot|\mathcal{C}|$.
Since each player increments each counter by at most $|\mathcal{C}|$ per round, all counter values remain strictly below $D$ throughout the game.
Enumerating the counters in $\mathcal X'$ as $x_0,\ldots,x_{|\mathcal X'|-1}$, we define for every $\Vec v\in\NN^{\mathcal X'}$
\[
    \textsc{pack}(\Vec{v}) \coloneqq \sum_{j=0}^{|\mathcal X'|-1} \Vec{v}(x_j)\, D^j.
\]
Replacing each choice vector $\Vec{v}$ in $\Phi'$ by $\textsc{pack}(\Vec{v})$ and setting the target to $\textsc{pack}(\Vec{S}')$ yields an ordinary subset-sum game.
The faithfulness of the encoding follows immediately from the absence of carries.

To address the space complexity of the reduction, we output the resulting subset-sum game on the fly, without explicitly materializing any intermediate games.
The main subtlety is that configuration encodings involve powers of $B+1$ with exponents up to $d$, and thus may exceed logarithmic space if stored explicitly.
However, integer powering with a binary-encoded base and a unary-encoded exponent is computable in uniform $\mathsf{TC}^0$~\cite{HESSE2002695}.
Since $d$ is polynomially bounded in the input size, each bit of $(B+1)^j$ for $j\in[0,d]$ can therefore be computed on demand in logarithmic space.
We defer the details to~\cref{app:bvass-to-ssg}.
\section{Reachability in Unary 2-VAS is NL-complete}
\label{sec:unary2vas-NL-complete}

\unaryTwoVAS*

Membership in~\class{NL} follows from the fact that even with control states, reachability in unary 2-VASS is in~\class{NL}~{\cite[Corollary~3.3]{BlondinEFGHLMT21}}.
The \class{NL} lower bound for reachability in VASS (of any dimension) is trivial: one already has an underlying directed graph. 
As for lower bounds without states, reachability in unary 3-VAS has been known to be \class{NL}-hard since 1979: Hopcroft and Pansiot proved that arbitrary state-control can be simulated with three additional natural-valued (VAS) counters that receive polynomially bounded updates~{\cite[Lemma~2.1]{HopcroftP79}}.
Reachability in unary bounded 2-VAS is also known to be~\class{NL}-hard: Kaszycki proved that arbitrary state-control can be simulated with two bounded counters that receive polynomially bounded updates~\cite{Kaszycki26}.
Proving \class{NL}-hardness of reachability in unary 2-VAS without states is, unsurprisingly, more challenging.

Nevertheless, to prove \class{NL}-hardness for unary 2-VAS, we reduce from reachability in layered graphs, which is \class{NL}-complete~{\cite[Section~4]{DhayalSS17}}.
Recall that $(V, E, s)$ is a layered graph with source $s \in V$ if there is a layer function $\ell : V \to \NN$ that satisfies: 
(i)~$\ell(s) = 0$, and 
(ii)~for every $(u, v) \in E$, $\ell(v) = \ell(u)+1$.

\begin{lemma}\label{lem:layered-reachability-to-unary-2vas}
    \hyperref[prob:layered-graph-reachability]{Reachability in layered graphs} log-space reduces to \hyperref[prob:vas-reachability]{reachability in unary 2-VAS}.
\end{lemma}

With~\cref{lem:layered-reachability-to-unary-2vas}, two VAS counters suffice to simulate \emph{acyclic} state-control; all acyclic graphs can have dummy nodes and edges added to facilitate a layer function.
Although reachability in layered graphs is \class{NL}-hard, our reduction does not imply that one can simulate arbitrary state-control with two natural-valued counters.
As already detailed in~\cref{rem:three-counters-simulate-states} (on~\cpageref{rem:three-counters-simulate-states}), we cannot hope to improve this simulation. 
In particular, the non-semilinear two-state 3-VASS presented by Hopcroft and Pansiot is cyclic~{\cite[Lemma~2.8]{HopcroftP79}}.

There is a secondary view point that separates the simulation of state-control for VASS and the simulation of directed graphs: VASS with at least one counter have infinitely many configurations and directed graphs do not.
It is possible and often the case that runs witnessing reachability in VASS revisit the same control state with different counter values; it is not necessarily possible to find runs that visit each control state at most once.
On the other hand, paths in directed graphs that witness reachability can trivially be made acyclic: cycles can be removed from paths without affecting connectedness.
Thus, to prove~\class{NL}-hardness of reachability in any model it suffices to prove that simple, linear-length paths in directed graphs can be captured; this is not the same as proving that arbitrary state-control can be simulated by said model. 

The remainder of this section is dedicated to proving~\cref{lem:layered-reachability-to-unary-2vas}.

\begin{mdframed}[style = attractattention] 
    For the rest of this section, we fix our attention on the layered graph $G = (V, E, s)$ with source $s$.
    Suppose the vertices are layered by the function $\ell : V \to \NN$; we define $L \coloneqq \max_{v \in V} \ell(v)$.
    For convenience, we use the numbered nodes $V = \set{1, \ldots, n}$.
    Without loss of generality, we can assume: (1) the instance of reachability in the layered graph starts at the source node $s$ and targets a node $f$ with $\ell(f)=L$, (2) $s$ is the only node in the zeroth layer (i.e.\ for all $v \in V \setminus\set{s}$, $\ell(v) \geq 1$), and (3) $f$ is the only node in layer $L$ (i.e.\ for all $v \in V\setminus\set{f}$, $\ell(v) \leq L-1$).
\end{mdframed}

\subparagraph{Construction.}
In a similar fashion to some of the techniques used to prove simulation-based lower bounds (see, for example, the proofs of~\cite[Lemma~3]{FearnleyJ15} and~\cref{lem:layered-1-zvass-to-bounded-1-vas}), we will encode multiple different values into one integer by placing the values at different orders of magnitude of a fixed, sufficiently large base $M$.
For this proof, let $M \coloneqq 4n(L+1)^2$.

We encode each node $v \in V$ into a positive integer with the function:
\begin{equation*}
    \val{v} \coloneqq \ell(v) M^3 + \ell(v)^2 M^2 + v(M + \ell(v)),
\end{equation*}
and encode these values as candidate 2-VAS configurations (i.e.\ vectors in $\NN^2$) as follows:
\begin{equation*}
    \enc{v} \coloneqq 
    \begin{cases}
        (\val{v}, 0) & \text{ if $\ell(v)$ is even,} \\
        (0, \val{v}) & \text{ if $\ell(v)$ is odd.}
    \end{cases}
\end{equation*}
Let $\Vv$ be the 2-VAS of transitions between candidate configurations: 
\begin{equation*}
    \Vv = \set{\enc{v} - \enc{u} : (u, v) \in E}.
\end{equation*}

\begin{claim}
    The unary 2-VAS $\Vv$ can be constructed in log-space from $G$.
\end{claim}
\begin{claimproof}
    The transitions $\enc{v} - \enc{u} \in \Vv$, for all $(u, v) \in E$, are given by fixed arithmetic formulas.
    Importantly, the value $M = 4n(L+1)^2$ is polynomially bounded in the size of the given layered graph $G$, and so too are the values $\val{v}$ for all $v \in V$. 
    Hence, the initial and target configurations and each transition can be computed and output in unary using logarithmic space.
\end{claimproof}

\subparagraph{Correctness.}
We will now prove that there is a path from $s$ to $f$ in $G$ if and only if there is a run from $\enc{s}$ to $\enc{f}$ in $\Vv$.

The forward implication is straightforward.
Assume there is a path $\pi \in E^*$ from~$s$ to~$f$ in~$G$. 
Suppose that $\pi[i]$ is the edge $(v_{i-1}, v_i) \in E$; let $t_i = \enc{v_{i}} - \enc{v_{i-1}}$ be the corresponding transition in $\Vv$.
Thus, the following is a run in $\Vv$: 
\begin{equation*}
    \enc{s} = \enc{v_0} 
    \xrightarrow{t_1}_\Vv \enc{v_1} 
    \xrightarrow{t_2}_\Vv \cdots 
    \xrightarrow{t_L}_\Vv \enc{v_L} = \enc{f}.
\end{equation*}

For the remainder of the proof, assume there is a run of length~$m$ from~$\enc{s}$ to~$\enc{f}$ in~$\Vv$.
Precisely, suppose the following run witnesses reachability:
\begin{equation*}
    \enc{s} = \Vec{x}_0
    \xrightarrow{t_1}_\Vv \Vec{x}_1
    \xrightarrow{t_2}_\Vv \cdots 
    \xrightarrow{t_m}_\Vv \Vec{x}_m = \enc{f}.
\end{equation*}

\begin{restatable}{claim}{claimUnaryRunLength}
    \label{clm:unary-2vas-run-length}
    \proofmargin{app:unary-2vas-run-length}
    The run has length $m = L$.
\end{restatable}
\begin{claimproof}[Proof idea]
    To prove this equality, we analyse the combined effect that each transition has on the two counters. 
    Precisely, we prove that if $\Vec{x} \xrightarrow{t}_\Vv \Vec{y}$, then $\onenorm{\Vec{y}}-\onenorm{\Vec{x}} \in [M^3, M^3+2LM^2)$.
    The lower bound implies $m \leq L$ and the upper bound implies that $m \geq L$.
\end{claimproof}

For each $i \in [L]$, let $(u_i, v_i) \in E$ be the edge that induces
the transition $t_i = \enc{v_i} - \enc{u_i}$.

\begin{restatable}{claim}{claimUnaryTransitionLayers}
    \label{clm:unary-2vas-transition-layers}
    \proofmargin{app:unary-2vas-transition-layers}
    The $i$-th transition is induced by an edge from the $(i-1)$-th layer: for every $i \in [1,m]$, $\ell(u_i) = i-1$.
\end{restatable}
\begin{claimproof}[Proof idea]
    First, we predominantly use the highest order of magnitude of the encoding (the $\ell(v)M^3$ part) to argue that $\ell(u_i) \leq i-1$ using two observations: (1) $\onenorm{\Vec{x}_{i-1}} < iM^3$, and (2) transitions $t$ that are induced by edges $(u, v) \in E$ with $\ell(u) \geq i$ subtract \emph{at least} $iM^3$ from one of the two counters.
    
    Second, we argue that $\ell(u_i) \geq i-1$ by comparing the combined effect of all transitions $t_1, \ldots, t_L$ with the known overall effect $\enc{f} - \enc{s}$.
    If, at some point, a transition from a lower-than-expected layer $\ell(u_i) \leq i-2$ is used, then the desired counter value cannot be reached: some value will be missing from the final configuration, specifically from the second order of magnitude $\ell(v)^2M^2$.
\end{claimproof}

An important but trivial corollary of~\cref{clm:unary-2vas-transition-layers} is that $\ell(u_i) = \ell(v_{i-1})$ for every $i \in [2,L]$.
Indeed,~\cref{clm:unary-2vas-transition-layers} tells us that $\ell(u_i) = i-1$ and $\ell(u_{i-1}) = i-2$.
We also know that $t_{i-1}$ is a transition that is induced from $(u_{i-1}, v_{i-1}) \in E$; this means that $\ell(v_{i-1}) = \ell(u_{i-1})+1$. 
Hence $\ell(u_i) = \ell(v_{i-1})$.

\begin{restatable}{claim}{claimUnaryPath}
    \label{clm:unary-2vas-path}
    \proofmargin{app:unary-2vas-path}
    $((u_i, v_i))_{i=1}^L$ is a path from $s$ to $f$ in $G$.
\end{restatable}
\begin{claimproof}[Proof idea]
    We need to prove that (1) $u_1 = s$, (2) $v_L = f$, and (3) $v_{i-1} = u_i$.
    The first two equalities follow directly from the fact that $s$ and $f$ are the only nodes in the zeroth and $L$-th layers of $G$, respectively. 
    The third collection of equalities is more challenging to prove. 
    We analyse the value remaining on the counter that $t_i$ subtracts from after $t_i$ has itself been taken. Call this value $r_i$ and set $r_0 = 0$.
    From here there are two main steps in the proof.
    The first is to use the lowest order of magnitude part $v(M + \ell(v))$ of $\enc{v}$ to argue that these remaining values $r_i$ must all be zero. 
    The second is to analyse the relationship between these remaining values.
    Recall that every transition subtracts from one counter and adds to the other and, accordingly, notice that $r_i$ can be computed by taking $r_{i-2}$, adding whatever $t_{i-1}$ adds, and subtracting whatever $t_i$ subtracts.
    Thanks to~\cref{clm:unary-2vas-transition-layers}, the difference between what $t_{i-1}$ adds and what $t_i$ subtracts depends only on $v_{i-1} - u_i$.
    We deduce this difference is zero, and hence $v_{i-1} = u_i$, from the fact that all $r_i = 0$.
\end{claimproof}

\appendix
\renewcommand{\proofmargin}[1]{\ignorespaces}
\section{Reachability in Unary 1-VAS}
\label{app:reach-unary-1VAS}

\begin{corollary} \label{cor:unary-1vas-tc0}
    Reachability in unary 1-VAS is in \class{TC${^0}$}.
\end{corollary}

In short, \class{TC${^0}$} is a circuit complexity class that is a small subclass of~$ \class{P}$. 
The class \class{TC${^0}$} consists of all languages that can be decided by families of Boolean circuits with the following properties (i)~constant depth, (ii)~polynomial size, (iii)~unbounded fan-in, (iv)~there are Boolean and majority gates (\texttt{AND}, \texttt{OR}, \texttt{NOT}, and \texttt{MAJORITY}).
Recall the known relationship between circuit complexity classes~{\cite[Fig.~4.6]{Vollmer99}}:

\begin{center}
    \class{AC${^0}$}
    $\subsetneq$
    \class{TC${^0}$}
    $\subseteq$
    \class{NC${^1}$}
    $\subseteq$
    \class{L}
    $\subseteq$
    \class{NL}
    $\subseteq$
    \class{AC${^1}$}
    $\subseteq$
    \class{TC${^1}$}
    $\subseteq$
    \class{NC${^1}$}
    $\subseteq$
    $\cdots$
    $\subseteq$
    \class{NC}
    $\subseteq$
    \class{P}.
\end{center}

\begin{proof}[Proof of~\cref{cor:unary-1vas-tc0}]
    Let $\Vv \sset \ZZ$ and $x, y \in \NN$ be an arbitrary instance of reachability in 1-VAS; let $n = x + y + \sum_{t \in \Vv} t$ denote the size of the instance encoded in unary.

    \begin{claim}
        There exists a run from $x$ to $y$ in $\Vv$ if and only if there exists $\Vec{v} \in \NN^\Vv$ such that $\sum_{t \in \Vv} t\cdot \Vec{v}[t] = y - x$.
    \end{claim}
    \begin{claimproof}
        First, suppose that $\pi \in \Vv^*$ is a path witnessing reachability from $x$ to $y$ in $\Vv$, i.e.~$x \xrightarrow{\pi}_\Vv y$.
        For each $t \in \Vv$, let $v_t$ be the number of times that $t$ occurs in $\pi$.
        Let $\Vec{v} \in \NN^\Vv$ be the vector such that $\Vec{v}[t] = v_t$. 
        By definition, it follows that $x + \sum_{t \in \Vv} t\cdot \Vec{v}[t] = y$.

        Second, suppose that there exists $\Vec{v} \in \NN^\Vv$ such that $\sum_{t \in \Vv} t\cdot \Vec{v}[t] = y - x$.
        Now, consider any path $\pi \in \Vv^*$ such that (1) for every transition $t \in \Vv$, the number of times $t$ occurs in $\pi$ is $\Vec{v}[t]$, and (2) all positive transitions occur before all negative transitions in $\pi$.
        Condition (1) implies that $\eff{\pi} = y - x$, and condition (2) implies that the run remains non-negative at all times. 
        Hence $x \xrightarrow{\pi}_\Vv y$. 
    \end{claimproof}

    It only remains to prove that the following single integer equation with unary-encoded coefficients can be solved in \class{TC${^0}$}:
    \begin{equation} \label{eq:unary-1zvas}
        \sum_{t \in \Vv} t\cdot \Vec{v}[t] = y - x,
        \qquad \Vec{v}[t] \in \NN
    \end{equation}

    This is a near direct corollary of Elberfeld, Jakoby, and Tantau~{\cite[Theorem 13]{ElberfeldJT12}}: systems of integer linear equations can be solved in \class{TC${^0}$} when the coefficients are specified using a unary encoding.
    To apply their result, one needs to prove that if there exists a solution to~\cref{eq:unary-1zvas}, then there exists a solution vector with entries polynomially bounded in $n$.
    Even though these ideas have already been described by Lohrey and Zetzsche, even for systems with more than one equation~{\cite[Theorem 4.29]{LohreyZ18}}, we provide a quick sketch to conclude this proof.
    
    If there is a run from $x$ to $y$ in $\Vv$, then there exists a run from $x$ to $y$ that never leaves the interval $[0, 2n]$: take any run and rearrange the transitions according to the following rule.
    If the counter is at most $n$, a positive transition is taken next. Otherwise, a negative transition is taken next. 
    The result is that the counter is frequently flipping between being greater than $n$, but importantly the counter value cannot ever be less than $0$ nor be greater than $2n$ by definition of $n$. 
    One can immediately conclude that runs need not contain more than $2n$ transitions (otherwise one can rearrange the run to observe a zero-effect cycle which can be removed).
    Hence if there exists $\Vec{v} \in \NN^\Vv$ such that $\sum_{t \in \Vv} t\cdot \Vec{v}[t] = y - x$, then there exists $\Vec{v}' \in [0,2n]^\Vv$ such that $\sum_{t \in \Vv} t\cdot \Vec{v}'[t] = y - x$.
\end{proof} %
\section{Proof of \texorpdfstring{\cref{main-corollary}}{Corollary \ref{main-corollary}}}
\label{app:main-corollary}

\corMainCorollary*

\begin{proof}
    We prove that reachability in bounded 1-VAS log-space reduces to reachability in binary 2-VAS. 
    Given an arbitrary instance of reachability in bounded 1-VAS $(B, T, x, y )$ with $T \sset [-B,B]$ and $x,y \in [0,B]$, consider the log-space constructible instance of reachability in 2-VAS $(T', \Vec{x}, \Vec{y})$ in which $T' = \set{(t, -t) : t \in T}$, $\Vec{x} = (x, B-x)$, and $\Vec{y} = (y, B-y)$. 
    Every transition of the 2-VAS preserves the sum of the two coordinates.
    Thus, every configuration reachable from $\Vec{x}$ must be of the form $(v,B-v)$ for some $v\in[0,B]$ and $(v, B-v) + (t, -t) \in \mathbb{N}^2$ if and only if $0 \le v + t \le B$.
\end{proof} %
\section{\texorpdfstring{Proofs for \cref{sec:reduction-to-VAS}}{Proofs for Simulation of Layered Integer 1-VASS}}
\label{app:reduction-to-VAS}

\subsection{Proof of \texorpdfstring{\cref{clm:reachable-implies-bounded}}{Claim~\ref{clm:reachable-implies-bounded}}}
\label{app:reachable-implies-bounded}

\clmReachableImpliesBounded*

\begin{proof}
    First, for $q = s$, recall that the only legal counter values are $y \in [0, \norm{R}]$. 
    Since $\norm{\Rr} < M < B$, we deduce that $\enc{q(y)} = \enc{s(y)} = y \in [0,B]$.
    
    For any other state $q \in Q \setminus \set{s}$, we use~\cref{lem:bounded-abs-counters-layered-1zvass} to deduce $\abs{y} \leq L \cdot \norm{\Rr} < M$.
    Since $q$ is reachable from $s$ in the layered graph, we know that $\ell(q) > 0$.
    For the lower bound, observe that $\enc{q(y)} = \ell(q)\cdot 2M^{n+1} + \varsigma(q) + y > M^{n+1} + y > 0$.
    For the upper bound, recall that $\varsigma(q) \le M^n$, and observe that $\enc{q(y)} = \ell(q)\cdot 2M^{n+1} + \varsigma(q) + y < L \cdot 2M^{n+1} + M^n + M < (4L + 1)M^{n+1} = B$.
\end{proof}

\subsection{Proof of \texorpdfstring{\cref{clm:transition-signs}}{Claim~\ref{clm:transition-signs}}}
\label{app:transition-signs}

\clmTransitionSigns*

\begin{proof}
    \begin{description}
        \item[Standard transitions.]
        For every $t = (p, a, q) \in T$, $\inctrans{t} = 2M^{n+1} + \varsigma(q) - \varsigma(p) + a$.
        Recall $\varsigma(q) \leq M^n$, for every $q \in Q$, and $\abs{a} \leq \norm{\Rr} < M$.
        Thus $\inctrans{t} > 2M^{n+1} - M^n - M > M^{n+1}$.
        
        \item[The testing transition.]
        Recall that, $\lambda(f) = (2L-2)\cdot M^{n+1}$ and $\varsigma(f) = M^n$.
        Thus $\testtrans = (2L + 3)\cdot M^{n+1} - M^n > M^{n+1}$.
        
        \item[Return transitions.]
        For every $r \in R$ we have $r \le \norm{R} < B$. Hence $\rettrans{r} = -B + r < 0$.
        \qedhere
    \end{description}
\end{proof}

\subsection{Proof of \texorpdfstring{\cref{lem:run-in-layered-zvass-to-run-in-bvass}}{Lemma~\ref{lem:run-in-layered-zvass-to-run-in-bvass}}}
\label{app:run-in-layered-zvass-to-run-in-bvass}

\lemRunInLayeredZVASSToRunInBVASS*

\begin{proof}
    We will prove $\enc{s(x)} \xrightarrow{h(\rho)}_\Vv \enc{q(z)}$ is a valid run in $\Vv$ with induction on the length of the run.
    
    \proofsubparagraph{Base case.}
    The result is almost trivial when the run is empty. One just needs to notice that $\enc{s(x)} = \lambda(s) + \varsigma(s) + x = x \in [0, B]$ is a valid configuration in $\Vv$.

    \proofsubparagraph{Inductive step.}
    Assume that $s(x) \xrightarrow{\rho}_\Rr p(y) 
    \xrightarrow{\tau}_\Rr q(z)$, where $\rho$ is a run and $\tau \in T \cup R$, and that $\enc{s(x)} \xrightarrow{h(\rho)}_\Vv \enc{p(y)}$. 
    We will argue that $\enc{p(y)} \xrightarrow{h(\tau)} \enc{q(z)}$.
    We perform a case distinction on the type of the last transition $\tau$.
    Recall~\cref{clm:reachable-implies-bounded}: we already know that the target configuration $\enc{q(z)} \in [0,B]$.
    
    \begin{description}
        \item[Case 1: $\tau \in T$ is an ordinary transition.]
        Suppose $\tau = (p, a, q)$.
        Since $q$ can be reached from $p$ via one transition in $\Rr$, we know that $\ell(q) = \ell(p) +1$.
        This means that $\lambda(q) = \lambda(p) + 2M^{n+1}$.
        Additionally, focussing on the counter value, since $p(y) \xrightarrow{\tau}_\Rr q(z)$, we know that $z = y + a$.
        Recall that $\enc{p(y)} = \lambda(p) + \varsigma(p) + y$. 
        Since $\tau = (p, a, q) \in T$, we know that $h(
        \tau) = \inctrans{\tau} = 2M^{n+1} + \varsigma(q) - \varsigma(p) + a$.
        Thus 
        \begin{multline*}
            \enc{p(y)} = \lambda(p) + \varsigma(p) + y
            \xrightarrow{\inctrans{\tau}}_\Vv
            \lambda(p) + 2M^{n+1} + \varsigma(q) + y + a \\
            = \lambda(q) + \varsigma(q) + z
            = \enc{q(z)}.
        \end{multline*}
        
        \item[Case 2: $\tau \in R$ is a return transition.]
        By the semantics of a return transition, we have the states $p = f$ and $q = s$, and that $y \le 0$ and $z = y + \tau \ge 0$. Recall that $h(\tau) = \testtrans \, \rettrans{\tau}$. We need to verify that the following run is legal in $\Vv$ whose target is exactly $\enc{q(z)}$:
        \begin{equation*}
            \enc{p(y)} \xrightarrow{\testtrans} \enc{p(y)} + B - (\lambda(f) + \varsigma(f)) \xrightarrow{\rettrans{\tau}} \enc{p(y)} - (\lambda(f) + \varsigma(f)) + \tau.
        \end{equation*}
        
        For the intermediate configuration, we have
        \begin{align*}
            \enc{p(y)} + B - (\lambda(f) + \varsigma(f)) 
                & = \enc{f(y)} + B - (\lambda(f) + \varsigma(f))\\
                & = \lambda(f) + \varsigma(f) + y + B - (\lambda(f) + \varsigma(f))\\
                &= B + y.
        \end{align*}
        As discussed above, we have $y \le 0$. And by \cref{lem:bounded-abs-counters-layered-1zvass} we have $|y| \le |Q| \cdot \norm{R} \le B$; it is therefore true that $y \in [-B, 0]$, hence $B + y \in [0, B]$ is a valid configuration. 

        For the final configuration, we have 
        \begin{align*}
            \enc{p(y)} - (\lambda(f) + \varsigma(f)) + \tau
                & = \enc{f(y)} - (\lambda(f) + \varsigma(f)) + \tau\\
                & = \lambda(f) + \varsigma(f) + y - (\lambda(f) + \varsigma(f)) + \tau\\
                & = y + \tau\\
                & = \enc{s(y + \tau)} = \enc{q(z)}.
                \qedhere
        \end{align*}
    \end{description}
\end{proof}

\subsection{Proof of \texorpdfstring{\cref{clm:standard-transitions-count}}{Claim~\ref{clm:standard-transitions-count}}}
\label{app:standard-transitions-count}

\clmStandardTransitionsCount*

\begin{claimproof}
    We will prove this claim by contradiction. 
    Recall $2L, \norm{\Rr} < M$ and~\cref{eq:bounds-standard-trans}:
    $2M^{n+1} - M^n - \norm{\Rr} \leq \inctrans{t} \leq 2M^{n+1} + M^n + \norm{\Rr}$, for every $t \in T$.
    
    \proofsubparagraph{Case 1: at most $L-2$ standard transitions.}
    The effect of the at most $L-2$ standard $\inctrans{t}$ transitions in $\pi$ can be upper bounded by
    \begin{multline*}
        \eff{\pi} - \testtrans 
        < (L-2) \cdot \left( 2M^{n+1} + M^n + M  \right) 
        < (2L-4) \cdot M^{n+1} + (2L-4)\cdot M^{n} \\
        \leq (2L-4) \cdot M^{n+1} + M^{n+1} 
        \leq (2L-3) \cdot M^{n+1}.
    \end{multline*}
    This contradicts the lower bound of~\cref{eq:standard-transitions-effect}.

    \proofsubparagraph{Case 2: at least $L$ standard transitions.}
    The lower bound of their combined effect yields 
    \begin{multline*}
        \eff{\pi} - \testtrans 
        \geq L \cdot \left( 2M^{n+1} -  M^n - M \right) 
        > 2L \cdot M^{n+1} - L \cdot M^n - L \cdot M\\
        > (2L - 1) \cdot M^{n+1} - L \cdot M
        > (2L - 2) \cdot M^{n+1} + M^n.
    \end{multline*}
    This contradicts the upper bound of \cref{eq:standard-transitions-effect}.
\end{claimproof}

\subsection{Proof of \texorpdfstring{\cref{clm:kirchhoff-equations}}{Claim~\ref{clm:kirchhoff-equations}}}
\label{app:kirchhoff-equations}

\clmKirchhoffEquations*

Before we prove \cref{clm:kirchhoff-equations}, let's first observe that when the Kirchoff equations \cref{eq:kirchhoff} are violated by some states, there must be at least two states violating it. 
For convenience, we define
\begin{equation*}
    \IN{q} = \sum_{t = (p, a, q) \in T} k_t,
    \quad \text{ and } \quad 
    \OUT{q} = \sum_{t = (q, a, p') \in T} k_t.
\end{equation*}
So \cref{eq:kirchhoff} can be rewritten as $\indicator{q = s} + \IN{q} = \OUT{q} + \indicator{q = f}$.

\begin{claim} \label{clm:kirchoff-fails-for-two}
    Suppose there exists $q \in Q$ that fails its Kirchhoff equation (\cref{eq:kirchhoff}). 
    Then there also exists $q' \in Q \setminus\set{q}$ that also fails its Kirchhoff equation.
\end{claim}

\begin{claimproof}
    Notice that $\sum_{t \in T}k_t = \sum_{i = 0}^n \IN{q_i} = \sum_{i = 0}^n \OUT{q_i}$.
    The following equation can be justified by noticing that the states $s$ and $f$ occur exactly once in the enumeration.
    \begin{equation} \label{eq:in-out}
        \sum_{i = 0}^n \IN{q_i} + \indicator{q_i = s} = \sum_{i = 0}^n \OUT{q_i} + \indicator{q_i = f}.
    \end{equation}
    Notice that w.l.o.g., if $\IN{q} + \indicator{q = s} < \OUT{q} + \indicator{q = f}$, then for~\cref{eq:in-out} to hold, there must exist $q' \in Q \setminus\set{q}$ such that $\IN{q'} + \indicator{q' = s} > \OUT{q'} + \indicator{q' = f}$.
    Hence~\cref{eq:kirchhoff} cannot be violated by just one state.
\end{claimproof}

\begin{claimproof}[Proof of~\cref{clm:kirchhoff-equations}]
    First, notice that 
    \begin{multline*}
        \eff{\pi} - \testtrans
        = \sum_{t = (q_i, a, q_j) \in T} k_t \cdot \inctrans{t} 
        = \sum_{t = (q_i, a, q_j) \in T} k_t \cdot \left(2M^{n+1} + \varsigma(q_j) - \varsigma(q_i) + a \right) \\
        = (L-1)\cdot 2M^{n+1} + \sum_{i = 0}^n \varsigma(q_i) \cdot \left(\IN{q_i} - \OUT{q_i}\right)
        +  \sum_{t = (q_i, a, q_j) \in T} k_t \cdot a.
    \end{multline*}

    Recall~\cref{eq:standard-transitions-effect}: 
    \begin{equation*}
        \eff{\pi} - \testtrans \in \left( (L-1) \cdot 2M^{n+1} + M^n - 2\norm{\Rr}, (L-1) \cdot 2M^{n+1} + M^n \right].
    \end{equation*}
    We therefore deduce that 
    \begin{equation} \label{eq:kirchhoff-contradiction}
        \sum_{i = 0}^n \varsigma(q_i) \cdot \left( \indicator{q_i = s} + \IN{q_i} - \OUT{q_i} - \indicator{q_i = f} \right)
        +  \sum_{t = (p, a, q) \in T} k_t \cdot a
        \in (-2\norm{\Rr}, 0].
    \end{equation}
    Indeed, one first subtracts $(L-1)\cdot 2M^{n+1}$ from \cref{eq:standard-transitions-effect} to cancel it from both sides. Then notice that adding the indicator $\indicator{q_i = s}$ contributes $0$ to the left hand side, as $\varsigma(s) = 0$. Finally, subtracting the indicator $\indicator{q_i = f}$ cancels the $M^n$ term from both endpoints of the interval, as $\varsigma(f) = M^n$.

    Now observe that the first summation 
    \begin{equation*}
        S_1 \coloneqq \sum_{i = 0}^n \varsigma(q_i) \cdot \left(\indicator{q_i = s} + \IN{q_i} - \OUT{q_i} - \indicator{q_i = f}\right)
    \end{equation*}
    is a multiple of $M$, as so is every $\varsigma(q_i)$. 
    Suppose for the sake of contradiction that~\cref{eq:kirchhoff} fails for some state $q_j$. 
    By~\cref{clm:kirchoff-fails-for-two} we can further assume that $j > 0$ (i.e.\ $q_j \neq s$); we require this because $\varsigma(s) = 0$. 
    We will now argue that $S_1$ is a non-zero multiple of $M$.
    Indeed, each coefficient of $\varsigma(q_i) = M^i$ is bounded in absolute value by $\abs{\indicator{q_i = s} + \IN{q_i} - \OUT{q_i} - \indicator{q_i = f}} \le L$.
    Since the coefficients in $S_1$ are sufficiently small, $L < \frac{M}{2}$, terms of different orders in $S_1$ cannot cancel.
    For example, $M^i - L \cdot M^{i-1} > \frac{1}{2}M^i$.
    As $q_j \neq s$ fails its Kirchhoff equation, we have a non-zero multiple of $M^j \geq M$ that forces $S_1 \neq 0$.
    
    We also observe that the second summation $S_2 \coloneqq \sum_{t = (p, a, q) \in T} k_t \cdot a$ satisfies
    \begin{align*}
        \abs{S_2} = \abs{ \sum_{t = (p, a, q) \in T} k_t \cdot a} \le \norm{\Rr} \cdot \sum_{t = (p, a, q) \in T} k_t = \norm{\Rr} \cdot (L - 1).
    \end{align*}

    \proofsubparagraph{Case 1: $S_1 > 0$.}
    Since $S_1$ is a multiple of $M$, we know that $S_1 \geq M = 4(\norm{\Rr}^2 + 1)$.
    Hence
    \begin{equation*}
        S_1 + S_2 
        \geq 4(\norm{\Rr}^2 + 1) - \norm{\Rr}\cdot (L-1)
        > 3\norm{\Rr}^2 > 0.
    \end{equation*}
    This contradicts the upper bound in~\cref{eq:kirchhoff-contradiction}.

    \proofsubparagraph{Case 2: $S_1 < 0$.}
    For similar reasons, we know that $S_1 \leq -M = -4(\norm{\Rr}^2 + 1)$.
    Hence
    \begin{equation*}
        S_1 + S_2 \le -4(\norm{\Rr}^2 + 1) + \norm{\Rr} \cdot (L - 1) 
        \le -4\norm{\Rr}^2 + \norm{\Rr}^2 < -2\norm{\Rr}.
    \end{equation*}
    This contradicts the lower bound in \cref{eq:kirchhoff-contradiction}.
\end{claimproof}

\subsection{Proof of \texorpdfstring{\cref{lem:r-iff-v}}{Lemma~\ref{lem:r-iff-v}}}
\label{app:r-iff-v}

\lemRiffV*

\begin{proof}
    Notice that the ``only if'' direction is exactly~\cref{lem:run-in-layered-zvass-to-run-in-bvass}. 
    We are left to prove the ``if'' direction.

    We fix a run $x \xrightarrow{\pi}_{\Vv} y$. 
    We decompose the run into segments split at return transition as follows:
    \begin{equation*}
        x = x_0 
        \xrightarrow{\pi_1 \rettrans{r_1}}_\Vv x_1 
        \xrightarrow{\pi_2 \rettrans{r_2}}_\Vv \cdots 
        \xrightarrow{\pi_k \rettrans{r_k}}_\Vv x_k 
        \xrightarrow{\sigma} y,
    \end{equation*}
    where $\pi_1, \ldots, \pi_k$ and $\sigma$ contain no return transitions (i.e., they contain only positive-effect transitions).

    First, we shall apply~\cref{lem:ended-with-return} inductively to each run $x_{i-1} \xrightarrow{\pi_i \rettrans{r_i}}_\Vv x_i$.
    If $x_{i-1} \in [0, \norm{R}]$, then we deduce that $s(x_i) \in \Cc$ which means that $x_i \in [0, \norm{R}]$ and $s(x_{i-1}) \run_\Rr s(x_i)$. 
    Indeed, this induction starts from $x = x_0 \in [0, \norm{R}]$.
    We therefore know that 
    \begin{equation*}
        s(x) = s(x_0) 
        \run_\Rr s(x_1) 
        \run_\Rr \cdots 
        \run_\Rr s(x_k).
    \end{equation*}

    We will conclude this proof by arguing that $\sigma$ is empty, and so $s(x_k) = s(y)$ (thereby implying $s(x) \run_\Rr s(y)$).
    Recall~\cref{clm:transition-signs}: all standard transitions and the test transition have effects greater than $M^{n+1}$. 
    If $\sigma$ contained any positive-effect (standard or test) transition, then $\eff{\sigma} > M^{n+1} > \norm{R}$ which contradicts the assumption that $y \in [0, \norm{\Rr}]$.
\end{proof}
\section{\texorpdfstring{Proofs for \cref{sec:ssg-to-intermediates}}{Proofs for Simulation of SSG}}
\label{app:ssg-to-intermediates}

\subsection{Proof of \texorpdfstring{\cref{lem:ssg-to-run-in-Nn}}{Lemma~\ref{lem:ssg-to-run-in-Nn}}}
\label{app:ssg-to-run-in-Nn}

\lemSSGToRunInNn*

Recall that we shall use sequential winning strategies to construct the run. 

\lemSequentialWinningStrategies*

\begin{proof}[Proof idea.]
    First, one can construct a sequential winning strategy by enumerating all plays that conform to the given winning strategy.
    Second, one can convert a sequential winning strategy back into a (standard) winning strategy thanks to~\swsthree.
    Roughly speaking, this condition enforces that the choice of $e_d \in \set{E_d, F_d}$ can only depend on previous choices of the universal player ($u_1, \ldots, u_d$) by specifying that $e_d$ must remain constant over the next $2^{n-d}$ plays in which $u_{d+1}, \ldots, u_n$ will vary over all possible combinations.
\end{proof}

Now we are ready to prove~\cref{lem:ssg-to-run-in-Nn}.

\begin{proof}[Proof of~\cref{lem:ssg-to-run-in-Nn}]
    By~\cref{lem:sequential-winning-strategies}, we can assume there exists a winning strategy for the existential player in the subset-sum game $(\Psi, S)$.
    Let it be $\pi_0, \pi_1, \ldots, \pi_{2^n - 1}$.
    We construct a run in $s(\Vec{0}) \run_\NN s(\Vec{0})$ which is supposed to enumerate all the plays $\pi_0, \pi_1, \ldots, \pi_{2^n-1}$ and perform proper sweeping (checking and resetting) after each play. 
    We now specify the sweeping parameters $d_t$ and $\Vec{\varepsilon}_t$ for each $0 \le t \le 2^n - 1$. 
    Let $d_t$ be the minimum number such that $t + 1 = k \cdot 2^{n - d_t}$ for some $k$. 
    In other words, the cleaning depth $d_t$ is the minimum number~$d$ such that $t$ is the last index in some $d$-block. The vector $\Vec{\varepsilon}_t = (\Vec{\varepsilon}_{t}[ d_t], \Vec{\varepsilon}_{t}[d_t + 1], \ldots, \Vec{\varepsilon}_{t}[n])$ is defined such that, for each $i \in [\max\{1,d_t\},n]$, $\Vec{\varepsilon}_{t}[i] = 0$ if $\pi_t[e_i] = E_i$, and $\Vec{\varepsilon}_{t}[i] = 1$ if $\pi_t[e_i] = F_i$. In other words, $\Vec{\varepsilon}$ corresponds to the existential choices in $\pi_t$ starting from the $d_t$-th round. In particular, when $d_t = 0$ we may assign an arbitrary value to $\Vec{\varepsilon}_{t}[0]$. We will show that the following is a legal run in $\Nn$:
    \begin{equation} \label{eq:run-from-seq-strategy}
        s(\Vec{x}_0 = \Vec{0}) \xrightarrow{\pi_0, d_0, \Vec{\varepsilon}_0}
        s(\Vec{x}_1) \xrightarrow{\pi_1, d_1, \Vec{\varepsilon}_1}
        \cdots 
        \xrightarrow{\pi_{2^n - 1}, d_{2^n - 1}, \Vec{\varepsilon}_{2^n - 1}} s(\Vec{x}_{2^n} = \Vec{0}).
    \end{equation}
    Let $\rho_t$ denote the path underlying the simple cycle $\xrightarrow{\pi_t, d_t, \Vec{\varepsilon}_t}$.

    For an index $t$ we shall use its binary representation of the form $t \eqqcolon (\Vec{b}_t[1] \, \Vec{b}_t[2] \, \cdots \, \Vec{b}_t[n])_2$. In other words, $\Vec{b}_t$ satisfies
    \begin{equation*}
        t = \sum_{\ell = 1}^{n} 2^{n - \ell} \cdot \Vec{b}_t[\ell].
    \end{equation*}

    The following claim shows that the binary representation corresponds to the universal choices in each play.
    
    \begin{claim} \label{clm:univ-choose-bit}
        For every $t \in [0, 2^n - 1]$ and $i \in [1, n]$ we have $\pi_t[u_i] = A_i$ if $\Vec{b}_t[i] = 0$ and $\pi_t[u_i] = B_i$ if $\Vec{b}_t[i] = 1$.
    \end{claim}
    \begin{claimproof}
        Let $k \coloneqq \lfloor t / 2^{n-i} \rfloor$,
        then $t \in I_i^k$. The binary representation of $t$ gives
        \begin{equation*}
            k = \sum_{\ell = 1}^{i} 2^{(n-\ell)-(n-i)} \cdot \Vec{b}_t[\ell]
            = (\Vec{b}_t[1] \, \Vec{b}_t[2] \, \cdots \, \Vec{b}_t[i])_2
            = \sum_{\ell = 1}^{i} 2^{i-\ell} \cdot \Vec{b}_t[\ell]
            \equiv \Vec{b}_t[i] \pmod{2}.
        \end{equation*}
        By the definition of a sequential winning strategy, $\pi_t[u_i] = A_i$ if $k$ is even and $\pi_t[u_i] = B_i$ if~$k$ is odd.
        Since the parity of $k$ is determined by $\Vec{b}_t[i]$, the claim follows.
    \end{claimproof}

    The bit representation of $t$ also allows us to easily express the number of plays enumerated before $\pi_t$ in any $d$-block containing $t$. This number is given by
    \begin{equation*}
        r_{t, d} \coloneqq \sum_{\ell = d + 1}^{n} 2^{n - \ell} \cdot \Vec{b}_t[\ell] = (\Vec{b}_t[d+1] \, \Vec{b}_t[d+2] \, \cdots \, \Vec{b}_t[n])_2.
    \end{equation*}
    In particular, $r_{t, n} = 0$ for every $t$. The meanings of $d_t$ and $r_{t,i}$ are illustrated in~\cref{fig:binary-block-offset}.
    Recall that $d_t$ is the minimum number such that $t + 1 = k \cdot 2^{n - d_t}$ for some $k$; this means that in the binary representation of $t$, the $d_t$-th bit is the last `0'. 

    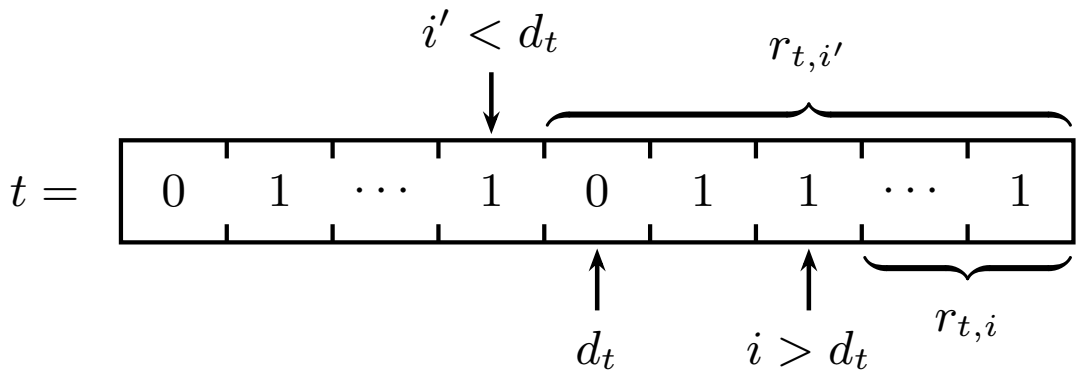
\begin{figure}[htb]
        \centering
        \color{black}
\begin{tikzpicture}[font=\small, baseline, black]
    \def\w{0.7}
    \def\H{0.675}

    \node[anchor=east] at (-0.15,0.5*\H) {$t =$};

    \draw[thick] (0,0) rectangle (9*\w,\H);
    \foreach \k in {1,...,8} {
        \draw[thick] (\k*\w,0) -- (\k*\w,0.12);
        \draw[thick] (\k*\w,\H-0.12) -- (\k*\w,\H);
    }
    \foreach \position/\digit in {1/0,2/1,3/\cdots,4/1,5/0,6/1,7/1,8/\cdots,9/1} {
        \node at ({(\position-0.5)*\w},0.5*\H) {$\digit$};
    }

    \draw[-{Stealth[length=1.5mm,width=1.1mm]}, line width=0.3mm]
        (3.5*\w,\H+0.45) node[above] {$i'<d_t$}
        -- (3.5*\w,\H+0.04);
    \draw[decorate, decoration={calligraphic brace,amplitude=4pt}, line width=0.4mm]
        (4*\w+0.02,\H+0.1) -- (9*\w-0.02,\H+0.1)
        node[midway,above=6pt] {$r_{t,i'}$};

    \draw[-{Stealth[length=1.5mm,width=1.1mm]}, line width=0.3mm]
        (4.5*\w,-0.45) node[below] {$d_t$}
        -- (4.5*\w,-0.04);
    \draw[-{Stealth[length=1.5mm,width=1.1mm]}, line width=0.3mm]
        (6.5*\w,-0.45) node[below] {$i>d_t$}
        -- (6.5*\w,-0.04);
    \draw[decorate, decoration={calligraphic brace,mirror,amplitude=4pt}, line width=0.4mm]
        (7*\w+0.02,-0.1) -- (9*\w-0.02,-0.1)
        node[midway,below=6pt] {$r_{t,i}$};
\end{tikzpicture}
         \caption{
            The binary representation of $t$ for $t < 2^n-1$.
            The sweeping depth $d_t$ is the position of the last zero.
            For $i' < d_t$ and $i \geq d_t$, the numbers of plays enumerated before $\pi_t$ are given by $r_{t, i'}$ and $r_{t, i}$, respectively.
            Notice that since $i \geq d_t$, we know that $r_{t,i} = 2^{n-i} - 1$. 
        }
        \label{fig:binary-block-offset}
    \end{figure}

    The following claim shows that every prefix of~\cref{eq:run-from-seq-strategy} is valid, with the target specified below.
    
    \begin{claim} \label{clm:run-invariant}
        For every $t \in [0, 2^n]$, the path
        $\rho_0 \cdots \rho_{t-1}$ induces a run from
        $s(\Vec{0})$ to $s(\Vec{x}_t)$.
        We have $\Vec{x}_{2^n} = \Vec{0}$.
        Moreover, for every $t < 2^n$, we have
        $\Vec{x}_t[\counter{w}] = 0$ and, for every $i \in [1,n]$,
        \begin{align}
        \begin{split} \label{eq:correct-counter-values-induction}          
            \Vec{x}_t[\counter{a}_i]
            &= 2^{n-i} \cdot \Vec{b}_t[i]
               + r_{t,i} \cdot (1-\Vec{b}_t[i]), \\
            \Vec{x}_t[\counter{b}_i]
            &= r_{t,i} \cdot \Vec{b}_t[i], \text{ and }\\
            \bigl(\Vec{x}_t[\counter{e}_i],
                  \Vec{x}_t[\counter{f}_i]\bigr)
            &=
            \begin{cases}
                (r_{t,i},0) & \text{if }\pi_t[e_i] = E_i, \\
                (0,r_{t,i}) & \text{if }\pi_t[e_i] = F_i.
            \end{cases}
        \end{split}
        \end{align}
    \end{claim}
    \begin{claimproof}
        We prove the claim by induction on $t$.
        For $t = 0$, we have $\Vec{b}_0 = \Vec{0}$, and all the counters have zero value at $\Vec{x}_0$. So the claim holds for $t = 0$.

        Now suppose that the claim holds for some $t < 2^n$. We focus on the simple cycle $\xrightarrow{\pi_t, d_t, \Vec{\varepsilon}_t}$.
        The play part $\pathtrans{\pi_t}$ only increases counters and is therefore enabled at $s(\Vec{x}_t)$.
        Since $\pi_t$ is winning and $\Vec{x}_t[\counter{w}] = 0$, the value of $\counter{w}$ after the play part is exactly $S$.
        Thus $\brtrans_{d_t}$ is enabled and subtracts $S$ from $\counter{w}$ to reset it to zero.
        Let $q_{d_t}(\Vec{z}_t)$ be the configuration reached after this branch, that is, 
        \begin{equation*}
            s(\Vec{x}_t) \xrightarrow{\pathtrans{\pi_t} \brtrans_{d_t}} q_{d_t}(\Vec{z}_t).
        \end{equation*}
        From the above argument, we know that $\Vec{z}_t[\counter{w}] = 0$. 
        Now we focus on other counters $\counter{a}_i$, $\counter{b}_i$, $\counter{e}_i$, and $\counter{f}_i$.
        Fix an index $i \in [1,n]$, and let $k \coloneqq \lfloor t / 2^{n-i} \rfloor$, so that $t \in I_i^k$.
        By the induction hypothesis, we have 
        \begin{equation*}
            \Vec{x}_t[\counter{e}_i] = r_{t, i} \cdot \indicator{\pi_t[e_i] = E_i}, 
            \quad 
            \Vec{x}_t[\counter{f}_i] = r_{t, i} \cdot \indicator{\pi_t[e_i] = F_i}.
        \end{equation*}

        During the play part, we take $\untrans_i^0$ if $\pi_t[u_i] = A_i$, otherwise we take $\untrans_i^1$ if $\pi_t[u_i] = B_i$. 
        Since $\brtrans_{d_t}$ only changes $\counter{w}$, and thanks to~\cref{clm:univ-choose-bit} and the induction hypothesis, we have
        \begin{align*}
            \Vec{z}_t[\counter{a}_i]
            = 2^{n-i} \cdot \Vec{b}_t[i]
               + (r_{t,i}+1) \cdot (1-\Vec{b}_t[i]), \quad
            \Vec{z}_t[\counter{b}_i]
            = (r_{t,i}+1) \cdot \Vec{b}_t[i].
        \end{align*}
        
        Similarly, during the play part, we take $\extrans_i^0$ if $\pi_t[e_i] = E_i$, otherwise we take $\extrans_i^1$ if $\pi_t[e_i] = F_i$.
        Again, since $\brtrans_{d_t}$ only changes $\counter{w}$, we know that the counter values at configuration $q_{d_t}(\Vec{z}_t)$ satisfy:
        \begin{equation*}
            \Vec{z}_t[\counter{e}_i] = (r_{t, i} + 1) \cdot \indicator{\pi_t[e_i] = E_i}, 
            \quad 
            \Vec{z}_t[\counter{f}_i] = (r_{t, i} + 1) \cdot \indicator{\pi_t[e_i] = F_i}.
        \end{equation*}
        
        We now follow the sweeping part from $q_{d_t}(\Vec{z}_t)$.
        If $d_t = 0$, the initial transition $\swtrans_{0,0}^{\Vec{\varepsilon}_{t}[0]}$ has zero effect.
        For the remaining transitions, fix $i \in [n]$, and we distinguish three cases.

        \begin{description}
            \item[The case $i < d_t$.] 
            No sweeping transition affects the four counters $\counter{a}_i, \counter{b}_i, \counter{e}_i, \counter{f}_i$ for round $i$, so their values do not change from $\Vec{z}_t$.
            We just need to verify that~\cref{eq:correct-counter-values-induction} is satisfied for $t + 1$.
            By the minimality of $d_t$, the indices $t$ and $t+1$ belong to the same $i$-block.
            Thus $\Vec{b}_{t+1}[i] = \Vec{b}_t[i]$ and $r_{t+1,i} = r_{t,i}+1$.
            By definition of sequential strategies, $\pi_t$ and $\pi_{t+1}$ agree on their existential choice at round $i$. 
            Hence the values of $\counter{a}_i, \counter{b}_i, \counter{e}_i, \counter{f}_i$ satisfy~\cref{eq:correct-counter-values-induction}.

            \item[The case $i = d_t \geq 1$.]
            By definition of $d_t$, the number $t+1$ is an odd multiple of $2^{n-d_t}$ (recall that the $d_t$-th bit of $t$ is the last `0').
            In particular, $\Vec{b}_t[d_t] = 0$ and $r_{t,d_t} = 2^{n-d_t}-1$.
            Thus at $q_{d_t}(\Vec{z}_t)$ we have $\Vec{z}_t[\counter{a}_{d_t}] = 2^{n-d_t}$ and $\Vec{z}_t[\counter{b}_{d_t}] = 0$, while $(\Vec{z}_t[\counter{e}_{d_t}], \Vec{z}_t[\counter{f}_{d_t}]) = (2^{n-d_t}, 0)$ if $\pi[e_i] = E_i$, otherwise $(\Vec{z}_t[\counter{e}_{d_t}], \Vec{z}_t[\counter{f}_{d_t}]) = (0, 2^{n-d_t})$. 
            By the definition of $\Vec{\varepsilon}_t[d_t]$, the transition $\swtrans_{d_t,d_t}^{\Vec{\varepsilon}_{t}[d_t]}$ is enabled and sets all four counters $\counter{a}_{d_t}, \counter{b}_{d_t}, \counter{e}_{d_t}, \counter{f}_{d_t}$ to zero.
            Since $\Vec{b}_{t+1}[d_t] = 1$ and $r_{t+1,d_t} = 0$, the values of $\counter{b}_{d_t}, \counter{e}_{d_t}, \counter{f}_{d_t}$ satisfy~\cref{eq:correct-counter-values-induction}.
            The expected value for $\counter{a}_i$ is $2^{n - i}$, which will be fulfilled upon the return transition which adds exactly $2^{n-d_t}$ back to $\counter{a}_{d_t}$

            \item[The case $i > d_t$.]
            In this case $t+1$ is a multiple of $2^{n-i+1}$, and we must have $\Vec{b}_t[i] = 1$ and $r_{t,i} = 2^{n-i}-1$.
            Consider the sweeping transitions which are performed in increasing order of $i$.
            Before $\swtrans_{d_t,i}^{\Vec{\varepsilon}_t[i]}$ is taken, all preceding sweeping transitions have affected only counters with indices less than $i$.
            Hence the four counters $\counter{a}_i, \counter{b}_i, \counter{e}_i, \counter{f}_i$ still have their values from $\Vec{z}_t$.
            In particular, $\Vec{z}_t[\counter{a}_i] = \Vec{z}_t[\counter{b}_i] = 2^{n-i}$, while $(\Vec{z}_t[\counter{e}_{i}], \Vec{z}_t[\counter{f}_{i}]) = (2^{n-i}, 0)$ if $\pi[e_i] = E_i$, otherwise $(\Vec{z}_t[\counter{e}_{i}], \Vec{z}_t[\counter{f}_{i}]) = (0, 2^{n-i})$. 
            By the definition of $\Vec{\varepsilon}_{t}[i]$, the transition $\swtrans_{d_t,i}^{\Vec{\varepsilon}_{t}[i]}$ is therefore enabled and sets all four counters $\counter{a}_i, \counter{b}_i, \counter{e}_i, \counter{f}_i$ to zero.
            These counters remain zero throughout the rest of the sweeping part.
            If $t+1 < 2^n$, then $\Vec{b}_{t+1}[i] = 0$ and $r_{t+1,i} = 0$. 
            So~\cref{eq:correct-counter-values-induction} is satisfied.
        \end{description}

        It follows that all sweeping transitions are enabled and $\counter{w}$ remains zero throughout.
        If $d_t \geq 1$, then $\counter{a}_{d_t}, \counter{b}_{d_t}$, $\counter{e}_{d_t}$, $\counter{f}_{d_t}$, and all counters for rounds $i > d_t$ are zero after sweeping.
        If $d_t = 0$, then all counters are zero after sweeping.
        Hence the nested zero-testing return transition $\rettrans{d_t}$ is enabled and taking this return transition yields $s(\Vec{x}_{t+1})$ because $2^{n-d_t}$ is added back to $\counter{a}_{d_t}$.
        For $t+1 < 2^n$, the three cases above establish the required counter values.
        For $t+1 = 2^n$, we have $d_t = 0$, so $\Vec{x}_{2^n} = \Vec{0}$.
        This completes the induction.
    \end{claimproof}

    Taking $t = 2^n$ in \cref{clm:run-invariant} gives the desired non-empty run from $s(\Vec{0})$ back to $s(\Vec{0})$.
\end{proof}

\subsection{Proof of \texorpdfstring{\cref{lem:N-is-safe}}{Lemma~\ref{lem:N-is-safe}}}
\label{app:N-is-safe}

\lemNisSafe*

\begin{proof}
    Consider any run from $s(\Vec{0})$ in $\Nn$. We may decompose it into simple cycles with a possibly empty suffix:
    \begin{equation} \label{eq:run-of-safety}
        s(\Vec{x}_0 = \Vec{0}) \xrightarrow{\rho_1} s(\Vec{x}_1) \xrightarrow{\rho_2} \cdots \xrightarrow{\rho_m} s(\Vec{x}_m) \xrightarrow{\sigma} p(\Vec{x}).
    \end{equation}
    Here, each $\rho_i$ is a simple cycle in $\Nn$ and $\sigma$ is some prefix of a simple cycle in $\Nn$.
    We will show that any counter in $\Vec{x}$ is bounded by $U$.
    At first, we focus on the prefix leading to $s(\Vec{x}_m)$.
    We argue that the return transition $\rettrans{d}$ is used frequently for each $d$.
    \begin{claim}
        Let $1 \le i < j \le m$. For any $d \in [0, n]$, if $j - i \ge 2^{n - d}$, then for some $j \le d$ the transition $\rettrans{j}$ occurs on $\rho_i \rho_{i+1} \cdots \rho_{j - 1}$.
    \end{claim}
    \begin{claimproof}
        We prove by backward induction on $d$ from $n$ down to $0$.
        The base case $d = n$ is trivial, since any simple cycle must end with a return $\rettrans{j}$ for some $j \le n$.
        Now suppose $d < n$. We may split the interval $[i, j]$ into two halves, each of length no less than $2^{n - (d + 1)}$. By induction hypothesis, there are two simple cycles $\rho_\ell$ and $\rho_r$ with $\ell < r$, whose return transitions have depth at most $d + 1$, and each belongs to one half of the interval $[i, j]$.
        Pick~$\ell$ and $r$ so that in between no simple cycle contains a return with depth at most $d + 1$.
        Assume for the sake of contradiction, that no return with depth no larger than $d$ occurs in $\rho_i\rho_{i+1}\cdots \rho_{j-1}$.
        Then the return transitions in both $\rho_\ell$ and $\rho_r$ must have depth exactly $d + 1$.
        Immediately after $\rho_\ell$, we must have $\Vec{x}_{\ell}[\counter{a}_{d + 1}] = 2^{n - (d + 1)}$ and $\Vec{x}_{\ell}[\counter{b}_{d + 1}] = 0$ according to the zero-testing return in $\rho_\ell$.
        And immediately before the sweeping part of $\rho_r$, the counter $\counter{a}_{d + 1}$ must contain the exact value $2^{n - (d + 1)}$ so that the sweeping of $\rho_r$ can set it to zero, and the zero-testing return of $\rho_r$ can pass.
        Similarly, the counter $\counter{b}_{d+1}$ must be zero at this point.
        However, each play part of $\rho_t$ for $\ell < t \le r$ must increase one of $\counter{a}_{d + 1}$ and $\counter{b}_{d+1}$. 
        No sweeping part can decrease them, as we have assumed that the sweeping depth for each such $\rho_t$ is larger than $d + 1$.
        This leads to a contradiction.
    \end{claimproof}
    
    In particular, within every contiguous block of $2^n$ simple cycles, there will be a return transition with depth $0$ that forces every counter to be zero.
    We may therefore assume that $m < 2^n$ in~\cref{eq:run-of-safety}.
    After each $\rho_t$, the counter $\counter{w}$ remains zero, and each other counter can be incremented by at most 1.
    Finally, we look at the suffix $\sigma$ of the run, which is a prefix of a simple cycle. 
    Again, each counter other than $\counter{w}$ is incremented by at most 1. 
    The counter $\counter{w}$ itself is not larger than the sum of values chosen by the play part, and hence bounded by $\sum_{i = 1}^n \left(\max\{A_i, B_i\} + \max\{E_i, F_i\}\right)$.
    By the fact that $m < 2^n$, we deduce that every counter value in $\Vec{x}$ is bounded by 
    \begin{equation*}
        \max\left\{2^n, \sum_{i = 1}^n \left(\max\{A_i, B_i\} + \max\{E_i, F_i\}\right)\right\} \le U.
    \end{equation*}
    Hence $\Nn$ is $U$-safe.
\end{proof}

\subsection{Proof of \texorpdfstring{\cref{clm:logspace-Rr}}{Claim~\ref{clm:logspace-Rr}}}
\label{app:logspace-Rr}

\clmLogspaceRr*

\begin{proof}
    Recall that the play part of $\Nn$ has $2n$ pairs of transitions and that
    there is one sweeping part for each depth $d\in[0,n]$.
    We can enumerate the states and transitions of $\Rr$ in log-space by keeping
    track of the round, the sweeping depth, and the position along the path from $r_d$ to~$f$.

    To compute the update $\enc{\Vec{a}}$ of a transition, it suffices to consider
    the non-zero coordinates of $\Vec{a}$, of which there are at most three.
    For example, recall that in $\Nn$ the transition $\swtrans_{d,i}^0$ subtracts $2^{n-i}$ from counters $\counter{a}_i$, $\counter{b}_i$, and $\counter{e}_i$; the update corresponding to $\swtrans_{d,i}^0$ in $\Rr$ for $i>d$ is $-2^{n-i}(M^{4i-3}+M^{4i-2}+M^{4i-1})$.
    Thus we can output the updates directly from the indices of the transitions
    without storing any $(4n+1)$-dimensional vector.
    
    We can compute $U$ in log-space by adding the terms in~\cref{eq:safeness-of-U} one bit at a time. 
    The largest power of $M=4U^2$ that we need is $M^{4n+1}$, so all updates have polynomial bit length.
    Just as explained in the proof of~\cref{lem:layered-1-zvass-to-bounded-1-vas}, we can compute
    these powers and their products with the input numbers in log-space.
    This also gives $-P_d$ and $v_d$ for $d\geq 1$; for $d=0$ we simply output $P_0=0$ and $v_0=1$.
\end{proof}

\subsection{Proof of \texorpdfstring{\cref{clm:from-N-to-R}}{Claim~\ref{clm:from-N-to-R}}}
\label{app:from-N-to-R}

\clmFromNtoR*

\begin{proof}
    Let $\rho$ be a non-empty run in $\Nn$ from $s(\Vec{0})$ back to $s(\Vec{0})$. Notice that the configuration $s(\Vec{0})$ can only be reached after a depth-0 sweeping and return, as larger depths always leave at least the $\counter{a}_1$ positive.
    We may assume that $\rho$ contains exactly one simple cycle with sweeping and return at depth 0. Decompose $\rho$ as follows:
    \begin{equation}
        s(\Vec{x}_0 = \Vec{0}) \xrightarrow{\pi_0, d_0, \Vec{\varepsilon}_0}_{\Nn}
        s(\Vec{x}_1) \xrightarrow{\pi_1, d_1, \Vec{\varepsilon}_1}_{\Nn}
        \cdots 
        \xrightarrow{\pi_{m - 1}, d_{m - 1}, \Vec{\varepsilon}_{m - 1}}_{\Nn} s(\Vec{x}_{m} = \Vec{0}),
    \end{equation}
    where $d_t \geq 1$ for $t < m-1$, and $d_t = 0$ for $t = m-1$.

    Now define $j_0 \coloneqq d_0, \ldots, j_{m-1} \coloneqq d_{m-1}$.
    We claim that the following is a run in $\Rr$:
    \begin{equation} \label{eq:run-in-Rr-from-Nn}
        s(y_0 = 0) \xrightarrow{\pi_0, d_0, \Vec{\varepsilon}_0, j_0 }_{\Rr}
        s(y_1) \xrightarrow{\pi_1, d_1, \Vec{\varepsilon}_1, j_1}_{\Rr}
        \cdots 
        \xrightarrow{\pi_{m - 1}, d_{m - 1}, \Vec{\varepsilon}_{m - 1}, j_{m-1}}_{\Rr} s(y_m = 1),
    \end{equation}
    and $y_t = \enc{\Vec{x}_t}$, for all $t \in [0, m - 1]$.

    Indeed, with matching sweeping and return depths,~\cref{eq:update-of-cycle-in-Rr} tells us that the effect of each simple cycle $\xrightarrow[]{\pi, d, \Vec{\varepsilon}, d}_{\Rr}$ is exactly the effect of $\xrightarrow[]{\pi, d, \Vec{\varepsilon}}_{\Nn}$ applied to $\enc{\cdot}$, whenever $d \geq 1$.
    For $d = 0$, the effect of $\xrightarrow[]{\pi, 0, \Vec{\varepsilon}, 0}_{\Rr}$ is $1$ greater than the effect of $\xrightarrow[]{\pi, 0, \Vec{\varepsilon}}_{\Nn}$ applied to $\enc{\cdot}$ (because $v_0 = 1$).
    Notice that $\enc{\cdot}$ is a linear map. By induction we deduce that, assuming the returns in~\cref{eq:run-in-Rr-from-Nn} are always enabled, $y_t = \enc{\Vec{x}_t}$ for $t < m$ and $y_m = \enc{\Vec{x}_m} + 1 = 1$.
    
    Finally, in order to show that each return in~\cref{eq:run-in-Rr-from-Nn} is enabled, we need to argue that $y_t = \enc{\Vec{x}_t}$ belongs to $[0, v_{d_{t-1}}]$ for all $t \in [1, m - 1]$. Abbreviate $d \coloneqq d_{t-1}$. Recall that $\Vec{x}_{t}$ is reached in $\Nn$ after a zero-testing return transition of depth $d$ which ensures that $\Vec{x}_t[\counter{a}_{d}] = 2^{n-d}$ and all counters after $\counter{a}_d$ are zero in $\Vec{x}_t$. Since $\Nn$ is $U$-safe by~\cref{lem:N-is-safe}, and since $M > 2U$, we deduce that 
    \begingroup
    \medmuskip=2mu
    \begin{align*}
        y_t = \enc{\Vec{x}_t} &= 2^{n-d}\cdot M^{4d - 3} + \sum_{i=1}^{d-1} M^{4i}\Vec{x}_t[\counter{f}_i] +M^{4i-1}\Vec{x}_t[\counter{e}_i] + M^{4i-2}\Vec{x}_t[\counter{b}_i] + M^{4i-3}\Vec{x}_t[\counter{a}_i] \\ 
        & \le 2^{n-d} \cdot M^{4d - 3} + \frac{1}{2}\cdot M^{4d - 3} < \frac{5}{2}\cdot 2^{n-d} \cdot M^{4d - 3} =  v_d.
    \end{align*}
    \endgroup
    This implies that the return transition just before $s(y_t)$ is indeed enabled.
\end{proof}

\subsection{Proof of \texorpdfstring{\cref{clm:winning-plays-in-Rr}}{Claim~\ref{clm:winning-plays-in-Rr}}}
\label{app:winning-plays-in-Rr}

\clmWinningPlaysInRr*

\begin{claimproof}
    Fix $t\in[0,m-1]$ and let $\Vec{v} \in \ZZ^{4n+1}$ be the effect of the simple cycle $(\pi_t,d_t,\Vec{\varepsilon}_t)$ in $\Nn$, including the return transition $\rettrans{d_t}$. 
    Recall that $\sum \pi$ denotes the sum of numbers chosen by both the universal and existential players in the play $\pi$.
    The play part $\pathtrans{\pi_t}$ adds $\sum\pi_t$ to $\counter{w}$ and $\brtrans_{d_t}$ subtracts $S$ from $\counter{w}$, so
    $\Vec{v}[\counter{w}]=\sum\pi_t-S$.

    During the play part $\pathtrans{\pi_t}$, all other counters ($\counter{a}_i$, $\counter{b}_i$, $\counter{e}_i$, and $\counter{f}_i$) are increased by at most one. 
    The sweeping part $\pathtrans{\Vec{\varepsilon}_t}$ and the return transition $\rettrans{d_t}$ together decrease each such counter by at most $2^{n}$. 
    Thus the absolute effect of the simple cycle on each of these counters is at most $2^n\le U$.
    Since $M=4U^2$ and $U\ge 2$, we obtain
    \begin{equation} \label{eq:small-v-without-w}
        \bigl|\enc{\Vec{v}}-M^{4n+1}\Vec{v}[\counter{w}]\bigr|
        \le U\sum_{k=1}^{4n}M^k
        < \frac{U}{M-1}M^{4n+1}
        < \frac12 M^{4n+1}.
    \end{equation}
    Moreover, from~\cref{eq:update-of-cycle-in-Rr} on~\cpageref{eq:update-of-cycle-in-Rr}, we know that 
    \begin{equation*}
        |\enc{\Vec{v}}| = |x_{t+1} - x_t + v_d - v_j| \le |x_{t+1} - x_t| + |v_d - v_j|.
    \end{equation*} 
    Since $v_n$ is the largest return value of $\Rr$ and all return values are non-negative we have $|v_d - v_j| \le v_n$.
    Also by the semantics of the return transitions of $\Rr$ we have $x_{t+1}, x_t \in [0, v_n]$ and thus $|x_{t+1} - x_t| \le v_n$ as well. 
    Thus
    \begin{equation} \label{eq:small-v}
        \bigl|\enc{\Vec{v}}\bigr|
        \le 2v_n=5M^{4n-3}<\frac12 M^{4n+1}.
    \end{equation}
    By combining the two above inequalities (Equations~\ref{eq:small-v-without-w} and~\ref{eq:small-v}), we deduce that $|\Vec{v}[\counter{w}]| = \bigl|\sum\pi_t-S\bigr|<1$, so $\sum\pi_t=S$.
\end{claimproof}

\subsection{Proof of \texorpdfstring{\cref{lem:ssg-packed-pairing}}{Lemma~\ref{lem:ssg-packed-pairing}}}
\label{app:ssg-packed-pairing}

\lemSSGPackedPairing*

\begin{proof}
    Recall that a $d$-segment $\rho[a,b]$ contains exactly one return of depth at most~$d$, namely the last return, which has depth $j_{b-1}$.
    We will show that $\rho[a,b]$ also contains exactly one sweep of depth at most~$d$.
    This sweep may however occur before the last simple cycle of~$\rho[a,b]$.

    For each $t\in[0,m-1]$, let $\Vec{v}_t \in \ZZ^{4n+1}$ be the effect of the simple cycle $(\pi_t,d_t,\Vec{\varepsilon}_t)$ in $\Nn$, including the return transition.
    We argue by induction on $d$, backward from $n$ down to~$0$.
    For every $d$-segment $\rho[a,b]$, we establish the following properties.
    \begin{enumerate}[(i)]
        \item There are $b-a=2^{n-d}$ simple cycles in $\rho[a,b]$.
        \item There is a unique $\ell\in[a,b-1]$ such that $d_\ell\leq d$.
        \item For every $i$ with $d<i\leq n$, the number of depth~$i$ sweeps in $\rho[a,b]$ is equal to the number of depth~$i$ returns $v_i$ occurring in $\rho[a,b]$ 
        Moreover, the effect $\sum_{t=a}^{b-1}\Vec{v}_t$ is zero on all four counters $\counter{a}_i$, $\counter{b}_i$, $\counter{e}_i$, and $\counter{f}_i$.
    \end{enumerate}
    
    For the base case $d=n$, each $n$-segment consists of a single simple cycle, so (i) and (ii)
    hold with $b=a+1$ and $\ell=a$, respectively.
    Here, property~(iii) holds vacuously.

    For the inductive step, fix $d\in[n]$ and suppose that (i)--(iii) hold for every $d$-segment.
    We first determine the choices of both players $\pi_t[u_d]$ and $\pi_t[e_d]$ in round~$d$ within each $d$-segment.
    We then show that every $(d-1)$-segment decomposes as stated in the lemma and satisfies (i)--(iii) for $d-1$.

    \proofsubparagraph{The choices in round~$d$.}
    Fix a $d$-segment $\rho[a,b]$ and let $\Vec{v}=\sum_{t=a}^{b-1}\Vec{v}_t$.
    For convenience, we introduce $\hat{v}_i \coloneqq v_i$ for $1 \le i \le n$ and $\hat{v}_0 \coloneqq 0$.
    We do this to adapt~\cref{eq:update-of-cycle-in-Rr} on~\cpageref{eq:update-of-cycle-in-Rr} into the one-line equation:
    \begin{equation*}
        x_{t + 1} - x_t = \enc{\Vec{v}_t} - \hat{v}_{d_t} + v_{j_t}.
    \end{equation*}
    Taking the telescoping sum of this equation over $a\leq t<b$, we have 
    \begin{equation*}
        x_b - x_a = \sum_{t = a}^{b-1} \enc{\Vec{v}_t} - \sum_{t = a}^{b-1} \hat{v}_{d_t} + \sum_{t = a}^{b-1} v_{j_t}.
    \end{equation*}
    By~(iii) from the induction hypothesis, we know that the number of sweeps of depth $i > d$ is equal to the number of returns of depth $i$. Hence the last two summations cancel, except for one sweeping of depth $d_\ell \le d$ given by~(ii) of the induction hypothesis, and one return of depth $j_{b-1} \le d$ which is the last return.
    We are therefore left with
    \begin{equation}\label{eq:ssg-segment-effect}
        x_b-x_a=\enc{\Vec{v}}-\hat{v}_{d_\ell}+v_{j_{b-1}}.
    \end{equation}
    Recall that a sweep of depth zero requires no pre-return update and that since the returns entering and exiting this $d$-segment have depth at most $d$, we know that $x_a,x_b\in[0,v_d]$.
    Using also the fact that $d_\ell \leq d$ and $j_{b-1} \leq d$, we obtain
    \begin{equation}\label{eq:ssg-separation}
        \abs{\enc{\Vec{v}}} \leq 2v_d
        =5\cdot 2^{n-d} \cdot M^{4d-3} \leq \frac{5}{16}M^{4d-2},
    \end{equation}
    where the last inequality follows from $2^{n-d}\leq U/2$ and $M=4U^2$ with $U\geq 2$.

    By~\cref{clm:winning-plays-in-Rr}, we have $\Vec{v}[\counter{w}]=0$.
    By~(iii), all counters for rounds above~$d$ also have zero effect.
    Now consider a round $i\leq d$. Each of the four counters $\counter{a}_i, \counter{b}_i, \counter{e}_i$, and $\counter{f}_i$ is incremented at most $2^{n-d}$ times during the play parts by~(i).
    On the other hand, by~(ii) only the unique sweep of depth $d_{\ell} \le d$ can decrease any of these counters, and the decrease is at most $2^{n-i}$. 
    Thus $\Vec{v}[\counter{a}_i], \Vec{v}[\counter{b}_i], \Vec{v}[\counter{e}_i], \Vec{v}[\counter{f}_i]  \leq 2^{n-i} \leq U$.

    Recall that the counter $\counter{b}_d$ has weight $M^{4d-2}$ in $\enc{\cdot}$, and counters $\counter{e}_d$ and $\counter{f}_d$ have greater weights. 
    If any of $\counter{b}_d,\counter{e}_d$, or $\counter{f}_d$ had non-zero effect, then the last such counter in the ordering of $\Nn$ would give
    $\abs{\enc{\Vec{v}}} > (1 - \frac{U}{M-1}) \cdot M^{4d-2} > \frac{2}{3}M^{4d-2}$ by the choice of $M$ and the fact that $U > 1$.
    This contradicts~\cref{eq:ssg-separation}. 
    Hence $\Vec{v}[\counter{b}_d]=\Vec{v}[\counter{e}_d]=\Vec{v}[\counter{f}_d]=0$.

    During the unique sweep of depth $d_{\ell} \le d$, exactly one of $\counter{e}_d$ and $\counter{f}_d$ is decreased by $2^{n-d}$.
    All $2^{n-d}$ play parts must therefore increment this same counter.
    In particular, for every $a\leq t<b$, we have $\pi_t[e_d]=E_d$ if
    $\Vec{\varepsilon}_\ell[d]=0$, and $\pi_t[e_d]=F_d$ otherwise.
    This concludes this choice of the existential player at round $d$.

    For the choice of the universal player, we distinguish between two cases.
    \begin{description}
        \item[The case $d_\ell=d$.]
        The sweep leaves $\counter{b}_d$ unchanged. As $\Vec{v}[\counter{b}_d]=0$,
        every play part increments~$\counter{a}_d$, i.e., $\pi_t[u_d]=A_d$ for all $a\leq t<b$.
        The return $\rettrans{d}$ adds back the $2^{n-d}$ that was subtracted from
        $\counter{a}_d$ during the sweep. Hence $\Vec{v}[\counter{a}_d]=2^{n-d}$.
        Here, we call $\rho[a,b]$ an \emph{$A_d$-segment}.
        \item[The case $d_\ell<d$.]
        The sweep subtracts $2^{n-d}$ from both $\counter{a}_d$ and $\counter{b}_d$.
        Since $\Vec{v}[\counter{b}_d]=0$, every play part increments $\counter{b}_d$,
        i.e., $\pi_t[u_d]=B_d$ for all $a\leq t<b$.
        Thus $\Vec{v}[\counter{a}_d]=-2^{n-d}$.
        Here, we call $\rho[a,b]$ a \emph{$B_d$-segment}.
    \end{description}

    \proofsubparagraph{Decomposing a $(d-1)$-segment.}
    Fix a $(d-1)$-segment $\rho[a,b]$. 
Again we denote $\Vec{v}=\sum_{t=a}^{b-1}\Vec{v}_t$. 
    As discussed earlier, we can decompose $\rho[a,b]$ into $q$~consecutive $d$-segments. 
    Let $q_A$ and $q_B$ be the numbers of $A_d$-segments and $B_d$-segments, respectively; $q = q_A + q_B$.
    We will argue that $q_A=q_B=1$ by summing~\cref{eq:ssg-segment-effect} over these $q$ segments.
    In this summation, all contributions of orders of magnitude higher than $M^{4d-3}$ (i.e., contributions corresponding to counters after $\counter{a}_d$) are zero by (iii) of the induction hypothesis. 
    The following formula collects the terms of order~$M^{4d - 3}$, which arise from the updates performed  on $\counter{a}_d$, the $q_A$~sweeps of depth~$d$, and the $(q-1)$~returns of depth~$d$.
    \begin{align*}
        D &:= \underbrace{(q_A-q_B)\cdot 2^{n-d}\cdot M^{4d-3}}_{=M^{4d-3}\Vec{v}[\counter{a}_d]}  
        - \underbrace{q_A\cdot \hat{v}_d}_{\substack{\text{sweeps of the}\\\text{$A_d$-segments}}} 
        + \underbrace{(q-1)v_d}_{\substack{\text{final returns of the}\\\text{ first $q-1$ segments}}} \\
        & = (q_A - q_B) \cdot \frac{2}{5} \cdot v_d - q_A \cdot v_d + (q_A + q_B - 1)v_d \\
        & = \frac{2q_A+3q_B-5}{5}\,v_d, 
    \end{align*}
    where we used $v_d=\frac52\cdot 2^{n-d} \cdot M^{4d-3}$ and $\hat{v}_d = v_d$ for $d \ge 1$.
    
    We claim that $\abs{2q_A+3q_B-5} < q/3$.
    If $d - 1 = 0$, then $\rho[a,b]=\rho[0,m]$ and $x_b - x_a = 1$.
    Notice that the only term of order lower than $M^{4d-3}$ that can contribute to the summation of~\cref{eq:ssg-segment-effect} is the last return value $v_0 = 1$.
    We must have $1 = x_b - x_a = D + v_0 = D + 1$.
    Then $D = 0$ and we deduce $2q_A+3q_B-5=0$ in this case.

    \raggedbottom
    Suppose now that $d\geq 2$. This also implies $n \ge 2$.
    We consider the value $(x_b - x_a) - D$.
    It consists of three parts: 
    (I) the contribution in $\enc{\Vec{v}}$ of order lower than $M^{4d-3}$, which is bounded by $qU \cdot \sum_{i = 1}^{4d-4}M^i$ in absolute value;
    (II) the $B_d$-segments' distinguished sweeps, which contribute at least $-q_B \cdot v_{d-1} \ge -q v_{d-1}$;
    (III) the final return value $v_{j_{b - 1}} \le v_{d-1}$.
    The sum of (II) and (III) is bounded by $q v_{d-1}$ in absolute value.
    Since $\abs{x_b-x_a}\leq v_{d-1}$, it follows that
    \begin{align*}
        \abs{\frac{2q_A+3q_B-5}{5}v_d}
        = \abs{D}
        & \le |x_b - x_a| + |D - (x_b - x_a)|\\
        & \leq v_{d-1}+\underbrace{qv_{d-1}}_{\text{(II)} + \text{(III)}}+\underbrace{qU \cdot \sum_{i=1}^{4d-4}M^i}_{\text{(I)}} &&\\
        & = (q + 1) \cdot \frac{2v_{d}}{M^4} + qU \cdot \frac{M(M^{4d-4} - 1)}{M - 1} && v_{d - 1} = v_d \cdot 2 \cdot M^{-4} \\
        & \leq (q + 1) \cdot \frac{2v_{d}}{M^4} + qU \cdot \frac{M^{4d-3}}{M - 1} && \\
        & \le (q + 1) \cdot \frac{2v_{d}}{M^4} + qU \cdot \frac{2v_d}{5(M - 1)} && M^{4d-3} \le v_d \cdot \frac{2}{5}\\
        &\le qv_d\left(\frac{4}{M^4}+\frac{2U}{5(M-1)}\right) &&q+1 \le 2q \\
        &= qv_d\left(\frac{4}{256U^{16}}+\frac{2U}{5(4U^2-1)}\right) && M = 4U^2 \\
        &< \frac{qv_d}{15} && U \geq 2^n \geq 4.
    \end{align*}
    Importantly, this implies that $\abs{2q_A+3q_B-5}<q/3$.

    Since $q_A + q_B = q$, we deduce that $2q \leq 2q_A+3q_B < 5+q/3$; this implies that $q < 3$.
    Now, given that $2q_A + 3q_B - 5$ is an integer and $\abs{2q_A + 3q_B - 5} < q/3 < 1$, it must be the case that $2q_A + 3q_b - 5 = 0$.

    Regardless of whether $d = 1$ or $d \geq 2$, we know that $2q_A + 3q_b - 5 = 0$.
    The only possible integer solution is $q_A = q_B = 1$. 
    Hence $\rho[a,b]$ consists of exactly one $A_d$-segment and one $B_d$-segment.
    
    It remains to verify (i)--(iii) for $\rho[a,b]$.
    There are $2\cdot 2^{n-d}=2^{n-(d-1)}$ simple cycles, and only the $B_d$-segment contains a sweep of depth at most $d-1$, which is unique.
    Moreover, the effects on $\counter{a}_d$ in the two segments cancel, and the effects on $\counter{b}_d,\counter{e}_d,\counter{f}_d$ are already zero in each segment.
    To see that the numbers of returns and sweeps of depth larger than $d-1$ match each other, notice that there is exactly one sweep and one return of depth~$d$ (the first $d$-segment provides the return, and the $A_d$-segment provides the sweep).
    For every $i>d$, property~(iii) holds in each of the two segments by the induction hypothesis. This completes the induction.
\end{proof}
\section{\texorpdfstring{Proofs for \cref{sec:bounded-vass-to-ssg}}{Proofs for Simulation of Bounded VASS}}
\label{app:bounded-vass-to-ssg}

\subsection{Proof of \texorpdfstring{\cref{lem:savitch-formula}}{Lemma~\ref{lem:savitch-formula}}}
\label{app:savitch-formula}

\lemSavitchFormula*

\begin{proof}
    We prove the statement by induction on $\ell\in\NN$.
    \proofsubparagraph{Base case.}
    If $c=c'$, then $\phi_0(c,c')$ is true and the empty run satisfies the length bound.
    Otherwise, by definition, $\phi_0(c,c')$ is true if and only if there exists $t\in T$ such that $c\xrightarrow{t}_{\mathcal V}c'$, that is, there exists a run from $c$ to $c'$ of length one.
    \proofsubparagraph{Inductive step.}
    Suppose $\ell\geq 1$ and the statement holds for $\ell-1$.
    By definition, $\phi_\ell(c,c')$ is true if and only if there exists a configuration $c_{{\rm mid}}\in\mathcal C$ such that $\phi_{\ell-1}(c,c_{{\rm mid}})$ and $\phi_{\ell-1}(c_{{\rm mid}},c')$ are both true.
    By the induction hypothesis, this is equivalent to the existence of two runs $\rho_1$ and $\rho_2$ such that
    \[
        c\xrightarrow{\rho_1}_{\mathcal V}c_{{\rm mid}}
        \xrightarrow{\rho_2}_{\mathcal V}c'
        \qquad\text{and}\qquad
        |\rho_1|,|\rho_2|\leq 2^{\ell-1}.
    \]
    Then $\rho\coloneqq\rho_1\rho_2$ is a run from $c$ to $c'$ of length at most $2^\ell$.
    
    Conversely, suppose there exists a run $\rho$ from $c$ to $c'$ of length at most $2^\ell$.
    We split $\rho$ into a prefix $\rho_1$ of length $\min\{|\rho|,2^{\ell-1}\}$ and the remaining suffix $\rho_2$.
    Let $c_{{\rm mid}}$ be the configuration reached after $\rho_1$.
    Then
    \[
        c\xrightarrow{\rho_1}_{\mathcal V}c_{{\rm mid}}
        \xrightarrow{\rho_2}_{\mathcal V}c',
        \qquad
        |\rho_1|,|\rho_2|\leq 2^{\ell-1}.
    \]
    By the induction hypothesis, both $\phi_{\ell-1}(c,c_{{\rm mid}})$ and $\phi_{\ell-1}(c_{{\rm mid}},c')$ are true, and hence so is $\phi_\ell(c,c')$.
    This completes the induction.
\end{proof}

\subsection{Proof of \texorpdfstring{\cref{lem:multi-counter-ssg}}{Lemma~\ref{lem:multi-counter-ssg}}}
\label{app:multi-counter-ssg}

\lemMultiCounterSSG*

\begin{proof}
    The size and norm bounds follow directly from the construction, which is already given in the main text.
    We prove the equivalence by induction on $\ell$.
    For convenience, we slightly generalize the initialization by allowing arbitrary configurations $c_{\rm src,0},c_{\rm mid,0},c_{\rm tgt,0}\in\mathcal C$ and letting the universal player choose $b_0\in\{0,1\}$.
    We show that the existential player has a winning strategy if and only if 
    \[\phi_\ell(c_{\rm src,0},c_{\rm mid,0})\land \phi_\ell(c_{\rm mid,0},c_{\rm tgt,0}).\]

    Observe that the counters in group $0$ are modified only by the choices from $U_1$ and $E_1$.
    By construction, these counters reach their targets if and only if
    \[
        (\widehat{c}_{\rm src,0},\widehat{c}_{\rm mid,0},
        \widehat{c}_{\rm tgt,0},\widehat{b}_0)
        =
        (c_{\rm src,0},c_{\rm mid,0},c_{\rm tgt,0},b_0).
    \]
    Hence, the existential player must guess the information recorded in group $0$ correctly.

    \proofsubparagraph{Base case.}
    Suppose $\ell=0$.
    By the definition of $E_1$, the correct guess is available if and only if $\phi_0(c_{\rm src,0},c_{\rm mid,0})$ holds when $b_0=0$, and $\phi_0(c_{\rm mid,0},c_{\rm tgt,0})$ holds when $b_0=1$.
    The statement follows immediately.

    \proofsubparagraph{Inductive step.}
    Now suppose that $\ell \ge 1$ and the statement holds for $\ell-1$.
    As established above, the existential player must correctly guess all the information recorded in group $0$.

    Suppose first that $b_0=0$.
    Then the values of $\mathsf{src}_1$ and $\mathsf{tgt}_1$ are uniquely determined as $\enc{c_{\rm src,0}}$ and $\enc{c_{\rm mid,0}}$, respectively.
    The only remaining choice in $E_1$ is therefore the midpoint configuration $c_{\rm mid,1}\in\mathcal C$.
    Once this choice is made, all counters in group $0$ have reached their targets and remain unchanged throughout the rest of the play.
    Then we incorporate the increments of the counters in group $1$ made in the choice from $E_1$ into each vector in $U_2$.
    Discarding group $0$ and shifting the group indices down by one, we obtain a game $(\mathcal X',\Phi',\Vec S')$ with $|\Phi'|=\ell$, which is precisely the one constructed for $\ell-1$ with initial configurations $c_{\rm src,0},c_{\rm mid,1},c_{\rm mid,0}$.
    By the induction hypothesis, the existential player has a winning strategy in this game if and only if
    \[
        \phi_{\ell-1}(c_{\rm src,0},c_{\rm mid,1})
        \land
        \phi_{\ell-1}(c_{\rm mid,1},c_{\rm mid,0}).
    \]
    It suffices to establish the following equivalences.
    \begin{align*}
        &\text{The existential player can win the original game when $b_0=0$}\\
        \iff{}&
        \exists c_{\rm mid,1}\in\mathcal C\colon
        \text{the existential player has a winning strategy in }(\mathcal X',\Phi',\Vec S')\\
        \iff{}&
        \exists c_{\rm mid,1}\in\mathcal C\colon
        \phi_{\ell-1}(c_{\rm src,0},c_{\rm mid,1})
        \land
        \phi_{\ell-1}(c_{\rm mid,1},c_{\rm mid,0})\\
        \iff{}&
        \phi_\ell(c_{\rm src,0},c_{\rm mid,0}).
    \end{align*}
    So far, the second equivalence already follows from the induction hypothesis, and the third follows from the definition of $\phi_\ell$.
    For the first equivalence, we construct a bijection between the corresponding strategies in the two games.

    Fix a choice of $c_{\rm mid,1}\in\mathcal C$.
    Together with the requirement that all guesses concerning group $0$ be correct, this uniquely determines the first existential choice $\Vec{e}_1\in E_1$.
    Since each universal choice is uniquely determined by a bit, we identify it with the corresponding bit.
    We also identify the remaining existential choices in the two games up to the removal of group $0$ and the shift of group indices.
    Consider the original game restricted to $b_0=0$.
    There is a bijection between strategies $\sigma=(\sigma_1,\ldots,\sigma_{\ell+1})$ satisfying $\sigma_1(0)=\Vec{e}_1$ in this game and strategies $\sigma'=(\sigma'_1,\ldots,\sigma'_\ell)$ in $(\mathcal X',\Phi',\Vec S')$, given by 
    \[
        \sigma'_i(b_1,\ldots,b_i)=\sigma_{i+1}(0,b_1,\ldots,b_i),
    \]
    for every $i\in[\ell]$.
    For every sequence of universal choices $b_1,\ldots,b_\ell$, the corresponding plays induced by $\sigma$ and $\sigma'$ yield the same final values on the remaining counters, since the increments made by $\Vec{e}_1$ on group $1$ have been incorporated into the first universal choice of the latter game.
    Moreover, all counters in group $0$ have already reached their targets.
    Hence, $\sigma$ is winning if and only if $\sigma'$ is winning.
    This establishes the first equivalence.
        
    Similarly, if $b_0=1$, the existential player can win if and only if $\phi_\ell(c_{\rm mid,0},c_{\rm tgt,0})$ holds.
    Since the universal player may choose either value of $b_0$, the existential player has a winning strategy if and only if both formulas hold.
    This completes the induction.
    
    We now return to the original construction, where $c_{\rm src,0}=c$, $c_{\rm mid,0}=c_{\rm tgt,0}=c'$, and $b_0=0$.
    Observe that if the universal player were allowed to choose $b_0=1$, the existential player could always win in this case by choosing $c'$ as every subsequent midpoint and making all guesses correctly.
    Hence, allowing the universal player to additionally choose $b_0=1$ does not affect the existence of a winning strategy.
    Since $\phi_\ell(c,c')\land\phi_\ell(c',c')$ is equivalent to $\phi_\ell(c,c')$, the statement follows from the generalized result.
\end{proof}

\subsection{Proof of \texorpdfstring{\cref{lem:binary-choices}}{Lemma~\ref{lem:binary-choices}}}
\label{app:binary-choices}

\BinaryChoices*

\begin{proof}
    If $k=0$, then $m=0$ and the statement follows immediately.
    Suppose now $k\geq 1$.
    For each $i\in[m]$, let
    \[
        a_i\coloneqq
        \begin{cases}
            2^{i-1} & \text{if } i<m,\\
            k-2^{m-1}+1 & \text{if } i=m,
        \end{cases}
        \qquad
        A_i\coloneqq\{a_i\Vec{u},a_i\Vec{v}\}.
    \]
    Clearly, $\sum_{i=1}^m a_i=k$, so every subset sum of $a_1,\ldots,a_m$ belongs to $[0,k]$.
    Conversely, fix any $x\in[0,k]$.
    Since $1\leq a_m\leq 2^{m-1}$ and $k-a_m=2^{m-1}-1$, at least one of $x$ and $x-a_m$ belongs to $[0,2^{m-1}-1]$.
    By its binary representation, every integer in this interval can be uniquely expressed as a subset sum of $a_1,\ldots,a_{m-1}$.
    It follows that
    \[
        \left\{\sum_{i\in I}a_i:I\subseteq[m]\right\}=[0,k].
    \]
    Consequently,
    \[
        \begin{aligned}
            A_1+\cdots+A_m
            &=\left\{\sum_{i\in[m]\setminus I}a_i\Vec{u}+\sum_{i\in I}a_i\Vec{v}:I\subseteq[m]\right\}\\
            &=\left\{\left(k-\sum_{i\in I}a_i\right)\Vec{u}+\left(\sum_{i\in I}a_i\right)\Vec{v}:I\subseteq[m]\right\}\\
            &=\Split_k(\Vec u, \Vec v).
        \end{aligned}
    \]
    The norm bound follows immediately from the definition of $A_i$.
\end{proof}

\subsection{Proof of \texorpdfstring{\cref{lem:existential-choices}}{Lemma~\ref{lem:existential-choices}}}
\label{app:existential-choices}

\ExistentialChoices*

\begin{proof}
    Recall that $k=|\mathcal C|-1$ and $m=\lceil\log_2|\mathcal C|\rceil$.
    The case $i\in[\ell]$ follows directly from~\eqref{eq:recursive-choice-decomposition}, where $E_i$ is expressed as a union of two Minkowski sums, each consisting of $4m+1$ sets of cardinality at most two and norm at most $|\mathcal C|$.
    
    It remains to consider $i=\ell+1$.
    We partition $E_{\ell+1}$ into $E_{\ell+1}^0$ and $E_{\ell+1}^1$ according to the guessed value of $\widehat{b}_\ell$.
    We focus on $E_{\ell+1}^0$, as $E_{\ell+1}^1$ admits an analogous decomposition.
    By the definition of $\phi_0$, we have
    \[
        E_{\ell+1}^0=E_{\ell+1}^{0,=}\cup\bigcup_{t\in T}E_{\ell+1}^{0,t},
    \]
    where $E_{\ell+1}^{0,=}$ corresponds to guesses satisfying $\widehat{c}_{\rm src,\ell}=\widehat{c}_{\rm mid,\ell}$ and $E_{\ell+1}^{0,t}$ to those satisfying $\widehat{c}_{\rm src,\ell}\xrightarrow{t}_{\mathcal V}\widehat{c}_{\rm mid,\ell}$.
    We consider the two cases separately.

    \proofsubparagraph{The equality case.}
    For $E_{\ell+1}^{0,=}$, the counters $\mathsf{src}_\ell$ and $\mathsf{mid}_\ell$ receive the same increment, whereas the increment of $\mathsf{tgt}_\ell$ can be chosen independently.
    Hence,
    \[
        \begin{aligned}
            E_{\ell+1}^{0,=}
            ={}\Vec{a}_{\ell+1}^0+\Split_k(\Vec{0},\Vec{1}_{\mathsf{src}_\ell}+\Vec{1}_{\mathsf{mid}_\ell})+\Split_k(\Vec{0},\Vec{1}_{\mathsf{tgt}_\ell}),
        \end{aligned}
    \]
    where $\Vec{a}_{\ell+1}^0$ is defined as before.

    \proofsubparagraph{The transition case.}
    We now fix a transition $t=(p,\Vec{z},q)\in T$.
    The guessed configurations $\widehat{c}_{\rm src,\ell}$ and $\widehat{c}_{\rm mid,\ell}$ must be of the form $p(\Vec{x})$ and $q(\Vec{x}+\Vec{z})$, respectively, where
    \[
        \max\{0,-\Vec{z}(j)\}\leq\Vec{x}[j]\leq\min\{B,B-\Vec{z}(j)\}
        \qquad\text{for every }j\in[d].
    \]
    If any of these intervals is empty, then $E_{\ell+1}^{0,t}=\emptyset$ and we omit this term.
    
    Otherwise, let $\Vec{h}$ be the componentwise largest admissible source vector and let $k_j$ be the width of the admissible interval for the $j$-th coordinate, i.e.,
    \[
        \Vec{h}(j)\coloneqq\min\{B,B-\Vec{z}(j)\},
        \qquad
        k_j\coloneqq B-|\Vec{z}(j)|.
    \]
    Recall that the existential player increments $\mathsf{src}_\ell$ and $\mathsf{mid}_\ell$ by $|\mathcal C|-\enc{p(\Vec{x})}$ and $|\mathcal C|-\enc{q(\Vec{x}+\Vec{z})}$, respectively.
    Decreasing $\Vec{x}[j]$ by one increases both increments by $(B+1)^{j-1}$.
    We therefore express the admissible source vectors as $\Vec{x}=\Vec{h}-\Vec{r}$, where the coordinates $\Vec{r}(j)$ range independently over $[0,k_j]$.
    By the definition of $\textsc{enc}$, we have
    \[
        \enc{p(\Vec{h})}-\enc{p(\Vec{x})}
        =\enc{q(\Vec{h}+\Vec{z})}-\enc{q(\Vec{x}+\Vec{z})}
        =\sum_{j=1}^d\Vec{r}(j)(B+1)^{j-1}.
    \]

    Hence, we define the base vector
    \[
        \begin{aligned}
            \Vec{a}_{\ell+1}^{0,t}\coloneqq{}&
            (|\mathcal C|-\enc{p(\Vec{h})})\Vec{1}_{\mathsf{src}_\ell}
            +(|\mathcal C|-\enc{q(\Vec{h}+\Vec{z})})\Vec{1}_{\mathsf{mid}_\ell}+\Vec{1}_{\mathsf{tgt}_\ell}+\Vec{1}_{\mathsf{verif}_\ell},
        \end{aligned}
    \]
    and obtain
    \[
        \begin{aligned}
            E_{\ell+1}^{0,t}
            ={}&\Vec{a}_{\ell+1}^{0,t}+\Split_k(\Vec{0},\Vec{1}_{\mathsf{tgt}_\ell})+\sum_{j=1}^d\Split_{k_j}(\Vec{0},(B+1)^{j-1}(\Vec{1}_{\mathsf{src}_\ell}+\Vec{1}_{\mathsf{mid}_\ell})).
        \end{aligned}
    \]
    Applying~\cref{lem:binary-choices} to each occurrence of $\Split$, we obtain a Minkowski sum of $2m+1$ sets in the equality case and
    \[
        \begin{aligned}
            1+m+\sum_{j=1}^d\lceil\log_2(k_j+1)\rceil
            &\leq 1+m+d\lceil\log_2(B+1)\rceil\\
            &\leq 1+m+2d\log_2(B+1)\\
            &\leq 1+m+2\log_2|\mathcal C|\\
            &\leq 3m+1
        \end{aligned}
    \]
    sets in the transition case.
    Each set has cardinality at most two and norm at most $|\mathcal C|$.
    Padding each Minkowski sum with copies of $\{\Vec{0}\}$, we obtain exactly $4m+1$ summands.
    Since there are at most $|T|+1$ such sums for each guessed value of $\widehat{b}_\ell$, the statement follows.
\end{proof}

\subsection{Proof of \texorpdfstring{\cref{cor:two-choice-multi-counter-ssg}}{Corollary~\ref{cor:two-choice-multi-counter-ssg}}}
\label{app:two-choice-multi-counter-ssg}

\TwoChoiceMultiCounterSSG*

\begin{proof}
    Let $(\mathcal X,\Phi,\Vec S)$ be the multi-counter subset-sum game constructed in~\cref{lem:multi-counter-ssg} and let $m=\lceil\log_2|\mathcal C|\rceil$.
    By~\cref{lem:existential-choices}, for each $i\in[\ell+1]$, we have
    \[
        E_i=\bigcup_{h=1}^{s_i}\left(\sum_{j=0}^{4m}A_{i,j}^h\right),
    \]
    where each $A_{i,j}^h$ has cardinality at most two and norm at most $|\mathcal C|$.

    \proofsubparagraph{Construction.}
    For each $i\in[\ell+1]$, we introduce a set of fresh counters
    \[
        \mathcal Y_i\coloneqq
        \{\mathsf{sel}_i\}\cup
        \{\mathsf{aux}_{i,j}^h:h\in[s_i],j\in[0,4m]\}.
    \]
    Let $\mathcal X'=\mathcal X\cup\bigcup_{i=1}^{\ell+1}\mathcal Y_i$.
    The new target $\Vec S'$ agrees with $\Vec S$ on $\mathcal X$ and is equal to $1$ on every fresh counter.
    We implicitly extend each vector in $\NN^{\mathcal{X}}$ to $\NN^{\mathcal{X}'}$ by setting the coordinates in $\mathcal{X}' \setminus \mathcal{X}$ to $0$.

    We replace each round $\forall U_i\exists E_i$ by a block of rounds.
    The universal player chooses a vector from $U_i$ in the first round of the block and has only the choice $\Vec{0}$ in all subsequent rounds of the block.
    The existential player makes the following choices in succession.

    \begin{itemize}
        \item For each $h\in[s_i]$, choose a vector from $\left\{\Vec{1}_{\mathsf{sel}_i},\sum_{j=0}^{4m}\Vec{1}_{\mathsf{aux}_{i,j}^h}\right\}$.
        The first choice selects the $h$-th Minkowski sum, while the second skips it.

        \item For each $h\in[s_i]$, $j\in[0,4m]$, and $\Vec v\in A_{i,j}^h$, choose a vector from $\{\Vec{0},\Vec v+\Vec{1}_{\mathsf{aux}_{i,j}^h}\}$.
    \end{itemize}

    \proofsubparagraph{Representation size of the game.}
    Write $\Phi'=\forall U'_1\exists E'_1\cdots\forall U'_n\exists E'_n$ and let $I_i\subseteq[n]$ be the set of indices of the rounds in the $i$-th block.
    Clearly, $|U'_j|,|E'_j|\leq 2$ for every $j\in[n]$.
    By construction, for each $i\in[\ell+1]$, we have
    \[
        |\mathcal Y_i|=1+s_i(4m+1),
        \qquad
        |I_i|=s_i+\sum_{h=1}^{s_i}\sum_{j=0}^{4m}|A_{i,j}^h|
        \leq s_i(8m+3).
    \]
    Recall from~\cref{lem:existential-choices} that $\sum_{i=1}^{\ell+1}s_i\leq 2(\ell+|T|+1)$.
    It follows that
    \[
        \begin{aligned}
            |\mathcal X'|
            &=4(\ell+1)+\sum_{i=1}^{\ell+1}|\mathcal Y_i|
            \leq 5(\ell+1)+2(4m+1)(\ell+|T|+1),\\
            |\Phi'|
            &=\sum_{i=1}^{\ell+1}|I_i|
            \leq 2(8m+3)(\ell+|T|+1).
        \end{aligned}
    \]
    Moreover, since all increments and targets on the fresh counters are at most one, we have $\max\{\norm{\Phi'},\norm{\Vec S'}\}\leq|\mathcal C|$.

    \proofsubparagraph{Correctness.}
    For a vector $\Vec{v}\in\NN^{\mathcal X'}$ and $\mathcal Z\subseteq\mathcal X'$, we write $\Vec{v}|_{\mathcal Z}$ for its restriction to $\mathcal Z$.
    We have the following claim.
    
    \begin{claim}\label{clm:existential-block}
        For every $i\in[\ell+1]$,
        \[
            E_i=
            \left\{
                \Vec{v}|_{\mathcal X}:
                \Vec{v}\in\sum_{j\in I_i}E'_j,\;
                \Vec{v}|_{\mathcal Y_i}=\Vec{1}
            \right\}.
        \]
    \end{claim}

    \begin{claimproof}
        Fix $i\in[\ell+1]$.
        The constraint $\Vec{v}(\mathsf{sel}_i)=1$ requires that exactly one Minkowski sum be selected.
        Suppose that the $h$-th sum is selected.
        For every $h'\neq h$, skipping the $h'$-th sum contributes one to each counter $\mathsf{aux}_{i,j}^{h'}$.
        Thus, no vector from any $A_{i,j}^{h'}$ can be taken.
        For the selected sum, each constraint $\Vec{v}(\mathsf{aux}_{i,j}^h)=1$ requires that exactly one vector from $A_{i,j}^h$ be taken.
        Since these choices are independent, the possible restrictions $\Vec{v}|_{\mathcal X}$ for a fixed $h$ form precisely the set $\sum_{j=0}^{4m}A_{i,j}^h$.
        Taking the union over all $h\in[s_i]$ gives the desired equality.
    \end{claimproof}

    Let $\sigma$ be a winning strategy in the original game.
    For each $i\in[\ell+1]$, given the universal choices $\Vec{u}_1,\ldots,\Vec{u}_i$, let $\Vec{e}_i=\sigma_i(\Vec{u}_1,\ldots,\Vec{u}_i)$.
    By~\cref{clm:existential-block}, there exist vectors $\Vec{e}'_j\in E'_j$ for $j\in I_i$ such that
    \[
        \left(\sum_{j\in I_i}\Vec{e}'_j\right)\Big|_{\mathcal X}=\Vec{e}_i
        \qquad\text{and}\qquad
        \left(\sum_{j\in I_i}\Vec{e}'_j\right)\Big|_{\mathcal Y_i}=\Vec{1}.
    \]
    Since the universal player has only trivial choices after the first round of each block, the existential player can make these choices in succession.
    This defines a winning strategy in the constructed game.

    Conversely, let $\sigma'$ be a winning strategy in the constructed game.
    Each sequence of universal choices $\Vec{u}_1,\ldots,\Vec{u}_i$ uniquely determines the universal choices throughout the first $i$ blocks of $\Phi'$.
    Let $\Vec{e}'_j$ be the corresponding response prescribed by $\sigma'$ in round $j$.
    We define
    \[
        \sigma_i(\Vec{u}_1,\ldots,\Vec{u}_i)
        \coloneqq
        \left(\sum_{j\in I_i}\Vec{e}'_j\right)\Big|_{\mathcal X}.
    \]
    Since the counters in $\mathcal Y_i$ are modified only within the $i$-th block, their targets must be reached by the end of this block.
    Hence, $\sigma_i(\Vec{u}_1,\ldots,\Vec{u}_i)\in E_i$ by~\cref{clm:existential-block}.
    The resulting strategy is winning, as corresponding plays yield the same final values on $\mathcal X$.
    
    Finally, the existential player has a winning strategy in $(\mathcal X',\Phi',\Vec S')$ if and only if she has a winning strategy in $(\mathcal X,\Phi,\Vec S)$, which, by~\cref{lem:multi-counter-ssg}, is equivalent to $\phi_\ell(c,c')$.
\end{proof}

\subsection{Proof of \texorpdfstring{\cref{lem:bvass-to-ssg}}{Lemma~\ref{lem:bvass-to-ssg}}}
\label{app:bvass-to-ssg}

\BVASSToSSG*

\begin{proof}
    Let $\mathcal V=(Q,T,B)$ be a bounded $d$-VASS and let $p(\Vec x),q(\Vec y)\in\mathcal C$ be the given configurations.
    Set $\ell\coloneqq\lceil\log_2|\mathcal C|\rceil$.
    Since every reachable pair of configurations is witnessed by a run of length strictly less than $|\mathcal C|$, by~\cref{lem:savitch-formula}, we have $p(\Vec x)\xrightarrow{*}_{\mathcal V}q(\Vec y)$ if and only if $\phi_\ell(p(\Vec x),q(\Vec y))$.
    By~\cref{cor:two-choice-multi-counter-ssg}, we obtain an equivalent multi-counter subset-sum game $(\mathcal X',\Phi',\Vec S')$, where $n := |\Phi'|$,
    \[
        \Phi'=(U'_1,E'_1,\ldots,U'_n,E'_n)
    \]
    and each player has at most two choices per round.
    The existential player has a winning strategy if and only if $\phi_\ell(p(\Vec x),q(\Vec y))$ holds.

    \proofsubparagraph{Construction.}
    Enumerate the counters in $\mathcal X'$ as $x_0,\ldots,x_{|\mathcal X'|-1}$ and let $D$ be the smallest power of two strictly greater than $2n\cdot|\mathcal C|$.
    Recall that for every $\Vec v\in\NN^{\mathcal X'}$, we define
    \[
        \textsc{pack}(\Vec v)\coloneqq\sum_{j=0}^{|\mathcal X'|-1}\Vec v(x_j)\,D^j.
    \]
    Replacing each choice vector $\Vec v$ by $\textsc{pack}(\Vec v)$ and setting the target to $\textsc{pack}(\Vec S')$ yields an ordinary subset-sum game.
    More formally, we construct a subset-sum game $(\Psi,S)$ by setting
    \[
        \Psi\coloneqq(U''_1,E''_1,\ldots,U''_n,E''_n),
        \qquad
        S\coloneqq\textsc{pack}(\Vec S'),
    \]
    where, for every $i\in[n]$,
    \[
        U''_i\coloneqq\{\textsc{pack}(\Vec u):\Vec u\in U'_i\},
        \qquad
        E''_i\coloneqq\{\textsc{pack}(\Vec e):\Vec e\in E'_i\}.
    \]
    Whenever either set is a singleton, we duplicate its unique element to provide exactly two options.
    We have the following claim.

    \begin{claim}
        The existential player has a winning strategy in $(\Psi,S)$ if and only if the existential player has a winning strategy in $(\mathcal X',\Phi',\Vec S')$.
    \end{claim}

    \begin{claimproof}
        Since $\norm{\Phi'}\leq|\mathcal C|<D$, the mapping $\textsc{pack}$ is injective on all choice vectors.
        It therefore induces a bijection between the strategies in the two games.

        Consider any play $(\Vec u_1,\Vec e_1,\ldots,\Vec u_n,\Vec e_n)$ in $(\mathcal X',\Phi',\Vec S')$.
        Since $\norm{\Phi'},\norm{\Vec S'}\leq|\mathcal C|$, we have $\norm{\sum_{i=1}^n(\Vec u_i+\Vec e_i)}
            \leq 2n|\mathcal C|<D$ and $\norm{\Vec S'}<D$.
        Consequently, it is straightforward that
        \[
            \begin{aligned}
                \sum_{i=1}^n\bigl(\textsc{pack}(\Vec u_i)+\textsc{pack}(\Vec e_i)\bigr)=S
                &\quad\Longleftrightarrow\quad
                \textsc{pack}\left(\sum_{i=1}^n(\Vec u_i+\Vec e_i)\right)=\textsc{pack}(\Vec S')\\
                &\quad\Longleftrightarrow\quad
                \sum_{i=1}^n(\Vec u_i+\Vec e_i)=\Vec S'.
            \end{aligned}
        \]
        Thus, corresponding plays have the same winner, and a strategy is winning if and only if its counterpart is winning.
    \end{claimproof}

    It follows that $q(\Vec y)$ is reachable from $p(\Vec x)$ if and only if the existential player has a winning strategy in $(\Psi,S)$.
    This establishes the correctness of the reduction.
    
    \proofsubparagraph{Log-space computability.}
    The game $(\Psi,S)$ has $|\Phi'|$ rounds, and all numbers appearing in it are strictly smaller than $D^{|\mathcal X'|}$.
    Hence, each number can be represented using at most
    \[
        |\mathcal X'|\log_2 D
        =O\bigl(|\mathcal X'|(\log|\Phi'|+\log|\mathcal C|+1)\bigr)
    \]
    bits.
    Since both $|\Phi'|$ and $|\mathcal X'|$ are polynomially bounded by~\cref{cor:two-choice-multi-counter-ssg} and $\log|\mathcal C|=\log|Q|+d\log(B+1)$, the resulting instance has polynomial size.

    Since $D$ is a power of two, we can output $\textsc{pack}(\Vec v)$ one coordinate at a time, by concatenating the binary representations of $\Vec v(x_{|\mathcal X'|-1}),\ldots,\Vec v(x_0)$, each padded with leading zeros to length $\log_2 D$.
    This length is precisely the binary length of $2|\Phi'|\cdot|\mathcal C|$.
    All indices used in the construction are polynomially bounded and hence require only logarithmic space.

    To compute configuration encodings, we use the log-space algorithm for integer powering with a binary-encoded base and a unary-encoded exponent~\cite{HESSE2002695}.
    Since $d$ is polynomially bounded in the input size, we can compute any bit of $(B+1)^j$ on demand for every $j\in[0,d]$.
    Together with multiplication and iterated addition, this allows us to compute configuration encodings and $|\mathcal C|=|Q|(B+1)^d$ in logarithmic space.
    The decomposition in~\cref{lem:existential-choices} additionally requires only subtraction, comparison, and multiplication by powers of two.
    By closure of logarithmic-space computable functions under composition, the entire reduction can be implemented in logarithmic space.
\end{proof}
\section{\texorpdfstring{Proofs for \cref{sec:unary2vas-NL-complete}}{Proofs for NL-Completeness of Unary 2-VAS}}
\label{app:unary2vas-NL-complete}

\subsection{Proof of \texorpdfstring{\cref{clm:unary-2vas-run-length}}{Claim~\ref{clm:unary-2vas-run-length}}}
\label{app:unary-2vas-run-length}

Recall that $m$ is the length of the run from $\enc{s}$ to $\enc{f}$ fixed in~\cref{sec:unary2vas-NL-complete}.

\claimUnaryRunLength*

\begin{claimproof}
    Since 2-VAS configurations are vectors in $\NN^2$, the sum of the counters at a particular configuration $\Vec{x}$ is simply $\onenorm{\Vec{x}}$.
    If $\Vec{x} \xrightarrow{t}_\Vv \Vec{y}$ for a transition $t \in \Vv$ induced by the edge $(u, v) \in E$, then the sum of the counters increases by
    \begin{equation*}
        \delta = \onenorm{\Vec{y}} - \onenorm{\Vec{x}} = M^3 + (2\ell(u)+1)M^2 + v(M + \ell(v)) - u(M + \ell(u)).
    \end{equation*}
    Given that, for every $v \in V$, $v(M+ \ell(v)) \in (0, n(M+L)]$ and $n(M+L) < M^2$, we deduce that $\delta \in [M^3, M^3 + 2LM^2)$.
    Now consider the effect of the overall run:
    \begin{equation*}
        \onenorm{\enc{f}} - \onenorm{\enc{s}} = L M^3 + L^2 M^2 + f(M + L) - s(M+0) \in [LM^3, (L+1)M^3).
    \end{equation*}
    Since each transition adds at least $M^3$ to the counters, we deduce that $m \leq L$ (otherwise the sum of the counters would grow too large).
    Now, since each transition adds less than $M^3 + 2LM^2$, we require $m \geq L$.
    To see why this is the case, assume that $m < L$. Then the sum of the two counters would not exceed
    \begin{align*}
        s(M + 0) + (L-1) \cdot (M^3 + 2LM^2)
        &\leq nM + (L-1)M^3 + 2L(L-1)M^2
        \\
        &< (L-1)M^3 + 4n(L+1)^2M^2
        \\
        &= (L-1)M^3 + M^3 = LM^3
        \\
        &<\onenorm{\enc{f}}. \qedhere
    \end{align*}
\end{claimproof}

\subsection{Proof of \texorpdfstring{\cref{clm:unary-2vas-transition-layers}}{Claim~\ref{clm:unary-2vas-transition-layers}}}
\label{app:unary-2vas-transition-layers}

Recall that $m=L$ by~\cref{clm:unary-2vas-run-length} and that $(u_i,v_i)$ induces the $i$-th transition $t_i$ of the run fixed in~\cref{sec:unary2vas-NL-complete}.

\claimUnaryTransitionLayers*

\begin{claimproof}
    Recall from the proof of~\cref{clm:unary-2vas-run-length} that if $\Vec{x} \xrightarrow{t}_\Vv \Vec{y}$, then $\onenorm{\Vec{y}} - \onenorm{\Vec{x}} \in [M^3, M^3 + 2LM^2)$.
    This implies that, for every $i \in [0,L]$, $\onenorm{\Vec{x}_i} \in [iM^3, (i+1)M^3)$.
    Indeed, since $\onenorm{\enc{s}}=sM$ and $i \leq L$, we have $2iLM^2+sM \leq 2L^2M^2+nM < M^3$.

    Accordingly, we deduce that $\ell(u_i) \leq i-1$.
    Indeed, $\Vec{x}_{i-1} \xrightarrow{t_i}_\Vv \Vec{x}_i$, $\onenorm{\Vec{x}_{i-1}} < iM^3$, $t_i$ is induced by $(u_i,v_i) \in E$, and all transitions induced by edges $(u,v)\in E$ with $\ell(u)\geq i$ subtract at least $iM^3$ from one of the counters.

    We will now compute the combined effect that the run from $\enc{s}$ to $\enc{f}$ has on the two counters in two different ways.
    The first is simply to inspect the difference at the start and the end of the run, and the second is to sum over the effects of all transitions $t_i$.
    \begin{equation} \label{eq:f-s-1}
        \onenorm{\enc{f}} - \onenorm{\enc{s}} = LM^3 + L^2M^2 + f(M+L) - s(M+0),
    \end{equation}
    \begin{align} \label{eq:f-s-2}
    \begin{split}
        \onenorm{\enc{f}} - & \onenorm{\enc{s}} = \sum_{i=1}^L \left(\onenorm{\Vec{x}_i}-\onenorm{\Vec{x}_{i-1}}\right) \\
        & = \sum_{i=1}^L \left( M^3 + (2\ell(u_i)+1)M^2 + v_i(M+\ell(v_i)) - u_i(M+\ell(u_i)) \right) \\
        & = LM^3 + M^2\sum_{i=1}^L (2\ell(u_i)+1) + \sum_{i=1}^L \left(v_i(M+\ell(v_i)) - u_i(M+\ell(u_i))\right).
    \end{split}
    \end{align}

    Now we will use the fact that $\abs{v(M+\ell(v)) - u(M+\ell(u))} \leq n(M+L)$, for every pair of vertices $u, v \in V$.
    Take the difference between Equations~\ref{eq:f-s-1} and~\ref{eq:f-s-2}: there are $L+1$ differences of the form $v(M+\ell(v)) - u(M+\ell(u))$, so we deduce that
    \begin{equation} \label{eq:f-s-diff}
        \abs{M^2 \sum_{i=1}^L (2\ell(u_i)+1) - M^2L^2 } \leq (L+1)n(M+L) < M^2.
    \end{equation}
    Since the left-hand side of~\cref{eq:f-s-diff} is a multiple of $M^2$, we deduce it is zero, so
    \begin{equation}
        \sum_{i=1}^L (2\ell(u_i)+1) = L^2.
    \end{equation}
    Recall that, for every $i \in [m]$, we already know that $\ell(u_i) \leq i-1$.
    This implies that
    \begin{equation}
        \sum_{i=1}^L (2\ell(u_i)+1) \leq \sum_{i=1}^L (2i-1) = 2\sum_{i=1}^Li - L = 2\frac{L(L+1)}{2} - L = L^2.
    \end{equation}
    Thus, it cannot be the case that $\ell(u_i) \leq i-2$ for any $i \in [m]$: the sum of $2\ell(u_i)+1$ would end up strictly less than $L^2$.
    We therefore conclude that, for every $i \in [m]$, $\ell(u_i) = i-1$.
\end{claimproof}

\subsection{Proof of \texorpdfstring{\cref{clm:unary-2vas-path}}{Claim~\ref{clm:unary-2vas-path}}}
\label{app:unary-2vas-path}

Recall that $(u_i,v_i)$ induces the $i$-th transition $t_i$ of the run fixed in~\cref{sec:unary2vas-NL-complete} and that $\ell(u_i)=i-1$ by~\cref{clm:unary-2vas-transition-layers}.

\claimUnaryPath*

\begin{claimproof}
    The claim is immediate for $L \leq 1$, so assume that $L \geq 2$.
    First, we will prove that $u_1 = s$ and $v_L = f$.
    Recall that $s$ and $f$ are the only nodes in the zeroth and $L$-th layers of $G$, respectively.
    Given~\cref{clm:unary-2vas-transition-layers}, we know that $\ell(u_1) = 0$ and hence $u_1 = s$.
    We also know that $\ell(u_L) = L-1$, and so the edge $(u_L, v_L) \in E$ that induces $t_L$ must satisfy $\ell(v_L) = L$, hence $v_L = f$.

    In order to conclude that $((u_i, v_i))_{i=1}^L$ is a path from $s$ to $f$, we need to prove that $u_i = v_{i-1}$, for every $i \in [2, L]$.
    By definition, each transition $t \in \Vv$ subtracts from one counter and adds to the other counter.
    For example, $t_1 = \enc{v_1} - \enc{s} \in \Vv$ is the transition $(-\val{s}, \val{v_1})$.
    For $i \in [1, L]$, let $r_i \in \NN$ be the value remaining on the counter that $t_i$ subtracts from after $t_i$ has been taken.
    We define $r_0 = 0$.
    Given that transitions alternate between subtracting from (and adding to) the first and second counters, we deduce the following relationship between $r_i$ and $r_{i-2}$ for every $i \in [2,L]$:
    \begin{align*}
        r_i =
        \underbrace{r_{i-2}}_{\substack{\text{what is left}\\\text{after } t_{i-2}}}
        + \; & \underbrace{\ell(v_{i-1})M^3 + \ell(v_{i-1})^2M^2 + v_{i-1}(M+\ell(v_{i-1}))}_{\text{what $t_{i-1}$ adds to the counter $t_i$ subtracts from}} \\
        - \; & \bigl( \underbrace{\ell(u_i)M^3 + \ell(u_i)^2M^2 + u_i(M+\ell(u_i))}_{\text{what $t_i$ subtracts}} \bigr).
    \end{align*}
    Given that $\ell(v_{i-1}) = \ell(u_i) = i-1$, we can simplify this down to
    \begin{equation} \label{eq:counter-remaining-recurrence}
        r_i = r_{i-2} + (v_{i-1} - u_i)(M+i-1).
    \end{equation}

    On top of $r_0 = 0$, we can establish some base values.
    \begin{itemize}
        \item $r_1 = 0$ because $t_1 = (-\val{s}, \val{v_1})$ and the initial configuration is $\enc{s} = (\val{s}, 0)$.
        \item $r_L = 0$ because the run ends at the configuration $\enc{f}$ which has a zero coordinate.
        \item $r_{L-1} = 0$ because the final transition adds $\val{f}$ to a counter that must have been zero after $t_{L-1}$ was taken.
        If this were not true, this counter would exceed $\val{f}$ after~$t_L$ is taken, which would lead to a configuration that is not $\enc{f}$.
    \end{itemize}

    We can now sum the differences of $r_i$ and $r_{i-2}$ to garner information about $v_{i-1} - u_i$:
    \begin{align*}
        r_L + r_{L-1} - r_1 - r_0
        &= \sum_{i=2}^L (r_i - r_{i-2}) \\
        &= \sum_{i = 2}^L (v_{i-1} - u_i)(M+i-1).
    \end{align*}
    Given that $r_0 = r_1 = r_{L-1} = r_L = 0$, we deduce that
    \begin{equation} \label{eq:mixed-magnitudes-of-endpoints}
        M \cdot \sum_{i=2}^L (v_{i-1} - u_i) + \sum_{i=2}^L (i-1)(v_{i-1} - u_i) = 0.
    \end{equation}
    It therefore must be true that $\sum_{i=2}^L (i-1)(v_{i-1} - u_i)$ is a multiple of $M$.
    However, we can also show that the absolute value of this sum is below $M$ by using the fact that $v_{i-1}, u_i \in \set{1, \ldots, n}$:
    \begin{equation*}
        \abs{\sum_{i=2}^L (v_{i-1} - u_i)(i-1)} \leq n\cdot \sum_{i=2}^L (i-1) < n \cdot \frac{L(L+1)}{2} < M.
    \end{equation*}
    Together, we deduce that $\sum_{i=2}^L (i-1)(v_{i-1} - u_i) = 0$.
    Hence, from~\cref{eq:mixed-magnitudes-of-endpoints}, we know that $\sum_{i=2}^L (v_{i-1} - u_i) = 0$ as well.

    We will now prove that all $r_i = 0$ by rearranging and summing~\cref{eq:counter-remaining-recurrence}:
    \begin{align*}
        0
        = \sum_{i=2}^L (v_{i-1} - u_i)
        & = \sum_{i=2}^L \frac{r_i - r_{i-2}}{M+i-1} \\
        & = \sum_{i=2}^L \frac{r_i}{M+i-1} - \sum_{i=2}^L \frac{r_{i-2}}{M+i-1} \\
        & = \sum_{i=2}^L \frac{r_i}{M+i-1} - \sum_{i=0}^{L-2} \frac{r_i}{M+i+1} && \text{(shift the second sum's index)} \\
        & = \sum_{i=2}^{L-2} \frac{r_i}{M+i-1} - \sum_{i=2}^{L-2} \frac{r_i}{M+i+1} && \text{(remove terms $r_0, r_1, r_{L-1}, r_L$)} \\
        & = \sum_{i=2}^{L-2} \frac{2r_i}{(M+i-1)(M+i+1)}.
    \end{align*}
    Given that $2/((M+i-1)(M+i+1)) > 0$ and, by definition, $r_i \geq 0$, we know that every term of this sum must equal 0.
    In particular, we deduce that $r_i = 0$, for every $i \in [2, L-2]$.
    In fact, we know that $r_i = 0$, for every $i \in [L]$, as the base terms are all zero.
    Thus, by inspecting~\cref{eq:counter-remaining-recurrence} one final time, we conclude that
    \begin{equation*}
        r_i - r_{i-2} = 0 = (v_{i-1} - u_i)(M+i-1) \implies v_{i-1} = u_i. \qedhere
    \end{equation*}
\end{claimproof}
 

\begin{thebibliography}{10}

\bibitem{AtigG11}
Mohamed~Faouzi Atig and Pierre Ganty.
\newblock Approximating {P}etri net reachability along context-free traces.
\newblock In Supratik Chakraborty and Amit Kumar, editors, {\em {IARCS} Annual
  Conference on Foundations of Software Technology and Theoretical Computer
  Science, {FSTTCS} 2011, Mumbai, India, December 12-14, 2011}, volume~13 of
  {\em LIPIcs}, pages 152--163. Schloss Dagstuhl - Leibniz-Zentrum f{\"{u}}r
  Informatik, 2011.
\newblock URL: \url{https://doi.org/10.4230/LIPIcs.FSTTCS.2011.152}, \href
  {https://doi.org/10.4230/LIPICS.FSTTCS.2011.152}
  {\path{doi:10.4230/LIPICS.FSTTCS.2011.152}}.

\bibitem{BiziereCGLMOPS26}
Clotilde Bizi{\`{e}}re, Wojciech Czerwinski, Roland Guttenberg,
  J{\'{e}}r{\^{o}}me Leroux, Vincent Michielini, Lukasz Orlikowski, Antoni
  Puch, and Henry {Sinclair{-}Banks}.
\newblock Reachability in {VASS} extended with integer counters.
\newblock In Claudia Faggian and Joost{-}Pieter Katoen, editors, {\em 41st
  Annual Symposium on Logic in Computer Science, {LICS} 2026, Lisbon, Portugal,
  July 20-23, 2026}, volume 380 of {\em LIPIcs}, pages 19:1--19:26. Schloss
  Dagstuhl - Leibniz-Zentrum f{\"{u}}r Informatik, 2026.
\newblock URL: \url{https://doi.org/10.4230/LIPIcs.LICS.2026.19}, \href
  {https://doi.org/10.4230/LIPICS.LICS.2026.19}
  {\path{doi:10.4230/LIPICS.LICS.2026.19}}.

\bibitem{BjorklundB07}
Henrik Bj{\"{o}}rklund and Mikolaj Bojanczyk.
\newblock Bounded depth data trees.
\newblock In Lars Arge, Christian Cachin, Tomasz Jurdzinski, and Andrzej
  Tarlecki, editors, {\em Automata, Languages and Programming, 34th
  International Colloquium, {ICALP} 2007, Wroclaw, Poland, July 9-13, 2007,
  Proceedings}, volume 4596 of {\em Lecture Notes in Computer Science}, pages
  862--874. Springer, 2007.
\newblock \href {https://doi.org/10.1007/978-3-540-73420-8\_74}
  {\path{doi:10.1007/978-3-540-73420-8\_74}}.

\bibitem{BlondinEFGHLMT21}
Michael Blondin, Matthias Englert, Alain Finkel, Stefan G{\"o}ller, Christoph
  Haase, Ranko Lazi{\'c}, Pierre McKenzie, and Patrick Totzke.
\newblock The reachability problem for two-dimensional vector addition systems
  with states.
\newblock {\em J. ACM}, 68(5):34:1--34:43, 2021.
\newblock \href {https://doi.org/10.1145/3464794} {\path{doi:10.1145/3464794}}.

\bibitem{BlondinFGHM15}
Michael Blondin, Alain Finkel, Stefan G{\"{o}}ller, Christoph Haase, and Pierre
  McKenzie.
\newblock Reachability in two-dimensional vector addition systems with states
  is {PSPACE}-complete.
\newblock In {\em 30th Annual {ACM/IEEE} Symposium on Logic in Computer
  Science, {LICS} 2015, Kyoto, Japan, July 6-10, 2015}, pages 32--43. {IEEE}
  Computer Society, 2015.
\newblock \href {https://doi.org/10.1109/LICS.2015.14}
  {\path{doi:10.1109/LICS.2015.14}}.

\bibitem{ChenFF26}
Weijun Chen, Bo~Fu, and Yuxi Fu.
\newblock Reachability in five-dimensional vector addition systems is
  {PSPACE}-complete, 2026.
\newblock URL: \url{https://arxiv.org/abs/2610.40012}, \href
  {https://arxiv.org/abs/2610.40012} {\path{arXiv:2610.40012}}, \href
  {https://doi.org/10.48550/arXiv.2610.40012}
  {\path{doi:10.48550/arXiv.2610.40012}}.

\bibitem{ChenFFLXYZ26}
Weijun Chen, Bo~Fu, Yuxi Fu, Huan Long, Chengfeng Xue, Qizhe Yang, and Yangluo
  Zheng.
\newblock Reachability in 3-{VASS} is {PSPACE}-complete, 2026.
\newblock URL: \url{https://arxiv.org/abs/2612.16994}, \href
  {https://arxiv.org/abs/2612.16994} {\path{arXiv:2612.16994}}, \href
  {https://doi.org/10.48550/arXiv.2612.16994}
  {\path{doi:10.48550/arXiv.2612.16994}}.

\bibitem{ChenFZ26}
Weijun Chen, Yuxi Fu, and Yangluo Zheng.
\newblock Improving reachability in vector addition systems through
  pumpability.
\newblock In Ana Sokolova and Patrick Totzke, editors, {\em 37th International
  Conference on Concurrency Theory, {CONCUR} 2026, Liverpool, UK, September
  1-4, 2026}, volume 391 of {\em LIPIcs}, pages 24:1--24:17. Schloss Dagstuhl -
  Leibniz-Zentrum f{\"{u}}r Informatik, 2026.
\newblock URL: \url{https://doi.org/10.4230/LIPIcs.CONCUR.2026.24}, \href
  {https://doi.org/10.4230/LIPICS.CONCUR.2026.24}
  {\path{doi:10.4230/LIPICS.CONCUR.2026.24}}.

\bibitem{ChengEP95}
Allan Cheng, Javier Esparza, and Jens Palsberg.
\newblock Complexity results for 1-safe nets.
\newblock {\em Theoretical Computer Science}, 147(1-2):117--136, 1995.
\newblock \href {https://doi.org/10.1016/0304-3975(94)00231-7}
  {\path{doi:10.1016/0304-3975(94)00231-7}}.

\bibitem{ChistikovCMOSW24}
Dmitry Chistikov, Wojciech Czerwinski, Filip Mazowiecki, Lukasz Orlikowski,
  Henry {Sinclair{-}Banks}, and Karol W{\k{e}}grzycki.
\newblock The tractability border of reachability in simple vector addition
  systems with states.
\newblock In {\em 65th {IEEE} Annual Symposium on Foundations of Computer
  Science, {FOCS} 2024, Chicago, IL, USA, October 27-30, 2024}, pages
  1332--1354. {IEEE}, 2024.
\newblock \href {https://doi.org/10.1109/FOCS61266.2024.00086}
  {\path{doi:10.1109/FOCS61266.2024.00086}}.

\bibitem{chistikov_et_al:LIPIcs.ICALP.2017.94}
Dmitry Chistikov and Christoph Haase.
\newblock {On the Complexity of Quantified Integer Programming}.
\newblock In Ioannis Chatzigiannakis, Piotr Indyk, Fabian Kuhn, and Anca
  Muscholl, editors, {\em 44th International Colloquium on Automata, Languages,
  and Programming (ICALP 2017)}, volume~80 of {\em Leibniz International
  Proceedings in Informatics (LIPIcs)}, pages 94:1--94:13, Dagstuhl, Germany,
  2017. Schloss Dagstuhl -- Leibniz-Zentrum f{\"u}r Informatik.
\newblock URL:
  \url{https://drops.dagstuhl.de/entities/document/10.4230/LIPIcs.ICALP.2017.94},
  \href {https://doi.org/10.4230/LIPIcs.ICALP.2017.94}
  {\path{doi:10.4230/LIPIcs.ICALP.2017.94}}.

\bibitem{CzerwinskiJLO25}
Wojciech Czerwinski, Isma{\"{e}}l Jecker, Slawomir Lasota, and Lukasz
  Orlikowski.
\newblock {R}eachability in 3-{VASS} {I}s {E}lementary.
\newblock In Keren Censor{-}Hillel, Fabrizio Grandoni, Jo{\"{e}}l Ouaknine, and
  Gabriele Puppis, editors, {\em 52nd International Colloquium on Automata,
  Languages, and Programming, {ICALP} 2025, Aarhus, Denmark, July 8-11, 2025},
  volume 334 of {\em LIPIcs}, pages 153:1--153:20. Schloss Dagstuhl -
  Leibniz-Zentrum f{\"{u}}r Informatik, 2025.
\newblock URL: \url{https://doi.org/10.4230/LIPIcs.ICALP.2025.153}, \href
  {https://doi.org/10.4230/LIPICS.ICALP.2025.153}
  {\path{doi:10.4230/LIPICS.ICALP.2025.153}}.

\bibitem{CzerwinskiLLLM19}
Wojciech Czerwinski, Slawomir Lasota, Ranko Lazic, J{\'{e}}r{\^{o}}me Leroux,
  and Filip Mazowiecki.
\newblock The reachability problem for {P}etri nets is not elementary.
\newblock In Moses Charikar and Edith Cohen, editors, {\em Proceedings of the
  51st Annual {ACM} {SIGACT} Symposium on Theory of Computing, {STOC} 2019,
  Phoenix, AZ, USA, June 23-26, 2019}, pages 24--33. {ACM}, 2019.
\newblock \href {https://doi.org/10.1145/3313276.3316369}
  {\path{doi:10.1145/3313276.3316369}}.

\bibitem{CzerwinskiLLLM20}
Wojciech Czerwinski, Slawomir Lasota, Ranko Lazic, J{\'{e}}r{\^{o}}me Leroux,
  and Filip Mazowiecki.
\newblock Reachability in fixed dimension vector addition systems with states.
\newblock In Igor Konnov and Laura Kov{\'{a}}cs, editors, {\em 31st
  International Conference on Concurrency Theory, {CONCUR} 2020, Vienna,
  Austria (Virtual Conference), September 1-4, 2020}, volume 171 of {\em
  LIPIcs}, pages 48:1--48:21. Schloss Dagstuhl - Leibniz-Zentrum f{\"{u}}r
  Informatik, 2020.
\newblock URL: \url{https://doi.org/10.4230/LIPIcs.CONCUR.2020.48}.

\bibitem{CzerwinskiO21}
Wojciech Czerwinski and Lukasz Orlikowski.
\newblock Reachability in vector addition systems is {Ackermann}-complete.
\newblock In {\em 62nd {IEEE} Annual Symposium on Foundations of Computer
  Science, {FOCS} 2021, Denver, CO, USA, February 7-10, 2022}, pages
  1229--1240. {IEEE}, 2021.
\newblock \href {https://doi.org/10.1109/FOCS52979.2021.00120}
  {\path{doi:10.1109/FOCS52979.2021.00120}}.

\bibitem{CzerwinskiO22}
Wojciech Czerwinski and Lukasz Orlikowski.
\newblock Lower bounds for the reachability problem in fixed dimensional
  {VASS}es.
\newblock In Christel Baier and Dana Fisman, editors, {\em {LICS} '22: 37th
  Annual {ACM/IEEE} Symposium on Logic in Computer Science, Haifa, Israel,
  August 2 - 5, 2022}, pages 40:1--40:12. {ACM}, 2022.
\newblock \href {https://doi.org/10.1145/3531130.3533357}
  {\path{doi:10.1145/3531130.3533357}}.

\bibitem{DhayalSS17}
Anant Dhayal, Jayalal Sarma, and Saurabh Sawlani.
\newblock Min/max-poly weighting schemes and the {NL} versus {UL} problem.
\newblock {\em ACM Trans. Comput. Theory}, 9(2):10:1--10:25, 2017.
\newblock \href {https://doi.org/10.1145/3070902} {\path{doi:10.1145/3070902}}.

\bibitem{Dubiak20}
Agata Dubiak.
\newblock Reachability in {P}etri nets of fixed dimension.
\newblock Master's thesis, Faculty of Mathematics, Informatics and Mechanics,
  University of Warsaw, Poland, September 2020.
\newblock URL: \url{https://apd.uw.edu.pl/diplomas/189937}.

\bibitem{ElberfeldJT12}
Michael Elberfeld, Andreas Jakoby, and Till Tantau.
\newblock Algorithmic meta theorems for circuit classes of constant and
  logarithmic depth.
\newblock In Christoph D{\"{u}}rr and Thomas Wilke, editors, {\em 29th
  International Symposium on Theoretical Aspects of Computer Science, {STACS}
  2012, Paris, France, February 29 - March 3, 2012}, volume~14 of {\em LIPIcs},
  pages 66--77. Schloss Dagstuhl - Leibniz-Zentrum f{\"{u}}r Informatik, 2012.
\newblock URL: \url{https://doi.org/10.4230/LIPIcs.STACS.2012.66}, \href
  {https://doi.org/10.4230/LIPICS.STACS.2012.66}
  {\path{doi:10.4230/LIPICS.STACS.2012.66}}.

\bibitem{EnglertLT16}
Matthias Englert, Ranko Lazic, and Patrick Totzke.
\newblock Reachability in two-dimensional unary vector addition systems with
  states is {NL}-complete.
\newblock In Martin Grohe, Eric Koskinen, and Natarajan Shankar, editors, {\em
  Proceedings of the 31st Annual {ACM/IEEE} Symposium on Logic in Computer
  Science, {LICS} '16, New York, NY, USA, July 5-8, 2016}, pages 477--484.
  {ACM}, 2016.
\newblock \href {https://doi.org/10.1145/2933575.2933577}
  {\path{doi:10.1145/2933575.2933577}}.

\bibitem{FearnleyJ15}
John Fearnley and Marcin Jurdzinski.
\newblock Reachability in two-clock timed automata is {PSPACE}-complete.
\newblock {\em Inf. Comput.}, 243:26--36, 2015.
\newblock URL: \url{https://doi.org/10.1016/j.ic.2014.12.004}, \href
  {https://doi.org/10.1016/J.IC.2014.12.004}
  {\path{doi:10.1016/J.IC.2014.12.004}}.

\bibitem{Guttenberg24}
Roland Guttenberg.
\newblock Flattability of priority vector addition systems.
\newblock In {\em 51st International Colloquium on Automata, Languages, and
  Programming, {ICALP} 2024}, volume 297 of {\em LIPIcs}, pages 141:1--141:20.
  Schloss Dagstuhl -- Leibniz-Zentrum f{\"u}r Informatik, 2024.
\newblock \href {https://doi.org/10.4230/LIPIcs.ICALP.2024.141}
  {\path{doi:10.4230/LIPIcs.ICALP.2024.141}}.

\bibitem{GuttenbergCL25}
Roland Guttenberg, Wojciech Czerwi{\'n}ski, and S{\l}awomir Lasota.
\newblock Reachability and related problems in vector addition systems with
  nested zero tests.
\newblock In {\em 40th Annual {ACM/IEEE} Symposium on Logic in Computer
  Science, {LICS} 2025, Singapore, June 23-26, 2025}, pages 581--593. {IEEE},
  2025.
\newblock \href {https://doi.org/10.1109/LICS65433.2025.00050}
  {\path{doi:10.1109/LICS65433.2025.00050}}.

\bibitem{HaaseKOW09}
Christoph Haase, Stephan Kreutzer, Jo{\"{e}}l Ouaknine, and James Worrell.
\newblock Reachability in succinct and parametric one-counter automata.
\newblock In Mario Bravetti and Gianluigi Zavattaro, editors, {\em {CONCUR}
  2009 - Concurrency Theory, 20th International Conference, {CONCUR} 2009,
  Bologna, Italy, September 1-4, 2009. Proceedings}, volume 5710 of {\em
  Lecture Notes in Computer Science}, pages 369--383. Springer, 2009.
\newblock \href {https://doi.org/10.1007/978-3-642-04081-8\_25}
  {\path{doi:10.1007/978-3-642-04081-8\_25}}.

\bibitem{HaaseOW16}
Christoph Haase, Jo{\"e}l Ouaknine, and James Worrell.
\newblock Relating reachability problems in timed and counter automata.
\newblock {\em Fundam. Informaticae}, 143(3-4):317--338, 2016.
\newblock \href {https://doi.org/10.3233/FI-2016-1316}
  {\path{doi:10.3233/FI-2016-1316}}.

\bibitem{HaaseZ19}
Christoph Haase and Georg Zetzsche.
\newblock Presburger arithmetic with stars, rational subsets of graph groups,
  and nested zero tests.
\newblock In {\em 34th Annual {ACM/IEEE} Symposium on Logic in Computer
  Science, {LICS} 2019, Vancouver, BC, Canada, June 24-27, 2019}, pages 1--14.
  {IEEE}, 2019.
\newblock \href {https://doi.org/10.1109/LICS.2019.8785850}
  {\path{doi:10.1109/LICS.2019.8785850}}.

\bibitem{Hack72}
Michel Henri~Th{\'e}odore Hack.
\newblock Analysis of production schemata by {P}etri nets.
\newblock Master's thesis, Massachusetts Institute of Technology, Cambridge,
  MA, USA, February 1972.
\newblock Project MAC Technical Report MAC TR-94.
\newblock URL:
  \url{https://publications.csail.mit.edu/lcs/pubs/pdf/MIT-LCS-TR-094.pdf}.

\bibitem{HESSE2002695}
William Hesse, Eric Allender, and David~A. {Mix Barrington}.
\newblock Uniform constant-depth threshold circuits for division and iterated
  multiplication.
\newblock {\em Journal of Computer and System Sciences}, 65(4):695--716, 2002.
\newblock Special Issue on Complexity 2001.
\newblock URL:
  \url{https://www.sciencedirect.com/science/article/pii/S0022000002000259},
  \href {https://doi.org/10.1016/S0022-0000(02)00025-9}
  {\path{doi:10.1016/S0022-0000(02)00025-9}}.

\bibitem{HopcroftP79}
John~E. Hopcroft and Jean{-}Jacques Pansiot.
\newblock {On the Reachability Problem for 5-Dimensional Vector Addition
  Systems}.
\newblock {\em Theor. Comput. Sci.}, 8:135--159, 1979.
\newblock \href {https://doi.org/10.1016/0304-3975(79)90041-0}
  {\path{doi:10.1016/0304-3975(79)90041-0}}.

\bibitem{JonesLL77}
Neil~D. Jones, Lawrence~H. Landweber, and Y.~Edmund Lien.
\newblock Complexity of some problems in {P}etri nets.
\newblock {\em Theor. Comput. Sci.}, 4(3):277--299, 1977.
\newblock \href {https://doi.org/10.1016/0304-3975(77)90014-7}
  {\path{doi:10.1016/0304-3975(77)90014-7}}.

\bibitem{KaminskiL26}
Lukasz Kaminski and Slawomir Lasota.
\newblock Reachability in 3-{VAS}.
\newblock In Vesa Halava and Jarkko Kari, editors, {\em Reachability Problems -
  20th International Conference, {RP} 2026, Turku, Finland, October 21-23,
  2026, Proceedings}, volume 17140 of {\em Lecture Notes in Computer Science},
  pages 114--123. Springer, 2026.
\newblock \href {https://doi.org/10.1007/978-3-032-41167-9\_8}
  {\path{doi:10.1007/978-3-032-41167-9\_8}}.

\bibitem{KarpM69}
Richard~M. Karp and Raymond~E. Miller.
\newblock Parallel program schemata.
\newblock {\em J. Comput. Syst. Sci.}, 3(2):147--195, 1969.
\newblock \href {https://doi.org/10.1016/S0022-0000(69)80011-5}
  {\path{doi:10.1016/S0022-0000(69)80011-5}}.

\bibitem{Kaszycki26}
Jakub Kaszycki.
\newblock Integer grid decision problems in formal verification models.
\newblock Master's thesis, Faculty of Mathematics, Informatics and Mechanics,
  University of Warsaw, Poland, September 2026.
\newblock URL: \url{https://apd.uw.edu.pl/diplomas/255658}.

\bibitem{Kosaraju82}
S.~Rao Kosaraju.
\newblock Decidability of reachability in vector addition systems (preliminary
  version).
\newblock In Harry~R. Lewis, Barbara~B. Simons, Walter~A. Burkhard, and
  Lawrence~H. Landweber, editors, {\em Proceedings of the 14th Annual {ACM}
  Symposium on Theory of Computing, May 5-7, 1982, San Francisco, California,
  {USA}}, pages 267--281. {ACM}, 1982.
\newblock \href {https://doi.org/10.1145/800070.802201}
  {\path{doi:10.1145/800070.802201}}.

\bibitem{Lambert92}
Jean{-}Luc Lambert.
\newblock A structure to decide reachability in {P}etri nets.
\newblock {\em Theor. Comput. Sci.}, 99(1):79--104, 1992.
\newblock \href {https://doi.org/10.1016/0304-3975(92)90173-D}
  {\path{doi:10.1016/0304-3975(92)90173-D}}.

\bibitem{Leroux21}
J{\'{e}}r{\^{o}}me Leroux.
\newblock The reachability problem for {P}etri nets is not primitive recursive.
\newblock In {\em 62nd {IEEE} Annual Symposium on Foundations of Computer
  Science, {FOCS} 2021, Denver, CO, USA, February 7-10, 2022}, pages
  1241--1252. {IEEE}, 2021.
\newblock \href {https://doi.org/10.1109/FOCS52979.2021.00121}
  {\path{doi:10.1109/FOCS52979.2021.00121}}.

\bibitem{LerouxS19}
J{\'{e}}r{\^{o}}me Leroux and Sylvain Schmitz.
\newblock {Reachability in Vector Addition Systems is Primitive-Recursive in
  Fixed Dimension}.
\newblock In {\em 34th Annual {ACM/IEEE} Symposium on Logic in Computer
  Science, {LICS} 2019, Vancouver, BC, Canada, June 24-27, 2019}, pages 1--13.
  {IEEE}, 2019.
\newblock \href {https://doi.org/10.1109/LICS.2019.8785796}
  {\path{doi:10.1109/LICS.2019.8785796}}.

\bibitem{Lipton76}
Richard~J. Lipton.
\newblock {The Reachability Problem Requires Exponential Space}.
\newblock Technical report, Yale University, 1976.
\newblock URL: \url{https://cs.yale.edu/publications/techreports/tr63.pdf}.

\bibitem{LohreyZ18}
Markus Lohrey and Georg Zetzsche.
\newblock Knapsack in graph groups.
\newblock {\em Theory Comput. Syst.}, 62(1):192--246, 2018.
\newblock URL: \url{https://doi.org/10.1007/s00224-017-9808-3}, \href
  {https://doi.org/10.1007/S00224-017-9808-3}
  {\path{doi:10.1007/S00224-017-9808-3}}.

\bibitem{Mayr81}
Ernst~W. Mayr.
\newblock An algorithm for the general {P}etri net reachability problem.
\newblock In Ronald~L. Rivest, Georgia~I. Davida, Walter~A. Burkhard, and
  Richard~J. Lipton, editors, {\em Proceedings of the 13th Annual {ACM}
  Symposium on Theory of Computing, May 11-13, 1981, Milwaukee, Wisconsin,
  {USA}}, pages 238--246. {ACM}, 1981.
\newblock \href {https://doi.org/10.1145/800076.802477}
  {\path{doi:10.1145/800076.802477}}.

\bibitem{Mayr84}
Ernst~W. Mayr.
\newblock An algorithm for the general {P}etri net reachability problem.
\newblock {\em {SIAM} J. Comput.}, 13(3):441--460, 1984.
\newblock \href {https://doi.org/10.1137/0213029} {\path{doi:10.1137/0213029}}.

\bibitem{MazowieckiP19}
Filip Mazowiecki and Micha{\l} Pilipczuk.
\newblock Reachability for bounded branching {VASS}.
\newblock In {\em CONCUR}, volume 140 of {\em LIPIcs}, pages 28:1--28:13.
  Schloss Dagstuhl -- Leibniz-Zentrum f{\"u}r Informatik, 2019.
\newblock \href {https://doi.org/10.4230/LIPIcs.CONCUR.2019.28}
  {\path{doi:10.4230/LIPIcs.CONCUR.2019.28}}.

\bibitem{OpenVASS}
{OpenVASS}.
\newblock {Reachability in $2k$-Dimensional Vector Addition Systems with
  States}.
\newblock GitHub repository, 2026.
\newblock {AI}-generated first draft and {Lean} code.
\newblock URL:
  \url{https://github.com/OpenVASS/Reachability-in-Fixed-Dimensions}.

\bibitem{Rackoff78}
Charles Rackoff.
\newblock The covering and boundedness problems for vector addition systems.
\newblock {\em Theor. Comput. Sci.}, 6:223--231, 1978.
\newblock \href {https://doi.org/10.1016/0304-3975(78)90036-1}
  {\path{doi:10.1016/0304-3975(78)90036-1}}.

\bibitem{Reinhardt08}
Klaus Reinhardt.
\newblock Reachability in {P}etri nets with inhibitor arcs.
\newblock {\em Electronic Notes in Theoretical Computer Science}, 223:239--264,
  2008.
\newblock \href {https://doi.org/10.1016/j.entcs.2008.12.042}
  {\path{doi:10.1016/j.entcs.2008.12.042}}.

\bibitem{Reisig2013}
W.~Reisig.
\newblock {\em Understanding {P}etri Nets: Modelling Techniques, Analysis
  Methods, Case Studies}.
\newblock Springer, 2013.

\bibitem{RosierY86}
Louis~E. Rosier and Hsu-Chun Yen.
\newblock A multiparameter analysis of the boundedness problem for vector
  addition systems.
\newblock {\em Journal of Computer and System Sciences}, 32(1):105--135, 1986.
\newblock \href {https://doi.org/10.1016/0022-0000(86)90006-1}
  {\path{doi:10.1016/0022-0000(86)90006-1}}.

\bibitem{Savitch1970}
Walter~J. Savitch.
\newblock Relationships between nondeterministic and deterministic tape
  complexities.
\newblock {\em Journal of Computer and System Sciences}, 4(2):177--192, 1970.
\newblock \href {https://doi.org/10.1016/S0022-0000(70)80006-X}
  {\path{doi:10.1016/S0022-0000(70)80006-X}}.

\bibitem{Schmitz16}
Sylvain Schmitz.
\newblock The complexity of reachability in vector addition systems.
\newblock {\em {ACM} {SIGLOG} News}, 3(1):4--21, 2016.
\newblock \href {https://doi.org/10.1145/2893582.2893585}
  {\path{doi:10.1145/2893582.2893585}}.

\bibitem{StockmeyerM73}
L.~J. Stockmeyer and A.~R. Meyer.
\newblock Word problems requiring exponential time (preliminary report).
\newblock In {\em Proceedings of the Fifth Annual ACM Symposium on Theory of
  Computing}, STOC '73, page 1–9, New York, NY, USA, 1973. Association for
  Computing Machinery.
\newblock \href {https://doi.org/10.1145/800125.804029}
  {\path{doi:10.1145/800125.804029}}.

\bibitem{Travers06}
Stephen~D. Travers.
\newblock The complexity of membership problems for circuits over sets of
  integers.
\newblock {\em Theor. Comput. Sci.}, 369(1-3):211--229, 2006.
\newblock URL: \url{https://doi.org/10.1016/j.tcs.2006.08.017}, \href
  {https://doi.org/10.1016/J.TCS.2006.08.017}
  {\path{doi:10.1016/J.TCS.2006.08.017}}.

\bibitem{ValiantP75}
Leslie~G. Valiant and Mike Paterson.
\newblock Deterministic one-counter automata.
\newblock {\em J. Comput. Syst. Sci.}, 10(3):340--350, 1975.
\newblock \href {https://doi.org/10.1016/S0022-0000(75)80005-5}
  {\path{doi:10.1016/S0022-0000(75)80005-5}}.

\bibitem{Vollmer99}
Heribert Vollmer.
\newblock {\em Introduction to Circuit Complexity - {A} Uniform Approach}.
\newblock Texts in Theoretical Computer Science. An {EATCS} Series. Springer,
  1999.
\newblock \href {https://doi.org/10.1007/978-3-662-03927-4}
  {\path{doi:10.1007/978-3-662-03927-4}}.

\bibitem{WangT26}
Xukun Wang and Hu~Tan.
\newblock Dimension and the complexity of {VASS} reachability, 2026.
\newblock URL: \url{https://arxiv.org/abs/2612.10793}, \href
  {https://arxiv.org/abs/2612.10793} {\path{arXiv:2612.10793}}.

\end{thebibliography}
\end{document}